\documentclass[prd,aps,a4paper,twocolumn,eqsecnum,nofootinbib,floatfix]{revtex4}

\newif\ifusesec
\usesectrue

\usepackage{graphicx}
\usepackage{amsmath,amsfonts,amssymb}
\usepackage[section]{placeins}
\usepackage{appendix}
\usepackage{mathtools}
\usepackage[caption=false,justification=justified]{subfig}
\usepackage{xcolor}
\usepackage{comment}
\usepackage{bm}

\newcommand{\beq}{\begin{equation}}
\newcommand{\eeq}{\end{equation}}
\newcommand{\bea}{\begin{eqnarray}}
\newcommand{\eea}{\end{eqnarray}}

\newcommand{\bn}{\mathbf n}
\newcommand{\bv}{\mathbf v}
\newcommand{\bS}{\mathbf S}

\newcommand{\blam}{\boldsymbol\lambda}
\newcommand{\rd}{\dot r}

\begin{document}

\title{Incorporating spin corrections to the relative dynamics of a gravitational two-body system: harmonic-coordinate radiation reaction in the aligned-spin case}
\author{Donato Bini$^{1}$, Giorgio Di Russo$^{2}$}
  \affiliation{
$^1$Istituto per le Applicazioni del Calcolo ``M. Picone,'' CNR, I-00185 Rome, Italy\\
$^2$School of Fundamental Physics and Mathematical Sciences, Hangzhou Institute for Advanced Study, UCAS, Hangzhou 310024, China\\
}

\date{\today}

\begin{abstract}
We study the center-of-mass relative dynamics of a gravitational two-body system with aligned spins in harmonic coordinates, including spin corrections up to cubic order. Using the quasi-Keplerian parametrization of the conservative orbit and the energy and angular momentum balance along hyperboliclike orbits, we constrain parametrized radiation-reaction accelerations at next-to-leading order (NLO) in the spin-orbit and spin-spin sectors and at leading order (LO) in the cubic-in-spin sector, and determine the LO self-interaction part (quadratic in $S_1$ and in $S_2$) of the spin-spin radiation-reaction acceleration up to a two-parameter residual gauge freedom. The balance equations fix 126 of the 250 coefficients of the parametrized accelerations; the remaining ones do not affect the radiated energy and angular momentum. We then compute the radiated energy and angular momentum at $O(S)$ and $O(S^2)$, complete at LO and NLO, and at $O(S^3)$, complete at LO, as well as the conservative and radiative scattering angles. Where they overlap, our results agree with the post-Minkowskian (PM) results obtained with amplitude and worldline methods, which are exact at fixed order in $G$; our post-Newtonian results also contain terms beyond the PM orders available so far.
\end{abstract}

\maketitle

\section{Introduction}

The aim of the present work is to parametrize, with undetermined coefficients, and to constrain the various harmonic-coordinate radiation-reaction (rr) terms entering the relative acceleration of a two-body system with spin, and to study a typical scattering situation.

We will limit our considerations to the case of aligned spins, orthogonal to the orbital plane. The spin-orbit (SO), spin-spin (SS) and spin-spin-spin (SSS) corrections to the relative rr acceleration are parametrized with a total of 250 coefficients, 126 of which are fixed by the balance equations; since the various sectors decouple, each of them can be dropped independently (see Table~\ref{tab:counting}). 
More specifically, we will consider spin-dependent rr terms in the relative acceleration as follows:  SO at LO (known) and NLO, SS at LO and NLO, SSS at LO (besides the LO and NLO orbital part of the rr relative acceleration).

Like in the \lq\lq TuttiFrutti" approach  \cite{Bini:2019nra,Bini:2020wpo,Bini:2020nsb,Bini:2020hmy,Bini:2020rzn} to the binary system (conservative, spinless) dynamics, we then proceed to determine these coefficients or to find relations among them by using all possible (gauge-invariant) information taken from the literature.

As it is well known, the rr relative acceleration enters the energy and the angular momentum of the system. Adding to these (system) expressions the energy and angular momentum stored in the gravitational field (the so-called Schott terms) gives the full (gauge invariant) corresponding fluxes. 
The important feature is that the Schott terms along hyperboliclike orbits integrate to zero and therefore,  in integrated form, the energy and  angular momentum of the system balance the corresponding radiated quantities at infinity, and from the eventual knowledge of the latter quantities one can infer information on the former, if written by using undetermined coefficients.  In a sense, this procedure exports to the case with spin the approach of Iyer and Will \cite{Iyer:1993xi,Iyer:1995rn}
 introduced long ago for the  spinless situation, later extended to the next PN orders \cite{Gopakumar:1997ng,Pati:2002ux,Nissanke:2004er} and, recently, up to the 4.5PN order in harmonic coordinates \cite{Blanchet:2026suq}. 

However, 1) a first limitation  immediately occurs because spin dependent energy and angular momentum fluxes are mainly known at their LO and NLO accuracy levels, and 2) another limitation is that using integrated relations along hyperboliclike orbits kills all gauge parameters which cannot then be fixed in this way.

A further subtlety concerns the spins. In general, part of the angular momentum radiated in gravitational waves is drawn from the spins, through the radiation-reaction torque produced by the spin part of the current quadrupole \cite{Wang:2007ntb,Maia:2017yok}. For misaligned spins the orbital average of this torque does not vanish, and, as recently shown in Ref.~\cite{Morras:2026gzn}, it must be subtracted from the total angular-momentum flux to obtain the loss of orbital angular momentum: its omission is responsible for the spurious spin-induced eccentricity predicted by the orbit-averaged 2PN evolution equations of eccentric precessing binaries. For the aligned spins considered here this torque vanishes identically (see Sec.~\ref{sec:ham_to_lag}), so that the whole radiated angular momentum is drawn from the orbit, $\Delta J=\Delta L$, and the balance equations of Sec.~\ref{balance} need no spin-torque corrections.

\subsection{State of the art: a brief review}
\label{sec:soa}

The leading non-trivial radiative losses in  a gravitational  scattering are the angular
momentum loss at $\mathcal{O}(G^2)$ and the radiated energy and linear
momentum at $\mathcal{O}(G^3)$. Table~\ref{tab:summaryPM} below summarizes the state of the art for PM results in the presence of spin.

\begin{table*}[ht]
\caption{\label{tab:summaryPM} Overview of the highest spin orders reached for radiative losses in
PM scattering, with the corresponding references. All results are exact in the velocity unless otherwise stated.}
\begin{ruledtabular}
\begin{tabular}{lll}
$J_{\rm rad}$ & $\mathcal{O}(G^2)$ &
Up to $\mathcal{O}(S^2)$, generic spin orientations (WQFT, from the LO waveform) \cite{Jakobsen:2021lvp};\\
&& all orders in spin for Kerr black holes, generic orientations (eikonal) \cite{Alessio:2022kwv}.\\
&& (At this
order the loss is fixed by the 1PM static field and the LO memory,\\ 
&& which are known to all orders in
spin.) \\
$J_{\rm rad}$ & $\mathcal{O}(G^3)$ &
Linear in spin (spin--orbit), generic orientations: eikonal \cite{Heissenberg:2023uvo} (radiative and static losses)\\
&& and WQFT, via linear response from the 4PM impulse \cite{Jakobsen:2023hig}; the two results agree. \\
$E_{\rm rad}$, $P_{\rm rad}$ & $\mathcal{O}(G^3)$ &
Up to quadratic in spin, $\mathcal{O}(S^2)$, generic orientations, including the\\
&& finite-size coefficients $C_{E,i}$: worldline EFT \cite{Riva:2022fru}, confirmed with WQFT \cite{Jakobsen:2022zsx}.\\
&& Earlier WQFT result for $E_{\rm rad}$ in the center of mass (CM) frame only to $\mathcal{O}(v^2)$ \cite{Jakobsen:2021lvp}. \\
$E_{\rm rad}$, $P_{\rm rad}$ & $\mathcal{O}(G^4)$ &
Linear in spin, from the dissipative part of the 4PM impulse via
momentum balance,\\ 
&&$P^{(4)\mu}_{\rm rad}=-\sum_i\Delta p^{(4)\mu}_{i,\rm diss}$ (WQFT) \cite{Jakobsen:2023hig}.\\
LO waveform &  $\mathcal{O}(G^2)$ &
Up to $\mathcal{O}(S^2)$ (WQFT) \cite{Jakobsen:2021lvp}; all orders in spin for Kerr \cite{Aoude:2023dui,Brandhuber:2023hhl}\\
&& (validity limited by the Compton contact terms: $\mathcal{O}(S^4)$ \cite{Brandhuber:2023hhl}, contact terms to $\mathcal{O}(S^6)$ \cite{Aoude:2023dui});\\
&& closed-form flux integrals to all
orders in spin are not available. \\
Memory & LO, NLO &
LO to all orders in spin \cite{Aoude:2023dui,Brandhuber:2023hhl}; NLO to $\mathcal{O}(S^6)$, and closed form for\\
&& anti-aligned spins of equal magnitude \cite{Aoude:2023dui}.\\
  \end{tabular}
\end{ruledtabular}
\end{table*}

The worldline quantum field theory (WQFT) group has pushed
radiative observables with spin the furthest.
\begin{enumerate}
\item Ref.~\cite{Jakobsen:2021lvp}:
leading-order bremsstrahlung waveform from spinning bodies using the
$\mathcal{N}=2$ supersymmetric worldline formulation, up to quadratic order in
spin, for generic orientations. From it the authors extract the $\mathcal{O}(G^2)$ radiated angular momentum in closed form (valid in the rest frame of either body and in the CM frame) and the $\mathcal{O}(G^3)$ radiated energy in the CM frame, the latter only in a low-velocity expansion up to $\mathcal{O}(v^2)$ relative to the leading term.
\item Ref.~\cite{Jakobsen:2022fcj}: conservative 3PM impulse and spin kick of spinning bodies up to $\mathcal{O}(S^2)$, generic orientations. Radiation-reaction effects enter only through the aligned-spin scattering angle, $\theta^{(3)}_{\rm rad}$, obtained via linear response from the $\mathcal{O}(G^2)$ angular momentum loss of Ref.~\cite{Jakobsen:2021lvp}; no new radiated flux is computed there.
\item Ref.~\cite{Jakobsen:2022zsx}: full 3PM impulse and spin kick including radiation reaction, up to $\mathcal{O}(S^2)$ and for misaligned spins; it confirms the $\mathcal{O}(G^3)$ radiated four-momentum of Ref.~\cite{Riva:2022fru} and extends the linear-response relation to misaligned spins.
\item Ref.~\cite{Jakobsen:2023hig}: dissipative
scattering of spinning black holes at 4PM, linear in spin (spin--orbit), using the $\mathcal{N}=1$ supersymmetric WQFT. By momentum
balance this yields $P_{\rm rad}$ at $\mathcal{O}(G^4)$, linear in spin, and, via linear response, $J_{\rm rad}$ at $\mathcal{O}(G^3)$, also linear in spin. At this order the spin dependence of $P_{\rm rad}$ enters only through $a_1+a_2$.
\end{enumerate}

The contributions of the classical post-Minkowskian worldline EFT are instead summarized below:
\begin{enumerate}
\item Ref.~\cite{Riva:2022fru}: radiated four-momentum at leading order, $\mathcal{O}(G^3)$, up to quadratic order in the spins (including the finite-size coefficients $C_{E,i}$), for generic orientations and to all orders in the velocity. The computation uses a Routhian-based worldline EFT and the stress-energy tensor of the source rather than the waveform. Spins generically produce momentum loss in all three spatial directions, while in the non-spinning case $P_{\rm rad}$ is directed along the relative velocity. The PN expansion of the energy is checked against PN results. This is the result used below.
\item Ref.~\cite{Riva:2023xxm} studied angular-momentum balance in
gravitational two-body scattering (flux, memory and supertranslation invariance), in the non-spinning case.
\end{enumerate}

Eikonal and scattering amplitudes have also contributed to this problem. More precisely:
\begin{enumerate}
\item Ref.~\cite{Alessio:2022kwv}: radiation reaction for
spinning black-hole scattering. From the leading soft factor of the five-point amplitude with two Kerr black holes, the authors obtain the radiative part of the two-loop eikonal, hence: the $\mathcal{O}(G^2)$ angular-momentum loss and the zero-frequency limit of the $\mathcal{O}(G^3)$ energy spectrum, both to all orders in spin and for generic orientations; and the 3PM radiative scattering angle for aligned spins to all orders in spin. For spin one these agree with the WQFT results~\cite{Jakobsen:2022fcj}.
\item Ref.~\cite{Heissenberg:2023uvo}: angular-momentum loss at
$\mathcal{O}(G^3)$ due to spin--orbit effects (linear in spin), for generic orientations and in manifestly Poincar\'e-covariant form. It includes radiative losses, from the LO waveform, and static losses, from the leading soft theorem with the appropriate $-i0$ prescription, and agrees with the PN limit and with Ref.~\cite{Jakobsen:2023hig}.
\item Ref.~\cite{DiVecchia:2023frv}:
review of the gravitational eikonal, useful as a map of the literature and
for the subtleties of the frame and supertranslation dependence in the
definition of the radiated angular momentum.
\end{enumerate}

Finally, leading-order waveforms to all orders in spin are given in the following references:
\begin{enumerate}
\item Ref.~\cite{Aoude:2023dui}: leading-order
gravitational radiation to all orders in spin, from on-shell amplitudes compatible with Kerr black holes and including Compton contact terms up to $\mathcal{O}(S^6)$. It also gives the LO memory to all orders in spin and the NLO memory up to $\mathcal{O}(S^6)$, in closed form for anti-aligned spins of equal magnitude.
\item Ref.~\cite{Brandhuber:2023hhl}:
resummed spinning waveforms from five-point amplitudes, worked out explicitly for one Kerr and one Schwarzschild black hole and valid at least up to $\mathcal{O}(S^4)$, together with the memory to all orders in spin.
\end{enumerate}
These waveforms in principle determine the $\mathcal{O}(G^3)$ fluxes to all
orders in spin, but the corresponding phase-space integrals are not, to the
authors' knowledge, available in closed form.

Having established the context of our study we will pass now to discuss our original contributions.

\section{The Hamiltonian description}

Let us consider the CM relative motion of a binary system made up of two massive and spinning bodies, with masses $m_1>m_2$ and {\it canonical} spins ${\mathbf S}_1$ and ${\mathbf S}_2$ (the harmonic-coordinate results of Sec.~\ref{sec:acc} and of Appendices~\ref{app:acc} and \ref{app:cons} use instead constant-magnitude spin variables associated with the covariant spin supplementary condition)\footnote{Canonical spins should be distinguished from {\it covariant} spins. For example, in the case of a single spinning particle characterized by an antisymmetric spin tensor $S^{\mu\nu}$, the corresponding algebra is that of the Lorentz group
$$
\{S^{\mu\nu}, S^{\alpha\beta}\}=g^{\mu\alpha} S^{\nu\beta}-g^{\mu\beta} S^{\nu\alpha}+g^{\nu\beta}S^{\mu\alpha} - g^{\nu\alpha}S^{\mu\beta}\,.
$$
In addition, $S^{\mu\nu}$ contains six independent components which reduce to three after imposing three constraints. 
The most natural choice of constraints is the Dixon--Tulczyjew one, $\chi^\mu\equiv S^{\mu\nu}p_\nu=0$, which imposes three independent restrictions on the spin tensor. A
Dirac-bracket construction requires a complete set of second-class constraints with an
invertible constraint matrix. Here we work directly with canonical spin variables.}.

It is customarily described by a Hamiltonian $H(x,p,S)$ for what concerns the conservative part and a radiation-reaction force ${\mathcal F}_i(x,p,S)$ for what concerns the dissipative part, namely
\beq
\label{eq_of_mot0}
\dot x^i =\frac{\partial H(x,p,S)}{\partial p_i}\,,\qquad \dot p_i=-\frac{\partial H(x,p,S)}{\partial x^i}+{\mathcal F}_i(x,p,S)\,,
\eeq
where $(x,p,S)$ denote the CM-relative coordinates and momenta, together with the spins of the two bodies, collectively  denoted as $S$. In the present case we will use  a polar coordinate representation of the motion $x=(r,\phi)$ and $p=(p_r,p_\phi)$, corresponding to an orbit in a plane orthogonal to the direction of the angular momentum (identified with the $z$ axis of the CM frame).

We will mostly use units such that $G=M=1$,  with $M=m_1+m_2$, together with the standard notation $\nu=m_1m_2/M^2$ for the symmetric mass ratio and $\delta m=m_1-m_2$. The PN counting uses $\eta=1/c$, while the spins are tagged by $\epsilon$.
In the spin sector it is customary to introduce the linear combinations of ${\mathbf S}_1$ and ${\mathbf S}_2$
\bea
\bS&=& \bS_1+\bS_2\,,\nonumber\\
\bS_*&=&\frac{m_2}{m_1}\bS_1+\frac{m_1}{m_2}\bS_2\,.
\eea
The above combinations, symmetric under the exchange $1\leftrightarrow 2$, are both of the type
\beq
{\mathbf S}^{(n)}=\left(\frac{m_2}{m_1}\right)^n \, \bS_1+\left(\frac{m_1}{m_2}\right)^n\, \bS_2\,,
\eeq
corresponding to the choices $n=0,1$.

Explicitly, the evolution equations are given by
\bea
\label{new_eq_parentesi_poiss}
\dot r&=& \{r,H\}=\frac{\partial H}{\partial p_r}\,,\nonumber\\
\dot \phi&=& \{\phi,H\}=\frac{\partial H}{\partial p_\phi}\,,\nonumber\\
\dot p_r &=& \{p_r,H\}+{\mathcal F}_r=-\frac{\partial H}{\partial r}+{\mathcal F}_r\,,\nonumber\\
\dot p_\phi &=& \{p_\phi,H\}+{\mathcal F}_\phi=-\frac{\partial H}{\partial \phi}+{\mathcal F}_\phi\,,\nonumber\\
\dot {\mathbf S}_{a} &=& \frac{\partial H}{\partial {\mathbf S}_{a}}\times {\mathbf S}_{a}+{\boldsymbol {\mathcal  T}}_{a}\equiv {\boldsymbol \Omega}_{a} \times {\mathbf S}_{a}+{\boldsymbol {\mathcal  T}}_{a}\,,
\eea
where the dissipative radiation-reaction  force ${\mathcal F}_i={\mathcal F}_i(x,p,S)$ and the dissipative torque ${\boldsymbol {\mathcal  T}}_{a}(x,p,S)$ depend, in general, on the spins; here $a=1,2$ labels the two bodies, while $i,j,k,\ldots$ denote spatial components.

Furthermore, one should note that the radiation-reaction force can act on the orbit without necessarily being  associated with a torque, i.e., without producing dissipative effects on the spins.
In the absence of torques  ${\mathbf S}_{a}^2$ is constant for both spins, while if a torque is present
\beq
\dot {\mathbf S}_{a}^2=2 {\mathbf S}_{a} \cdot {\boldsymbol {\mathcal  T}}_{a}\,.
\eeq

We use a standard notation for the Poisson brackets including the spin sector 
\bea
\label{poisson_def}
\{f,g\}&=& \sum_k  \bigg(\frac{\partial f}{\partial x^k}\frac{\partial g}{\partial p_k}
-\frac{\partial f}{\partial p_k}\frac{\partial g}{\partial x^k} \bigg)\nonumber\\
&+&\sum_{{a}=1}^{2}{\mathbf S}_{a}\cdot\left(\frac{\partial f}{\partial {\mathbf S}_{a}}
\times\frac{\partial g}{\partial {\mathbf S}_{a}}\right)\nonumber\\
&=&\frac{\partial f}{\partial r}\frac{\partial g}{\partial p_r}
-\frac{\partial f}{\partial p_r}\frac{\partial g}{\partial r}
+\frac{\partial f}{\partial \phi}\frac{\partial g}{\partial p_\phi}
-\frac{\partial f}{\partial p_\phi}\frac{\partial g}{\partial \phi}\nonumber\\
&+& \sum_{a=1}^{2}{\mathbf S}_{a}\cdot\left(\frac{\partial f}{\partial {\mathbf S}_{a}}
\times\frac{\partial g}{\partial {\mathbf S}_{a}}\right)\,,
\eea
so that the canonical conjugate variables satisfy
\beq
\{r,p_r\}=1\,,\qquad \{\phi,p_\phi\}=1\,,
\eeq
and
\beq
\{S_{a}^k,S_{b}^l \}=\delta_{ab}\epsilon^{klm} S^m_{a}\,,
\eeq
with
\beq
\{x^i,S_a^j \}=0=\{p_i,S^j_a\}\,.
\eeq

Taking a further time derivative of $\dot r=\{r,H\}$ and $\dot\phi=\{\phi,H\}$ along the
flow \eqref{new_eq_parentesi_poiss}, and using the fact that for any phase-space function
$f(x,p,S)$
\bea
\dot f=\{f,H\}+\frac{\partial f}{\partial p_r}\,{\mathcal F}_r
+\frac{\partial f}{\partial p_\phi}\,{\mathcal F}_\phi
+\sum_{a=1}^{2}\frac{\partial f}{\partial {\mathbf S}_{a}}\cdot{\boldsymbol {\mathcal T}}_{a}\,,
\eea
one finds
\bea
\label{eq_rddot_phiddot}
\ddot r &=& \{\{r,H\},H\}
+\frac{\partial^2 H}{\partial p_r^2}\,{\mathcal F}_r
+\frac{\partial^2 H}{\partial p_r\,\partial p_\phi}\,{\mathcal F}_\phi\nonumber\\
&+&\sum_{a=1}^{2}\frac{\partial^2 H}{\partial p_r\,\partial {\mathbf S}_{a}}\cdot{\boldsymbol {\mathcal T}}_{a}\,,\nonumber\\
\ddot \phi &=& \{\{\phi,H\},H\}
+\frac{\partial^2 H}{\partial p_\phi\,\partial p_r}\,{\mathcal F}_r
+\frac{\partial^2 H}{\partial p_\phi^2}\,{\mathcal F}_\phi\nonumber\\
&+& \sum_{a=1}^{2}\frac{\partial^2 H}{\partial p_\phi\,\partial {\mathbf S}_{a}}\cdot{\boldsymbol {\mathcal T}}_{a}\,,
\eea
namely
\beq
\ddot x^i =\{\{x^i,H\},H\}+Q^{ij}{\mathcal F}_j+\sum_{a=1}^{2}\frac{\partial^2 H}{\partial p_i\,\partial {\mathbf S}_{a}}\cdot{\boldsymbol {\mathcal T}}_{a}\,,
\eeq
where
\beq
Q^{ij}=\begin{pmatrix}
\frac{\partial^2 H}{\partial p_r^2} & \frac{\partial^2 H}{\partial p_r\partial p_\phi} \\
 \frac{\partial^2 H}{\partial p_r\partial p_\phi} & \frac{\partial^2 H}{\partial p_\phi^2}\\
\end{pmatrix}
\eeq
denotes the Hessian matrix of the Hamiltonian with respect to the momenta. 
\begin{widetext}

Explicitly, the conservative parts read
\bea
\label{cons_parts}
\{\{r,H\},H\}&=&\frac{\partial^2 H}{\partial p_r\,\partial r}\frac{\partial H}{\partial p_r}
-\frac{\partial^2 H}{\partial p_r^2}\frac{\partial H}{\partial r}
+\frac{\partial^2 H}{\partial p_r\,\partial \phi}\frac{\partial H}{\partial p_\phi}
-\frac{\partial^2 H}{\partial p_r\,\partial p_\phi}\frac{\partial H}{\partial \phi}
+\sum_{{a}=1}^{2}\frac{\partial {\boldsymbol\Omega}_{a}}{\partial p_r}\cdot
\left({\boldsymbol\Omega}_{a}\times{\mathbf S}_{a}\right)\,,\nonumber\\
\{\{\phi,H\},H\}&=&\frac{\partial^2 H}{\partial p_\phi\,\partial r}\frac{\partial H}{\partial p_r}
-\frac{\partial^2 H}{\partial p_\phi\,\partial p_r}\frac{\partial H}{\partial r}
+\frac{\partial^2 H}{\partial p_\phi\,\partial \phi}\frac{\partial H}{\partial p_\phi}
-\frac{\partial^2 H}{\partial p_\phi^2}\frac{\partial H}{\partial \phi}
+\sum_{{a}=1}^{2}\frac{\partial {\boldsymbol\Omega}_{a}}{\partial p_\phi}\cdot
\left({\boldsymbol\Omega}_{a}\times{\mathbf S}_{a}\right)\,,
\eea
with ${\boldsymbol\Omega}_{a}=\partial H/\partial{\mathbf S}_{a}$.
\end{widetext}

We will work in (modified)  harmonic coordinates, where it is standard to use ${\mathbf v}$ instead of ${\mathbf p}$ and the Lagrangian point of view is used in place of the Hamiltonian one (see Sec.~\ref{sec:ham_to_lag}); the harmonic-coordinate accelerations and conserved quantities used in this work are collected in Appendices~\ref{app:acc} and \ref{app:cons}.
As we will see, for aligned spins what really matters in the description of the system is only the orbital motion, the spin values being absorbed in a redefinition of orbital parameters like the eccentricity and the semi-major axis (see Sec.~\ref{sec:cons} and Appendix~\ref{orb_elem}).

The system radiates gravitational energy, angular momentum and linear momentum.
Following a  balance approach, the energy and angular momentum losses of the system in the near zone should be balanced by the corresponding radiated energy and angular momentum fluxes at infinity in the form of gravitational waves, which we will denote below by $\Phi_E$ and $\Phi_J$, respectively (Sec.~\ref{sec:flux} and Table~\ref{EJ_fluxes}).

The balance equations must also take into account the presence of Schott terms, which represent additional contributions to the energy and angular momentum of the system due to its interaction with the radiation field.
The final set of equations is given by
\bea
\label{balance_laws}
\frac{dE_{\rm sys}}{dt}+\frac{dE_{\rm Schott}}{dt}&=& -\Phi_E\,,\nonumber\\
\frac{dJ_{\rm sys}}{dt}+\frac{dJ_{\rm Schott}}{dt}&=& -\Phi_J\,,
\eea
where $E_{\rm sys}$ and $J_{\rm sys}$ denote the energy and angular momentum of the system, respectively, and $E_{\rm Schott}$ and $J_{\rm Schott}$ the associated Schott terms [see Sec.~\ref{balance}, Eqs.~\eqref{EJ_sys_def} and \eqref{Schott_terms}].

The end point is a \emph{local} acceleration  [Eqs.~\eqref{a_rr_SO_NLO}--\eqref{a_rr_SSS_LO}], a function of $(r,\dot r,\dot \phi,\text{spin})$, with
numerical coefficients fixed by balance with the emitted radiation, up to the residual gauge
freedom. With it we will compute the dissipative observables of hyperbolic scattering at
the orders considered here: the radiated energy and angular momentum [Eqs.~\eqref{deltaE_SO_b_full}--\eqref{deltaL_SSS_b_full}].
We will also compute  the radiative contribution to the scattering angle (by using the Bini--Damour linear response formula~\cite{Bini:2012ji}).  

Throughout this work we assume the spins  to be {\it constant} (in both  magnitude and direction, i.e., nonprecessing) and aligned with the $z$ axis,
\beq
{\mathbf S}_1=S_1 \, \hat{\bm z}\,,\qquad {\mathbf S}_2=S_2 \, \hat{\bm z}\,.
\eeq
The paper is organized as follows. In Sec.~\ref{sec:ham_to_lag} we recall how a dissipative Hamiltonian system with spins is mapped into a Lagrangian one, and how the radiation-reaction force transforms under the change of variables to harmonic coordinates. In Sec.~\ref{sec:acc} we collect the harmonic-coordinate relative acceleration and introduce the parametrized radiation-reaction accelerations linear (at NLO), quadratic and cubic in spin (Sec.~\ref{sec:acc_rr_spin}). In Secs.~\ref{sec:cons} and \ref{sec:flux} we recall the conserved energy and angular momentum, the quasi-Keplerian description of the conservative orbit and the MPM fluxes, and in Sec.~\ref{balance} the balance equations, together with the resulting constraints on the radiation-reaction coefficients. Our results are listed in Sec.~\ref{results} and discussed in Sec.~\ref{sec:discussion}. The Appendices collect the explicit expressions used in the computation: the accelerations (Appendix~\ref{app:acc}), the conserved energy and angular momentum (Appendix~\ref{app:cons}), the orbital elements of the quasi-Keplerian representation (Appendix~\ref{orb_elem}), and the leading-order PM radiated energy of Ref.~\cite{Riva:2022fru} used for comparison (Appendix~\ref{app:amp}). The state of the art of PM radiative results with spin is reviewed in Sec.~\ref{sec:soa}.

We notice that a big effort to include higher-order spin effects following a PN approach in the dynamics of a two-body system was initiated long ago in harmonic coordinates by Ref.~\cite{Will:2005sn}, and has since been continued in harmonic coordinates~\cite{Wang:2007ntb} and within the effective field theory (EFT) approach~\cite{Maia:2017gxn,Maia:2017yok}.
In the last few years, instead, analogous computations but following a PM approach have started providing resummed PN expressions, see, e.g.,  Refs.~\cite{Riva:2022fru,Jakobsen:2023hig}.

\section{The CM relative acceleration of the system}
\label{sec:acc}

The relative acceleration ${\mathbf a}={\mathbf a}_1-{\mathbf a}_2$ of the system has the following  PN-expanded form (the explicit expressions of the various terms are collected in Appendix~\ref{app:acc})
\begin{widetext}
\begin{eqnarray}
\label{a_rel_all}
{\mathbf a}&=& \left({\mathbf a}_{\rm N}+\eta^2 {\mathbf a}_{\rm 1PN}+\eta^4 {\mathbf a}_{\rm 2PN}+\eta^6 {\mathbf a}_{\rm 3PN}+\eta^8 {\mathbf a}_{\rm 4PN}^{\rm inst}+\ldots \right)\nonumber\\
&+& \eta^3 \epsilon \left({\mathbf a}_{\rm SO}^{\rm LO}+\eta^2 {\mathbf a}_{\rm SO}^{\rm NLO}+\eta^4 {\mathbf a}_{\rm SO}^{\rm NNLO}+\ldots\right)\nonumber\\
&+& \eta^4 \epsilon^2 \left({\mathbf a}_{\rm SS}^{\rm LO}+\eta^2 {\mathbf a}_{\rm SS}^{\rm NLO}+\ldots  \right)
+ \eta^7 \epsilon^3\, {\mathbf a}_{\rm SSS}^{\rm LO}+\eta^8 \epsilon^4\, {\mathbf a}_{\rm SSSS}^{\rm LO}+\ldots\nonumber\\
&+& \eta^5 \Big[\left({\mathbf a}_{\rm rr}^{\rm LO}+\eta^2 {\mathbf a}_{\rm rr}^{\rm NLO}+\ldots\right)
+\eta^3\epsilon\left({\mathbf a}_{\rm rr,SO}^{\rm LO}+\eta^2 {\mathbf a}_{\rm rr,SO}^{\rm NLO}+\ldots\right)
+\eta^4\epsilon^2\left({\mathbf a}_{\rm rr,SS}^{\rm LO}+\ldots\right)+\eta^7\epsilon^3 \left({\mathbf a}_{\rm rr,SSS}^{\rm LO}+\ldots\right)\Big]\nonumber\\
&+& \eta^8 \left( {\mathbf a}_{\rm tail}^{\rm LO}+\eta^2  {\mathbf a}_{\rm tail}^{\rm NLO}+\ldots\right)
+\eta^{11}\epsilon\, {\mathbf a}_{\rm tail,SO}^{\rm LO}+\ldots
\end{eqnarray}
\end{widetext}
where $\epsilon$ counts the powers of spin, while $\eta$  is the PN bookkeeping parameter. We summarize in Tables \ref{acc_terms} and \ref{acc_terms_rad} the various acceleration terms entering the above expression, including a reference to published papers where one can find their explicit expressions.
Table~\ref{acc_terms} lists only harmonic-coordinate results. The conservative spin dynamics is also known in other gauges: in the canonical ADM formalism~\cite{Steinhoff:2008zr}, at NLO in the spin-orbit~\cite{Damour:2007nc} and spin-spin~\cite{Steinhoff:2007mb,Steinhoff:2008ji} sectors and at higher orders in spin~\cite{Hergt:2007ha,Hergt:2008jn}; within the EFT approach~\cite{Levi:2015msa}, up to NNLO in the spin-orbit~\cite{Levi:2015uxa} and spin-squared~\cite{Levi:2015ixa} sectors and, at LO, up to quartic order in spin~\cite{Levi:2014gsa}; and from the $S$ matrix~\cite{Vaidya:2014kza}. These results have been recently used, e.g., to determine the innermost stable circular orbit of spinning binaries at the 4PN order~\cite{Blanchet:2026wwa} (see also Ref.~\cite{Tessmer:2012xr}).

    \begin{table}[t]
\caption{\label{acc_terms} Harmonic coordinates, conservative relative accelerations at various PN orders, including spin contributions (up to spin$^3$). The last entry of each row gives the Table of Appendix~\ref{app:acc} (or the equation) where the expression used in this work is reported. }
\begin{ruledtabular}
\begin{tabular}{ll}
${\mathbf a}_{\rm N}, {\mathbf a}_{\rm 1PN}, {\mathbf a}_{\rm 2PN} $&\\ 
${\mathbf a}_{\rm 3PN}^{\rm mh}, {\mathbf a}_{\rm 4PN}^{\rm inst, tail (cons)}$ &  Ref.~\cite{Blanchet:2024mnz}, Eqs.~(361)--(362); Table~\ref{acc_all}\\ 
${\mathbf a}_{\rm SO}^{\rm LO}$& Ref.~\cite{Kidder:1995zr}, Eq.~(2.2c); Table~\ref{acc_SO}\\
${\mathbf a}_{\rm SO}^{\rm NLO}$& Ref.~\cite{Faye:2006gx}, Eq.~(5.7b); Table~\ref{acc_SO}\\ 
${\mathbf a}_{\rm SO}^{\rm NNLO}$& Refs.~\cite{Marsat:2012fn,Bohe:2012mr}, Eqs.~(3.8a), (3.8b)\\
&\,\, of Ref.~\cite{Bohe:2012mr}; Table~\ref{acc_SO}\\ 
${\mathbf a}_{\rm SS}^{\rm LO}$ & Ref.~\cite{Kidder:1995zr}, Eq.~(2.2e); Table~\ref{acc_SS}\\ 
${\mathbf a}_{\rm SS}^{\rm NLO}$& Ref.~\cite{Bohe:2015ana}, Eq.~(A3); Table~\ref{acc_SS}\\
${\mathbf a}_{\rm SSS}^{\rm LO}$& Ref.~\cite{Marsat:2014xea}, Eq.~(5.13); Table~\ref{acc_SSS}\\
\end{tabular}
\end{ruledtabular}
\end{table}

\begin{table}[t]
\caption{\label{acc_terms_rad} Harmonic coordinates, dissipative relative accelerations at various PN orders, including orbital radiation-reaction and spin contributions (up to spin$^3$).  The last entry of each row gives the Table of Appendix~\ref{app:acc} (or the equation) where the expression used in this work is reported. Note that several higher-order-in-spin accelerations exist  in coordinates different from harmonic coordinates (e.g. ADM or EFT coordinates), and are not included in the Table because they are not of interest here.}
\begin{ruledtabular}
\begin{tabular}{ll}
${\mathbf a}_{\rm rr\,, orb}^{\rm LO}$ & Ref.~\cite{Damour:1981bh}, Eq.~(5a); Table~\ref{acc_rr}\\ 
${\mathbf a}_{\rm rr\,, orb}^{\rm NLO}$& Ref.~\cite{Nissanke:2004er}, Eq.~(5.9); Table~\ref{acc_rr}\\ 
${\mathbf a}_{\rm rr,SO}^{\rm LO}$ & Ref.~\cite{Will:2005sn}, Eq.~(B4b); Table~\ref{acc_rr} \\ 
${\mathbf a}_{\rm rr,SO}^{\rm NLO}$& this work, Eq.~ \eqref{a_rr_SO_NLO} \\
${\mathbf a}_{\rm rr,SO}^{\rm NNLO}$& --- \\
${\mathbf a}_{\rm rr,SS}^{\rm LO}$&  $S_1S_2$ part: Ref.~\cite{Wang:2007ntb}, Table~\ref{acc_rr};\\
 & EFT, Burke-Thorne coords: Ref.~\cite{Maia:2017yok};\\
 & $S_1^2$, $S_2^2$: this work, Eq.~\eqref{a_rr_SS_LO}\\ 
${\mathbf a}_{\rm rr,SS}^{\rm NLO}$&   this work, Eq.~\eqref{a_rr_SS_NLO}\\ 
${\mathbf a}_{\rm rr,SSS}^{\rm LO}$&   this work, Eq.~\eqref{a_rr_SSS_LO}\\
${\mathbf a}_{\rm tail,rr}^{\rm LO}$, ${\mathbf a}_{\rm tail,rr}^{\rm NLO}$ & Ref.~\cite{Blanchet:2024mnz}, Eq.~(361b)
\end{tabular}
\end{ruledtabular}
\end{table}

Besides the $\eta$--$\epsilon$ decomposition of the relative acceleration,  one can also consider its split  into conservative and radiation-reaction parts
\bea
{\mathbf a}&=& {\mathbf a}_{\rm cons}+{\mathbf a}_{\rm rr}\,,
\eea
with both terms (cons and rr) including spin corrections. At the accuracy needed here we then find
\bea
{\mathbf a}_{\rm cons}&=& {\mathbf a}_{\rm N}+\eta^2 {\mathbf a}_{\rm 1PN}+\eta^4 {\mathbf a}_{\rm 2PN}+\eta^6 {\mathbf a}_{\rm 3PN}\nonumber\\
&+& \eta^8 ({\mathbf a}_{\rm 4PN}^{\rm inst}+{\mathbf a}_{\rm tail, cons}^{\rm LO})\nonumber\\
&+& \eta^3 \epsilon \left({\mathbf a}_{\rm SO}^{\rm LO}+\eta^2 {\mathbf a}_{\rm SO}^{\rm NLO}+\eta^4 {\mathbf a}_{\rm SO}^{\rm NNLO}\right)\nonumber\\
&+& \eta^4\epsilon^2\left({\mathbf a}_{\rm SS}^{\rm LO}+\eta^2{\mathbf a}_{\rm SS}^{\rm NLO}\right)+\eta^7\epsilon^3\,{\mathbf a}_{\rm SSS}^{\rm LO}\,,\nonumber\\
{\mathbf a}_{\rm rr}&=& \eta^5 \Big[\left({\mathbf a}_{\rm rr}^{\rm LO}+\eta^2 {\mathbf a}_{\rm rr}^{\rm NLO}\right)+\eta^3\left(\epsilon\, {\mathbf a}_{\rm rr,SO}^{\rm LO}+  {\mathbf a}_{\rm tail, rr}^{\rm LO}\right)\nonumber\\
&+&  \eta^4\epsilon^2\,{\mathbf a}_{\rm rr,SS}^{\rm LO}+\eta^5\epsilon\,{\mathbf a}_{\rm rr,SO}^{\rm NLO}+\eta^6\epsilon^2\,{\mathbf a}_{\rm rr,SS}^{\rm NLO}\nonumber\\
&+& \eta^7\epsilon^3\,{\mathbf a}_{\rm rr,SSS}^{\rm LO}\Big]
\,,
\eea
where ${\mathbf a}_{\rm tail,cons}^{\rm LO}$ and ${\mathbf a}_{\rm tail,rr}^{\rm LO}$ denote the conservative and dissipative parts of the LO tail acceleration, and the NLO spin-orbit, spin-spin and cubic-in-spin terms have been added to include the sectors considered below. All the conservative orbital accelerations (except for tails) have the structure (see Table~\ref{acc_all})
\beq
{\mathbf a}_{\rm nPN}=-\frac{M}{r^2}[A_{\rm nPN} {\mathbf n}+B_{\rm nPN} {\mathbf v}]\,,
\eeq
with $A_{\rm 0PN}=1$, $B_{\rm 0PN}=0$ (so that the total acceleration reads $-\frac{M}{r^2}[(1+A){\mathbf n}+B{\mathbf v}]$ with $A=\sum_{n\geq1}A_{\rm nPN}$, $B=\sum_{n\geq1}B_{\rm nPN}$), whereas the orbital rr accelerations are of the type
\beq
{\mathbf a}_{\rm rr, nPN}=-\frac{M}{r^2}[ A_{\rm nPN} {\mathbf n}+B_{\rm nPN} {\mathbf v}]\,,
\eeq
where $A_{\rm nPN}$ is proportional to $\dot r$ (see Table~\ref{acc_rr}). Conservative accelerations at various orders in spin  (Tables~\ref{acc_SO}--\ref{acc_SSS}) retain the proper PN structure and polynomiality in spin, up to degree corresponding to the maximal spin power involved.

\subsection{Radiation-reaction acceleration linear, quadratic and cubic in spin}
\label{sec:acc_rr_spin}

Spin corrections to the radiation-reaction accelerations are largely unknown when working in harmonic coordinates.
In the present work  we parametrize the following terms with undetermined coefficients
\bea
&& {\mathbf a}_ {\rm rr, SO, NLO}\,, \nonumber\\
&& {\mathbf a}_ {\rm rr, SS, LO} \,\, (\hbox{self part or terms}\,\,  S_1^2, S_2^2)\,,\nonumber\\
&& {\mathbf a}_ {\rm rr, SS, NLO}\,, \nonumber\\
&& {\mathbf a}_ {\rm rr, SSS, LO}\,.
\eea

\begin{widetext}

Let us limit our considerations to the case of  aligned spins, $(\mathbf n\cdot\mathbf S_{a})=0=(\mathbf v\cdot\mathbf S_{a})$ and $\mathbf S_1\cdot\mathbf S_2=\nu[(1-2\nu)SS_*-\nu(S^2+S_*^2)]/(1-4\nu)$.

\begin{enumerate}
\item The leading order spin-orbit contribution ${\mathbf a}_{\rm rr,SO}^{\rm LO}$ is fully known (Ref.~\cite{Will:2005sn}; see Table~\ref{acc_rr}).
    \item NLO spin-orbit (64 coefficients)
\begin{align}
\label{a_rr_SO_NLO}\mathbf a_{\rm rr,\rm SO}^{\rm NLO}&=\frac{\nu}{r^4}\Big\{(\mathbf n\times\hat{\mathbf z})\Big[D_1v^6+D_2v^4\rd^2+D_3v^2\rd^4+D_4\rd^6+\big(D_5v^4+D_6v^2\rd^2+D_7\rd^4\big)\frac1r\nonumber\\
&\qquad+\big(D_8v^2+D_9\rd^2\big)\frac1{r^2}+\frac{D_{10}}{r^3}\Big]\nonumber\\
&\qquad+ r \rd\dot\phi\,\mathbf n\Big[D_{11}v^4+D_{12}v^2\rd^2+D_{13}\rd^4+\big(D_{14}v^2+D_{15}\rd^2\big)\frac1r+\frac{D_{16}}{r^2}\Big]\Big\}\,,\\
D_k&=\sum_{j=1}^2\big(d^{(0)}_{k,j}+d^{(1)}_{k,j}\nu\big)\{S,S_*\}_j\,,\qquad k=1,\dots,16\,,
\end{align}
\item The leading-order spin-spin contribution ${\mathbf a}_{\rm rr,SS}^{\rm LO}={\mathbf a}_{\rm rr,S_1S_2}^{\rm LO}+{\mathbf a}_{\rm rr,S_1^2,S_2^2}^{\rm LO}$ (see the last two rows of Table~\ref{acc_rr}), rewritten  in terms of the spin variables $S$ and $S_*$, is parametrized with 6 unknown coefficients
\bea
\label{a_rr_SS_param}
{\mathbf a}_{\rm rr,SS}^{\rm LO}&=&\frac{\nu}{(1-4\nu)\,r^5}\bigg\{\mathbf n\,\dot r\bigg[\big(S^2{+}S_*^2\big)\Big(\big(99\nu{+}(1{-}2\nu)\alpha_1\big)v^2{+}\big({-}287\nu{+}(1{-}2\nu)\alpha_2\big)\dot r^2{+}\Big({-}\frac{541}{5}\nu{+}(1{-}2\nu)\alpha_3\Big)\frac{M}{r}\Big)\nonumber\\
&+&S S_*\Big(\big(-99(1-2\nu)-4\nu\alpha_1\big)v^2+\big(287(1-2\nu)-4\nu\alpha_2\big)\dot r^2+\Big(\frac{541}{5}(1-2\nu)-4\nu\alpha_3\Big)\frac{M}{r}\Big)\bigg]\nonumber\\
&+&\mathbf v\bigg[\big(S^2+S_*^2\big)\Big(\Big(-\frac{171}{5}\nu+(1-2\nu)\beta_1\Big)v^2+\big(195\nu+(1-2\nu)\beta_2\big)\dot r^2+\big(67\nu+(1-2\nu)\beta_3\big)\frac{M}{r}\Big)\nonumber\\
&+&S S_*\Big(\Big(\frac{171}{5}(1-2\nu)-4\nu\beta_1\Big)v^2+\big(-195(1-2\nu)-4\nu\beta_2\big)\dot r^2+\big(-67(1-2\nu)-4\nu\beta_3\big)\frac{M}{r}\Big)\bigg]\bigg\}\,.
\eea
The following values (a new result obtained in the present work)
\bea
\label{alpha_beta_fix}
\alpha_1 &=& \frac{354}{5}-\alpha_3+2\beta_3\,, \nonumber\\
\beta_1 &=& -\frac{86}{5}-\beta_3\,,\nonumber\\
\alpha_2 &=& -\frac{686}{5}+\frac{7}{3}\,\alpha_3-\frac{14}{3}\,\beta_3\,, \nonumber\\
\beta_2 &=& 74+5\beta_3\,,
\eea
will be obtained by  matching the leading-PN terms of the energy and angular momentum losses of Sec.~\ref{results} to the MPM results of Ref.~\cite{Bini:2026oie} (see also Sec.~\ref{balance}), 
leading to the final result
\bea
\label{a_rr_SS_LO}
{\mathbf a}_{\rm rr,SS}^{\rm LO}&=&\frac{\nu}{(1-4\nu)\,r^5}\bigg\{\mathbf n\,\dot r\bigg[\big(S^2+S_*^2\big)\Big(\Big(\frac{354}{5}-\frac{213}{5}\nu\Big)v^2-\Big(\frac{686}{5}+\frac{63}{5}\nu\Big)\dot r^2-\frac{541}{5}\nu\frac{M}{r}\Big)\nonumber\\
&+&S S_*\Big(-\Big(99+\frac{426}{5}\nu\Big)v^2+\Big(287-\frac{126}{5}\nu\Big)\dot r^2+\frac{541}{5}(1-2\nu)\frac{M}{r}\Big)\bigg]\nonumber\\
&+&\mathbf v\bigg[\big(S^2+S_*^2\big)\Big(\Big(-\frac{86}{5}+\frac{1}{5}\nu\Big)v^2+(74+47\nu)\dot r^2+67\nu\frac{M}{r}\Big)\nonumber\\
&+&S S_*\Big(\Big(\frac{171}{5}+\frac{2}{5}\nu\Big)v^2-(195-94\nu)\dot r^2-67(1-2\nu)\frac{M}{r}\Big)\bigg]\bigg\}\nonumber\\
&+&\frac{\nu\big[(1-2\nu)(S^2+S_*^2)-4\nu\,SS_*\big]}{(1-4\nu)\,r^5}\bigg\{\alpha_3\,\mathbf n\,\dot r\Big(-v^2+\frac{7}{3}\dot r^2+\frac{M}{r}\Big)\nonumber\\
&+&\beta_3\Big[\mathbf n\,\dot r\Big(2v^2-\frac{14}{3}\dot r^2\Big)+\mathbf v\Big(-v^2+5\dot r^2+\frac{M}{r}\Big)\Big]\bigg\}\,.
\eea

\item NLO spin-spin ($36\times 3=108$ coefficients)
\begin{align}
\label{a_rr_SS_NLO}
{\mathbf a}_{\rm rr,SS}^{\rm NLO}&=\frac{\nu}{(1-4\nu)\,r^5}\Big\{\rd\,\mathbf n\Big[E_1v^4+E_2v^2\rd^2+E_3\rd^4+\big(E_4v^2+E_5\rd^2\big)\frac1r+\frac{E_6}{r^2}\Big]\nonumber\\
&\qquad+\mathbf v\Big[E_7v^4+E_8v^2\rd^2+E_9\rd^4+\big(E_{10}v^2+E_{11}\rd^2\big)\frac1r+\frac{E_{12}}{r^2}\Big]\Big\}\,,\\
E_k&=\sum_{j=1}^3\big(e^{(0)}_{k,j}+e^{(1)}_{k,j}\nu+e^{(2)}_{k,j}\nu^2\big)\{S^2,SS_*,S_*^2\}_j\,,\qquad k=1,\dots,12\,.
\end{align}
\item LO spin-spin-spin ($18\times 4=72$ coefficients)
\begin{align}
\label{a_rr_SSS_LO}
\mathbf a_{\rm rr,SSS}^{\rm LO}&=\frac{\nu}{(1-4\nu)\,r^6}\Big\{(\mathbf n\times\hat{\mathbf z})\Big[C_1v^4+C_2v^2\rd^2+C_3\rd^4+\big(C_4v^2+C_5\rd^2\big)\frac1r+\frac{C_6}{r^2}\Big]\nonumber\\
&\qquad+r\rd\,\dot \phi\,\mathbf n\Big[C_7v^2+C_8\rd^2+\frac{C_9}{r}\Big]\Big\}\,,\\
C_k&=\sum_{j=1}^4\big(c^{(0)}_{k,j}+c^{(1)}_{k,j}\nu\big)\{S^3,S^2S_*,SS_*^2,S_*^3\}_j\,,\qquad k=1,\dots,9\,,
\end{align}
The numerical coefficients $d^{(i)}_{k,j}$, $e^{(i)}_{k,j}$ and $c^{(i)}_{k,j}$ do not depend on $\nu$. 
\end{enumerate}
\end{widetext}
 Since these coefficients appear in the radiation reaction relative acceleration they will also appear in the energy enclosed by the system, denoted by $E_{\rm sys}$ above, as well as in the angular momentum, denoted by $J_{\rm sys}$ [see Eqs.~\eqref{EJ_sys_def}]. The number of such coefficients effectively entering $E_{\rm sys}$ and $J_{\rm sys}$ is however smaller than their total number, because many (gauge) contributions integrate to zero when evaluated along hyperboliclike orbits. Imposing $E_{\rm sys}=-E_{\rm rad}$ and $J_{\rm sys}=-J_{\rm rad}$, with the radiated quantities computed from the fluxes, yields relations among these coefficients.
 
In the end, the strategy of the computation of the unknown coefficients is the following.

\begin{enumerate}
\item Using the conservative accelerations (Tables~\ref{acc_all}--\ref{acc_SSS}) we completely determine the conservative orbit at 3.5PN and up to $O(S^3)$ included (Sec.~\ref{sec:cons} and Appendix~\ref{orb_elem});
\item Integrating along the conservative orbit the (known or parametrized) relative radiation-reaction acceleration  [Table~\ref{acc_rr} and Eqs.~\eqref{a_rr_SO_NLO}--\eqref{a_rr_SSS_LO}] at the above accuracy (3.5PN and up to $O(S^3)$), we determine the mechanical losses of energy and angular momentum of the system [Eqs.~\eqref{EJ_sys_def}]; 
\item  Integrating along the conservative orbit the energy and angular momentum fluxes (Table~\ref{EJ_fluxes}), we determine the radiated energy and angular momentum;
\item Using the balance laws for energy and angular momentum, Eq.~\eqref{balance_laws}, we find a number of relations among the unknown coefficients, listed in Sec.~\ref{balance}. For example, we fix four of the six unknown coefficients in the leading-order radiation-reaction acceleration quadratic in spin, ${\mathbf a}_{\rm rr, SS}^{\rm LO}$, Eq.~\eqref{alpha_beta_fix}. Overall, 126 of the 250 coefficients are fixed (see Sec.~\ref{balance}).
\end{enumerate}

The integrated fluxes and the parametrized radiation-reaction accelerations are new results of the present work.

\section{The conserved energy and angular momentum of the system including spin corrections}
\label{sec:cons}

The conserved energy is formally given by
\bea
E^{\rm cons}&=& E_{\rm N}+\eta^2 E_{\rm 1PN}+\eta^4 E_{\rm 2PN}+\eta^6 E_{\rm 3PN}\nonumber\\
&+& \eta^8 (E_{\rm 4PN}^{\rm inst}+E_{\rm tail, cons}^{\rm LO})\nonumber\\
&+& \eta^3 \epsilon \left(E_{\rm SO}^{\rm LO}+\eta^2 E_{\rm SO}^{\rm NLO}+\eta^4 E_{\rm SO}^{\rm NNLO}\right)\nonumber\\
&+& \eta^4\epsilon^2\left(E_{\rm SS}^{\rm LO}+\eta^2E_{\rm SS}^{\rm NLO}\right)+\eta^7\epsilon^3E_{\rm SSS}^{\rm LO} \,.
\eea
Apart from  the 4PN and tail contributions ($O(\eta^8)$, not needed  at the accuracy considered here), all the other terms are known and are listed for convenience in  Table \ref{E_cons} of Appendix~\ref{app:cons}.

Similar considerations hold for the conserved orbital angular momentum, whose contributions are listed in Table~\ref{J_cons}.

\subsection{The 3.5PN quasi-Keplerian representation of the orbit}
The quasi-Keplerian representation of the orbit reads
\bea
\label{QK}
r &=&  a_r\bigl( e_r \cosh {\bar v} - 1\bigr)\,,\nonumber\\
n(t-t_0)&=&\ell  =  e_t \sinh {\bar v} - {\bar v} +  {f}_t\, V  + {g}_t \sin  V  \nonumber\\
&+&  {h}_t \sin 2  V +  {i}_t \sin 3 V  \,,\nonumber\\
\phi -\phi_0&=&   +
{K}\Bigl[ V  +  {f}_\phi \sin 2  V  +  {g}_\phi \sin 3  V \nonumber\\
&+&   {h}_\phi \sin 4  V  +  {i}_\phi \sin 5  V \Bigr]\,,
\eea
where
\beq
V=2 \arctan\Biggl[\sqrt{\frac{ e_\phi+1}{ e_\phi-1}}\tanh \left(\frac{{\bar v}}{2}\right) \Biggr]\,.
\eeq
Here we denote the eccentric anomaly by $\bar v$ to avoid confusion with the velocity.
All the orbital parameters can be expressed in terms of the conserved energy ($E$) and angular momentum ($J$) as well as the constant spin variables $S,S_*$ (see Tables~\ref{n_K} and \ref{orb_par}).
Equivalently, instead of $E$ and $J$ one can use two of the orbital parameters in the above list which have a nonvanishing Newtonian limit, e.g., $a_r$ and $e_r$.

The orbital elements can then be expressed in terms of the conserved energy and orbital angular momentum by using the relations
\bea
a_r &=& a_r(\bar E, L; \nu, S, S_*)\,,\nonumber\\
e_r &=& e_r(\bar E, L; \nu, S, S_*)\,,
\eea
which  are given  in Appendix~\ref{orb_elem}, Eqs.~\eqref{ar_of_EL} and \eqref{er_of_EL}; the inverse relations are Eqs.~\eqref{Ebar_of_ae} and \eqref{L_of_ae}.

\section{Radiated energy and angular momentum fluxes via MPM radiative moments and the conservative orbit}
\label{sec:flux}

According to the multipolar-post-Minkowskian (MPM) formalism, the radiative fluxes of energy ($\Phi_E$), linear momentum ($\Phi_{P_i}$) and angular momentum ($\Phi_J$) are expressed in terms of the radiative multipole moments, in turn determined by the source multipole moments \cite{Blanchet:1985sp,Blanchet:1987wq,Blanchet:1989ki,Damour:1990ji,Blanchet:1998in,Poujade:2001ie}.

Their  expressions are formally given by
\bea
\Phi_X&=&\eta^5 \left[\Phi_X^{\rm N}+\eta^2\Phi_X^{\rm 1PN}+\eta^3\epsilon \Phi_X^{\rm SO,LO}\right.\nonumber\\
&+&
\eta^4 (\Phi_X^{\rm 2PN}+ \epsilon^2 \Phi_X^{\rm SS,LO})+ \eta^5 \epsilon \Phi_X^{\rm SO,NLO}\nonumber\\
&+&\eta^6 (\Phi_X^{\rm 3PN}+  \epsilon^2 \Phi_X^{\rm SS,NLO})\nonumber\\
&+&\left.  \eta^7 (\epsilon \Phi_X^{\rm SO,NNLO}+  \epsilon^3 \Phi_X^{\rm SSS,LO})+\ldots\right]
\,,
\eea
with $X=E,J,P_i$; tail contributions, starting at $O(\eta^3)$ relative to $\Phi_X^{\rm N}$ in the orbital sector and at $O(\epsilon\eta^6)$ in the spin-orbit sector~\cite{Blanchet:2011zv}, are not shown, since they do not affect the spin-dependent losses at the orders considered here.
The radiated linear momentum will not be considered in the following, since it affects the CM dynamics more than the relative one.

Apart from the orbital contributions to the energy and angular momentum losses (which can be found in Ref. \cite{Bini:2022enm} as computed along hyperboliclike orbits at the 3PN accuracy), the terms involving spin are summarized in Table \ref{EJ_fluxes}.

\begin{table*}[t]
\caption{\label{EJ_fluxes} Fluxes of energy and angular momentum in harmonic coordinates (CM frame, aligned spins, constant-magnitude spins). Middle column: general expression in terms of $r$, $\dot r$, $v$, $\mathbf n$. Right column: the same flux integrated along hyperboliclike orbits. Notation: $^{a}$ After correcting a misprint in Eq.~(39) of Ref.~\cite{Zhang:2024pfb}: the last bracket must read $-\tfrac{\delta M}{M}\boldsymbol\Delta[\dots]$.\\
$^{b}$ Computed from $\Phi_J=\tfrac{2}{5}\epsilon_{iab}I^{(2)}_{ac}I^{(3)}_{bc}+\tfrac{32}{45}\epsilon_{iab}J^{(2)}_{ac}J^{(3)}_{bc}$, with the spin contributions to the mass and current quadrupoles.\\
$^{c}$ Quasicircular orbits only; the tail-induced spin-orbit contributions are given in Refs.~\cite{Blanchet:2011zv,Marsat:2013caa}.}
\begin{ruledtabular}
\begin{tabular}{lll}
 & General expression & Along the hyperbolic orbit \\
\hline
$\Phi_E^{\rm SO,LO}$  & Refs.~\cite{Kidder:1995zr,Blanchet:2006gy} & Ref.~\cite{Bini:2023mdz}; also Ref.~\cite{Bini:2026oie} \\
$\Phi_E^{\rm SS,LO}$  & Refs.~\cite{Kidder:1995zr,Cho:2021mqw} & Ref.~\cite{Bini:2026oie}, Sec.~VI \\
$\Phi_E^{\rm SO,NLO}$ & Ref.~\cite{Blanchet:2006gy}, Eqs.~(5.9)--(5.12); Ref.~\cite{Zhang:2024pfb} & this work \\
$\Phi_E^{\rm SS,NLO}$ & Ref.~\cite{Cho:2021mqw} (ancillary file) & this work \\
$\Phi_E^{\rm SO,NNLO}$& Ref.~\cite{Bohe:2013cla}$^{c}$ & --- \\
$\Phi_E^{\rm SSS,LO}$ & Ref.~\cite{Marsat:2014xea}, Eq.~(6.11), with $\kappa_a=\lambda_a=1$ & this work \\
\hline
$\Phi_J^{\rm SO,LO}$  & Refs.~\cite{Kidder:1995zr,Zhang:2024pfb}$^{a}$ & Ref.~\cite{Bini:2023mdz}; also Ref.~\cite{Bini:2026oie} \\
$\Phi_J^{\rm SS,LO}$  & Refs.~\cite{Kidder:1995zr,Cho:2021mqw} & Ref.~\cite{Bini:2026oie}, Eqs.~(6.13)--(6.14) \\
$\Phi_J^{\rm SO,NLO}$ & Ref.~\cite{Zhang:2024pfb}, Eq.~(41) & this work \\
$\Phi_J^{\rm SS,NLO}$ & Ref.~\cite{Cho:2021mqw} (ancillary file) & this work \\
$\Phi_J^{\rm SO,NNLO}$& --- & --- \\
$\Phi_J^{\rm SSS,LO}$ & this work$^{b}$ & this work \\
\end{tabular}
\end{ruledtabular}
\end{table*} 

Integrating the fluxes over time along the hyperboliclike orbit then gives the total energy, the angular momentum and the linear momentum radiated (generically denoted as $X^{\rm rad}$) in gravitational waves during the scattering process, namely
\beq
X^{\rm rad}=\int_{-\infty}^\infty dt\,\Phi_X(t)\,.
\eeq
At leading PN order the spin-orbit corrections to the radiated quantities turn out to be formally of the type
\bea
\label{DeltaEJP_spin}
E^{\rm rad}_{\rm SO}&=& E^{\rm rad}_{\rm SO}{}^SS+E^{\rm rad}_{\rm SO}{}^{S_*}S_*
\,,\nonumber\\
J^{\rm rad}_{\rm SO}&=& J^{\rm rad}_{\rm SO}{}^SS+J^{\rm rad}_{\rm SO}{}^{S_*}S_*
\,,\nonumber\\
P_{y\rm SO}^{\rm rad}&=&P^{\rm rad}_{y\rm SO}{}^S S+P^{\rm rad}_{y \rm SO}{}^{S_*}S_*\,,
\eea
with $P^{\rm rad}{}_{x\rm SO}=0$ and all the coefficients explicitly given in Ref. \cite{Bini:2023mdz} as functions of $a_r$ and $e_r$ (see also Table~\ref{EJ_fluxes}).

One can equivalently express the orbital elements $a_r$ and $e_r$ in terms of gauge-invariant variables, i.e., the conserved energy and orbital angular momentum parameters $\bar E$ (or equivalently, the momentum at infinity, $p_\infty$) and $L$, by means of Eqs.~\eqref{Ebar_of_ae} and \eqref{L_of_ae} of Appendix~\ref{orb_elem}.

In order to compare with available PM-based results the radiative losses should then be written as series expansions in inverse powers of the  angular momentum, or, equivalently, of the impact parameter, by using the relation \cite{Vines:2017hyw,Vines:2018gqi}
\beq
\label{L_vs_b}
L=\frac{b\sqrt{\gamma^2-1}}{Mh}+\frac{h-1}{2m_1m_2 h}\big[(h-1)S+(h+1)S_*\big]\,,
\eeq
Recalling the notation  $a_{1,2}=S_{1,2}/m_{1,2}$ (spin lengths), $a_\pm= a_1\pm a_2$ and $P_{\rm cm}= \frac{M^2\nu\sqrt{\gamma^2-1}}{E}$, one has
\bea
L^{\rm phys}&=&b P_{\rm cm}+\frac{h-1}{2 h}\big[h (S+S_*)-(S-S_*)\big]\nonumber\\
&=&b P_{\rm cm}+\frac{h-1}{2 h}\big[E(a_1+a_2) -(m_1-m_2)(a_1-a_2)\big]\nonumber\\
&=&b P_{\rm cm}+\frac{E-M}{2 E}\big[Ea_+   -(m_1-m_2)a_-\big]\,,
\eea
where $h=\sqrt{1+2\nu(\gamma-1)}=E/M=1+\nu\bar E\eta^2$, and $\gamma=\sqrt{1+p_\infty^2\eta^2}$.
Using the relation between canonical ($b_c$) and covariant ($b$) impact parameter
\bea
\label{b_bc}
b\, P_{\rm cm}&=&b_{\rm c}\, P_{\rm cm} -\frac{E-M}{2E}\big[E\,a_+-(m_1-m_2)\,a_-\big]\,,
\eea
one finds
\beq
L^{\rm phys}=b_{\rm c}\, P_{\rm cm}\,.
\eeq

The corresponding PM-like expansions of $E^{\rm rad}_{\rm SO}$ and $J^{\rm rad}_{\rm SO}$ coincide, up to the sign, with the leading-PN terms of Eqs.~\eqref{deltaE_SO_b_full} and \eqref{deltaL_SO_b_full} below, where the mechanical losses $\Delta E^{\rm sys}=-E^{\rm rad}$ and $\Delta J^{\rm sys}=-J^{\rm rad}$ are given. For the linear momentum one finds~\cite{Bini:2023mdz}
\bea
\label{deltaPySO_b}
P^{\rm rad}_{y \rm SO}&=&-\frac{\nu^2(S-S_*)}{(m_1-m_2)}\left[\frac{2\pi p_\infty}{5b^4}+\frac{64}{9p_\infty b^5}\right.\nonumber\\
&+&\left.\frac{31\pi}{5p_\infty^3b^6}
+O\left(\frac{1}{b^7}\right)\right]\,,
\eea
with $(S-S_*)/\delta m=S_1/m_1-S_2/m_2$.

\section{The energy and angular momentum balance}\label{balance}

Since for aligned spins the radiation-reaction torques vanish identically (Sec.~\ref{sec:ham_to_lag}), let us consider  the energy balance in the form
\beq
E_{\rm sys}+\Delta E_{\rm Schott}+E_{\rm rad}=0\,,
\eeq
and the angular momentum balance
\beq
J_{\rm sys}+\Delta J_{\rm Schott}+J_{\rm rad}=0\,,
\eeq
where
\bea
E_{\rm rad}&=& \int dt \Phi_E\,,\nonumber\\
J_{\rm rad}&=& \int dt \Phi_J\,,\nonumber\\
E_{\rm sys}&=& \int dt \frac{\partial E^{\rm cons}}{\partial v^i} a_{\rm rr}^i\,,\nonumber\\
J_{\rm sys}&=& \int dt \frac{\partial J^{\rm cons}}{\partial v^i} a_{\rm rr}^i\,
\label{EJ_sys_def}.
\eea
with $E^{\rm cons}$ and $J^{\rm cons}$ given in Tables~\ref{E_cons} and \ref{J_cons}, and ${\mathbf a}_{\rm rr}$ in Table~\ref{acc_rr} and Eqs.~\eqref{a_rr_SO_NLO}--\eqref{a_rr_SSS_LO},
and $\Delta E_{\rm Schott}$, $\Delta J_{\rm Schott}$ denote the variations of the Schott terms between $t=-\infty$ and $t=+\infty$.
Note that the presence of torques  modifies $E_{\rm sys}$ and $J_{\rm sys}$ which become
\bea
E_{\rm sys}&=& \int dt\left[
\frac{\partial E^{\rm cons}}{\partial v^i} a_{\rm rr}^i+
\sum_a \frac{\partial E^{\rm cons}}{\partial {\mathbf S}_a}\cdot \boldsymbol{\mathcal T}_a\right]\,,\nonumber\\
J_{\rm sys}&=& \int dt \left[\frac{\partial J^{\rm cons}}{\partial v^i} a_{\rm rr}^i \right.\nonumber\\
&+&\left.
\sum_a \left(
\frac{\partial J^{\rm cons}}{\partial {\mathbf S}_a}\cdot {\boldsymbol {\mathcal T}}_a
+{\mathcal T}_a^z
\right)
\right]\,,
\eea
respectively. For generic spin orientations the additional terms do not vanish: in the orbit-averaged balance of bound eccentric orbits they remove the spurious spin-induced eccentricity of earlier treatments \cite{Morras:2026gzn}. For aligned spins they vanish, as shown in Sec.~\ref{sec:ham_to_lag}. The second effect identified in Ref.~\cite{Morras:2026gzn}, i.e., the radiation-reaction change of the spin-induced oscillation of $|{\mathbf L}|$ about its orbital mean, on which the orbital elements of bound orbits are defined, is also absent here: for aligned spins $\phi$ is cyclic and the orbital angular momentum is exactly conserved by the conservative dynamics; moreover, along hyperboliclike orbits the balance is imposed between the asymptotic states at $t\to\pm\infty$.

Before the present work, $E_{\rm rad}$ was known from the radiated flux $\Phi_E$ within  the MPM framework and for aligned spins  at linear order in spin (see, e.g., Ref. \cite{Racine:2008kj} for the ellipticlike orbits, and Ref. \cite{Bini:2023mdz} for the hyperboliclike orbits of interest in the present study), in both cases at the leading PN order.
$E_{\rm rad}$  and $J_{\rm rad}$ were  also known at quadratic order in spin, still at the leading PN order \cite{Bini:2026oie}.  Here we extend these results to next-to-leading PN order in the spin-orbit and spin-spin sectors, and compute the leading-order cubic-in-spin contributions (see Table~\ref{EJ_fluxes}).

From amplitude-based and worldline  calculations, instead, $E_{\rm rad}$ is known at $O(G^3)$~\cite{Herrmann:2021lqe}, $O(G^4)$~\cite{Dlapa:2022lmu} and  $O(G^5)$~\cite{Driesse:2026qiz} for the spinless part, and with spin up to $O(G^4)$ \cite{Jakobsen:2023hig}; counting each power of $a=S/m$ as a power of $GM$, the leading-order, $O(G^3)$, results of Ref.~\cite{Riva:2022fru} correspond to $O(G^4)$ for the linear-in-spin part and to $O(G^5)$ for the quadratic-in-spin part (see Appendix~\ref{app:amp}).

The Schott terms in harmonic coordinates are known only for their spinless part (see, e.g., Ref.~\cite{Bini:2026suo}):
\bea
E_{\mathrm{Schott}}&=& \frac{8}{5}\,\eta^5\,\frac{\nu^2 M^2}{r^2}\,\dot r\,v^2 \nonumber\\
& -&\frac{8}{5}\,\eta^7\,\frac{\nu^2 M^2}{r^2}\,\dot r\bigg[\left(\frac{271}{28}+6\nu\right)v^4\nonumber\\
&+& \left(\frac{79}{14}-\frac{92}{7}\,\nu\right)v^2\,\frac{M}{r}\nonumber \\
& -& \left(\frac{77}{4}+\frac{3}{2}\,\nu\right)v^2\,\dot r^2+\left(\frac{5}{42}+\frac{242}{21}\,\nu\right)\dot r^2\, \frac{M}{r} \nonumber \\
& +& 10\,\dot r^4+\left(\frac{16}{21}\,\nu-\frac{4}{21}\right) \frac{M^2}{r^2}\bigg]\,,
\nonumber\\
J_{\mathrm{Schott}}&=& -\frac{8}{5}\,\eta^5\,\nu^2\,\dot\phi \,\dot r  \nonumber\\
& -&\frac{8}{5}\,\eta^7\,\nu^2\,\dot\phi \,\dot r \bigg[\left(\frac{40}{3}-\frac{11}{21}\,\nu\right)v^2 \nonumber\\
& -&\left(\frac{439}{28}-\frac{18}{7}\,\nu\right)\dot r^2-\frac{17+169\,\nu}{21}\frac{M}{r}\bigg]\,
\label{Schott_terms}.
\eea
In this work we consider the LO and NLO terms in the orbital radiation-reaction (relative) acceleration (Table~\ref{acc_rr}), and include spin corrections to the RR acceleration, using undetermined coefficients where they are not known [Eqs.~\eqref{a_rr_SO_NLO}--\eqref{a_rr_SSS_LO}]; the balance allows us to determine some of them.

Note that the Schott terms (including their unknown spin corrections) do not contribute to the integrated balance along hyperboliclike orbits, being total time derivatives of quantities which vanish as $t\to\pm\infty$, where $r\to\infty$. They cannot therefore be used to constrain the coefficients of the RR acceleration in the scattering case.

Here, a number of undetermined parameters have been put in 
${\mathbf a}_{\rm rr, SO, NLO}$ [Eq.~\eqref{a_rr_SO_NLO}], 
${\mathbf a}_{\rm rr, SS, LO}$ (its parts $S_1^2$ and $S_2^2$, Eq.~\eqref{a_rr_SS_param}), 
${\mathbf a}_{\rm rr, SS, NLO}$ [Eq.~\eqref{a_rr_SS_NLO}], and 
${\mathbf a}_{\rm rr, SSS, LO}$ [Eq.~\eqref{a_rr_SSS_LO}], implying a corresponding set in 
$E_{\rm sys}$ and $J_{\rm sys}$. 

The comparison with the radiated losses fixes a number of such parameters and gives linear relations among the others. The resulting counting is summarized in Table~\ref{tab:counting}. Since the balance equations decouple order by order in $\epsilon$ and $\eta$, each sector can be dropped independently, the corresponding losses being then lost.

\begin{table}[ht]
\caption{\label{tab:counting} Number of coefficients of the parametrized RR accelerations (unknowns/fixed by the balance equations/free) for each sector, and totals for different choices of the sectors included. Without the six coefficients $\alpha_i,\beta_i$ of ${\mathbf a}_{\rm rr,SS}^{\rm LO}$ (4 fixed, 2 free) the totals of the first row become 244, 122 and 122.}
\begin{ruledtabular}
\begin{tabular}{lccc}
Sector & unknowns & fixed & free\\
\hline
SO NLO, Eq.~\eqref{a_rr_SO_NLO} & 64 & 28 & 36\\
SS LO, Eq.~\eqref{a_rr_SS_param} & 6 & 4 & 2\\
SS NLO, Eq.~\eqref{a_rr_SS_NLO} & 108 & 54 & 54\\
SSS LO, Eq.~\eqref{a_rr_SSS_LO} & 72 & 40 & 32\\
\hline
Total & 250 & 126 & 124\\
Without SSS LO & 178 & 86 & 92\\
Without SS NLO & 142 & 72 & 70\\
Without SSS LO and SS NLO & 70 & 32 & 38\\
\end{tabular}
\end{ruledtabular}
\end{table}

At SS LO ($\epsilon^2\eta^9$) the balance gives the four relations~\eqref{alpha_beta_fix}, which leave $\alpha_3$ and $\beta_3$ free. In the other sectors, at $\epsilon\,\eta^{10}$ (SO NLO), $\epsilon^2\eta^{11}$ (SS NLO) and $\epsilon^3\eta^{12}$ (SSS LO), all the relations have the same structure: each fixed coefficient equals a constant, depending at most on $\alpha_3$ and $\beta_3$, plus a linear combination of free coefficients of the same sector, with weights independent of the spin structure (index $j$) and of the power of $\nu$. Explicitly,
\bea
\label{rel_SO}
d^{(i)}_{k,j}&=&\mathcal{A}^{(i)}_{k,j}+\sum_m\lambda_{km}\,d^{(i)}_{m,j}\,,\nonumber\\
e^{(i)}_{k,j}&=&\mathcal{B}^{(i)}_{k,j}+\sum_m\mu_{km}\,e^{(i)}_{m,j}\,,\nonumber\\
\bar c_{k,j}&=&\mathcal{K}_{k,j}+\sum_m\rho_{km}\,\bar c_{m,j}\,,
\eea
with $\bar c_{k,j}\equiv c^{(0)}_{k,j}+\nu\, c^{(1)}_{k,j}$ and the indices as in Eqs.~\eqref{a_rr_SO_NLO}, \eqref{a_rr_SS_NLO} and \eqref{a_rr_SSS_LO}. The fixed coefficients are those with $k=4,7,9,10,13,15,16$ (SO NLO, 28 relations), $k=3,8,9,10,11,12$ (SS NLO, 54 relations) and $k=3,5,6,8,9$ (SSS LO, 20 relations, each holding identically in $\nu$); the weights and the constants are listed in Tables~\ref{tab:rel_SO}, \ref{tab:rel_SS} and \ref{tab:rel_SSS}, respectively.
Since $c^{(0)}_{k,j}$ and $c^{(1)}_{k,j}$ do not depend on $\nu$, while $\mathcal{K}_{k,j}$ is linear in $\nu$, each SSS relation splits into the two relations $c^{(0)}_{k,j}=\mathcal{K}_{k,j}|_{\nu=0}+\sum_m\rho_{km}\,c^{(0)}_{m,j}$ and $c^{(1)}_{k,j}=\partial_\nu\mathcal{K}_{k,j}+\sum_m\rho_{km}\,c^{(1)}_{m,j}$, so that 40 of the 72 coefficients of ${\mathbf a}_{\rm rr,SSS}^{\rm LO}$ are fixed, exactly as for the SO NLO and SS NLO coefficients, whose relations are already split by powers of $\nu$.

The structure of the relations can be understood as follows. At the PN order considered, the parametrized coefficients enter $E_{\rm sys}$ and $J_{\rm sys}$ only through integrals of the corresponding kinematical structures along the Newtonian hyperbolic orbit. Hence the number of fixed coefficients per spin structure and power of $\nu$ (7, 6 and 5 in the SO NLO, SS NLO and SSS LO sectors) is the rank of the matrix of these orbit integrals, and the weights $\lambda_{km}$, $\mu_{km}$ and $\rho_{km}$ follow from its null vectors, independently of the fluxes. The $\alpha_3$, $\beta_3$ directions of Eq.~\eqref{a_rr_SS_LO} are null at this level as well; their contributions to $E_{\rm sys}$ and $J_{\rm sys}$ arise only through the 1PN (respectively, leading spin-orbit) corrections to the orbit and to $E^{\rm cons}$, $J^{\rm cons}$, and are absorbed by the constants $\mathcal{B}^{(i)}_{k,j}$ (respectively, $\mathcal{K}_{k,j}$). This explains why these terms are always proportional to $(1-2\nu)(S^2+S_*^2)-4\nu SS_*$ times a function linear in $\nu$ (respectively, times a linear combination of $S$ and $S_*$).

\begin{table*}[t]
\caption{\label{tab:rel_SO}  Relations at SO NLO, $\epsilon\,\eta^{10}$: $d^{(i)}_{k,j}=\mathcal{A}^{(i)}_{k,j}+\sum_m\lambda_{km}d^{(i)}_{m,j}$, valid for $i=0,1$ and $j=1,2$ (28 relations). In the second column $d_m$ stands for $d^{(i)}_{m,j}$.}
\renewcommand{\arraystretch}{1.25}
\begin{ruledtabular}
\begin{tabular}{llcccc}
$k$ & $\sum_m\lambda_{km}d_m$ & $\mathcal{A}^{(0)}_{k,1}$ & $\mathcal{A}^{(0)}_{k,2}$ & $\mathcal{A}^{(1)}_{k,1}$ & $\mathcal{A}^{(1)}_{k,2}$\\
\hline
$4$ & $-7\,d_{1}-\tfrac{7}{3}\,d_{2}-\tfrac{7}{5}\,d_{3}$ & $-24$ & $-24$ & $\tfrac{224}{5}$ & $\tfrac{224}{5}$\\
$7$ & $-29\,d_{1}-\tfrac{13}{3}\,d_{2}-d_{3}-8\,d_{5}-2\,d_{6}$ & $-\tfrac{663}{35}$ & $-\tfrac{3245}{21}$ & $-\tfrac{5553}{20}$ & $-\tfrac{2971}{20}$\\
$9$ & $-18\,d_{1}-d_{2}-11\,d_{5}-d_{6}-5\,d_{8}$ & $\tfrac{90872}{105}$ & $\tfrac{76318}{105}$ & $-\tfrac{28709}{60}$ & $-\tfrac{8207}{60}$\\
$10$ & $-d_{1}-d_{5}-d_{8}$ & $\tfrac{48121}{210}$ & $\tfrac{44147}{210}$ & $\tfrac{23}{30}$ & $\tfrac{1069}{30}$\\
$13$ & $14\,d_{1}+\tfrac{28}{15}\,d_{2}+\tfrac{2}{5}\,d_{3}-\tfrac{21}{5}\,d_{11}-\tfrac{9}{5}\,d_{12}$ & $-24$ & $-24$ & $\tfrac{224}{5}$ & $\tfrac{224}{5}$\\
$15$ & $26\,d_{1}+\tfrac{4}{3}\,d_{2}+8\,d_{5}+\tfrac{2}{3}\,d_{6}-\tfrac{17}{3}\,d_{11}-d_{12}-\tfrac{8}{3}\,d_{14}$ & $\tfrac{18362}{105}$ & $\tfrac{3648}{7}$ & $\tfrac{1979}{2}$ & $\tfrac{25939}{30}$\\
$16$ & $6\,d_{1}+4\,d_{5}+2\,d_{8}-d_{11}-d_{14}$ & $-\tfrac{1931}{21}$ & $\tfrac{24463}{105}$ & $\tfrac{5143}{15}$ & $\tfrac{4333}{15}$\\
\end{tabular}
\end{ruledtabular}
\end{table*}

\begin{table*}[t]
\caption{\label{tab:rel_SS} Relations at SS NLO, $\epsilon^2\eta^{11}$: $e^{(i)}_{k,j}=\mathcal{B}^{(i)}_{k,j}+\sum_m\mu_{km}e^{(i)}_{m,j}$, valid for $i=0,1,2$ and $j=1,2,3$ (54 relations). For each $k$ the first line gives the relation, the following ones the constants $\mathcal{B}^{(i)}_{k,j}$.}
\renewcommand{\arraystretch}{1.25}
\begin{ruledtabular}
{\small
\begin{tabular}{cccc}
$i$ & $\mathcal{B}^{(i)}_{k,1}$ & $\mathcal{B}^{(i)}_{k,2}$ & $\mathcal{B}^{(i)}_{k,3}$\\
\hline
\multicolumn{4}{l}{$k=3$:\quad $e^{(i)}_{3,j}=\mathcal{B}^{(i)}_{3,j}-\tfrac{21}{5}\,e^{(i)}_{1,j}-\tfrac{9}{5}\,e^{(i)}_{2,j}$}\\
$0$ & $\tfrac{522}{5}$ & $\tfrac{1044}{5}$ & $\tfrac{522}{5}$\\
$1$ & $-468$ & $-936$ & $-468$\\
$2$ & $\tfrac{1008}{5}$ & $\tfrac{2016}{5}$ & $\tfrac{1008}{5}$\\
\hline
\multicolumn{4}{l}{$k=8$:\quad $e^{(i)}_{8,j}=\mathcal{B}^{(i)}_{8,j}-\tfrac{17}{2}\,e^{(i)}_{1,j}-\tfrac{3}{2}\,e^{(i)}_{2,j}-4\,e^{(i)}_{4,j}-\tfrac{3}{2}\,e^{(i)}_{5,j}-13\,e^{(i)}_{7,j}$}\\
$0$ & $-\tfrac{6469}{35}+\alpha_3-2\,\beta_3$ & $-\tfrac{11477}{70}$ & $-\tfrac{26231}{70}+\alpha_3-2\,\beta_3$\\
$1$ & $-\tfrac{6467}{70}+\tfrac{29}{4}\,\alpha_3-\tfrac{29}{2}\,\beta_3$ & $\tfrac{336613}{140}-4\,\alpha_3+8\,\beta_3$ & $\tfrac{9341}{14}+\tfrac{29}{4}\,\alpha_3-\tfrac{29}{2}\,\beta_3$\\
$2$ & $-\tfrac{1703}{20}-\tfrac{37}{2}\,\alpha_3+37\,\beta_3$ & $-\tfrac{1703}{10}-37\,\alpha_3+74\,\beta_3$ & $-\tfrac{1703}{20}-\tfrac{37}{2}\,\alpha_3+37\,\beta_3$\\
\hline
\multicolumn{4}{l}{$k=9$:\quad $e^{(i)}_{9,j}=\mathcal{B}^{(i)}_{9,j}+\tfrac{119}{6}\,e^{(i)}_{1,j}+\tfrac{7}{2}\,e^{(i)}_{2,j}+\tfrac{28}{3}\,e^{(i)}_{4,j}+\tfrac{7}{2}\,e^{(i)}_{5,j}+\tfrac{56}{3}\,e^{(i)}_{7,j}$}\\
$0$ & $\tfrac{5599}{15}-\tfrac{7}{3}\,\alpha_3+\tfrac{14}{3}\,\beta_3$ & $\tfrac{7997}{30}$ & $\tfrac{24491}{30}-\tfrac{7}{3}\,\alpha_3+\tfrac{14}{3}\,\beta_3$\\
$1$ & $\tfrac{14267}{30}-\tfrac{203}{12}\,\alpha_3+\tfrac{203}{6}\,\beta_3$ & $-\tfrac{305413}{60}+\tfrac{28}{3}\,\alpha_3-\tfrac{56}{3}\,\beta_3$ & $-\tfrac{7781}{6}-\tfrac{203}{12}\,\alpha_3+\tfrac{203}{6}\,\beta_3$\\
$2$ & $\tfrac{5201}{60}+\tfrac{259}{6}\,\alpha_3-\tfrac{259}{3}\,\beta_3$ & $\tfrac{5201}{30}+\tfrac{259}{3}\,\alpha_3-\tfrac{518}{3}\,\beta_3$ & $\tfrac{5201}{60}+\tfrac{259}{6}\,\alpha_3-\tfrac{259}{3}\,\beta_3$\\
\hline
\multicolumn{4}{l}{$k=10$:\quad $e^{(i)}_{10,j}=\mathcal{B}^{(i)}_{10,j}-\tfrac{1}{2}\,e^{(i)}_{1,j}-\tfrac{1}{2}\,e^{(i)}_{4,j}-\tfrac{1}{2}\,e^{(i)}_{6,j}-2\,e^{(i)}_{7,j}$}\\
$0$ & $-\tfrac{4093}{21}-\tfrac{3}{2}\,\alpha_3$ & $-\tfrac{134017}{210}$ & $-\tfrac{26954}{105}-\tfrac{3}{2}\,\alpha_3$\\
$1$ & $\tfrac{88699}{105}+\tfrac{7}{2}\,\alpha_3$ & $\tfrac{140187}{70}+6\,\alpha_3$ & $\tfrac{22931}{21}+\tfrac{7}{2}\,\alpha_3$\\
$2$ & $\tfrac{12593}{30}-\alpha_3$ & $\tfrac{12593}{15}-2\,\alpha_3$ & $\tfrac{12593}{30}-\alpha_3$\\
\hline
\multicolumn{4}{l}{$k=11$:\quad $e^{(i)}_{11,j}=\mathcal{B}^{(i)}_{11,j}+\tfrac{23}{2}\,e^{(i)}_{1,j}+\tfrac{3}{2}\,e^{(i)}_{2,j}+7\,e^{(i)}_{4,j}+\tfrac{3}{2}\,e^{(i)}_{5,j}+3\,e^{(i)}_{6,j}+12\,e^{(i)}_{7,j}$}\\
$0$ & $\tfrac{38394}{35}+8\,\alpha_3+4\,\beta_3$ & $\tfrac{115022}{35}$ & $\tfrac{58414}{35}+8\,\alpha_3+4\,\beta_3$\\
$1$ & $-\tfrac{267063}{70}-\tfrac{113}{4}\,\alpha_3+29\,\beta_3$ & $-\tfrac{1821011}{140}-32\,\alpha_3-16\,\beta_3$ & $-\tfrac{427223}{70}-\tfrac{113}{4}\,\alpha_3+29\,\beta_3$\\
$2$ & $-\tfrac{25671}{20}+\tfrac{49}{2}\,\alpha_3-74\,\beta_3$ & $-\tfrac{25671}{10}+49\,\alpha_3-148\,\beta_3$ & $-\tfrac{25671}{20}+\tfrac{49}{2}\,\alpha_3-74\,\beta_3$\\
\hline
\multicolumn{4}{l}{$k=12$:\quad $e^{(i)}_{12,j}=\mathcal{B}^{(i)}_{12,j}+\tfrac{1}{2}\,e^{(i)}_{1,j}+\tfrac{1}{2}\,e^{(i)}_{4,j}+\tfrac{1}{2}\,e^{(i)}_{6,j}+e^{(i)}_{7,j}$}\\
$0$ & $\tfrac{26426}{105}+\tfrac{3}{2}\,\alpha_3-3\,\beta_3$ & $\tfrac{103826}{105}$ & $\tfrac{76981}{210}+\tfrac{3}{2}\,\alpha_3-3\,\beta_3$\\
$1$ & $-\tfrac{130883}{105}-\tfrac{7}{2}\,\alpha_3+7\,\beta_3$ & $-\tfrac{640691}{210}-6\,\alpha_3+12\,\beta_3$ & $-\tfrac{179141}{105}-\tfrac{7}{2}\,\alpha_3+7\,\beta_3$\\
$2$ & $-\tfrac{12743}{30}+\alpha_3-2\,\beta_3$ & $-\tfrac{12743}{15}+2\,\alpha_3-4\,\beta_3$ & $-\tfrac{12743}{30}+\alpha_3-2\,\beta_3$\\
\end{tabular}}
\end{ruledtabular}
\end{table*}

\begin{table}[t]
\caption{\label{tab:rel_SSS}  Relations at SSS LO, $\epsilon^3\eta^{12}$: $\bar c_{k,j}=\mathcal{K}_{k,j}+\sum_m\rho_{km}\bar c_{m,j}$, with $\bar c_{k,j}=c^{(0)}_{k,j}+\nu\, c^{(1)}_{k,j}$ and $j=1,\dots,4$ (20 relations, holding for any $\nu$, i.e., 40 relations among the $\nu$-independent $c^{(0)}_{k,j}$ and $c^{(1)}_{k,j}$). For each $k$ the first line gives the relation, the following ones the constants $\mathcal{K}_{k,j}$.}
\renewcommand{\arraystretch}{1.25}
\begin{ruledtabular}
{\small
\begin{tabular}{cl}
$j$ & $\mathcal{K}_{k,j}$\\
\hline
\multicolumn{2}{l}{$k=3$:\quad $\bar c_{3,j}=\mathcal{K}_{3,j}-\tfrac{35}{3}\,\bar c_{1,j}-\tfrac{7}{3}\,\bar c_{2,j}$}\\
$1$ & $-56(1-4\nu)$\\
$2$ & $-168(1-4\nu)$\\
$3$ & $-168(1-4\nu)$\\
$4$ & $-56(1-4\nu)$\\
\hline
\multicolumn{2}{l}{$k=5$:\quad $\bar c_{5,j}=\mathcal{K}_{5,j}-13\,\bar c_{1,j}-\bar c_{2,j}-6\,\bar c_{4,j}$}\\
$1$ & $-\tfrac{1}{4}(1347-7468\nu)+8(1-2\nu)\,\beta_3$\\
$2$ & $-\tfrac{1}{20}(27859-110352\nu)+(15-62\nu)\,\beta_3$\\
$3$ & $-\tfrac{1}{20}(34429-108684\nu)+4(2-19\nu)\,\beta_3$\\
$4$ & $-\tfrac{1}{20}(3989-35672\nu)+15(1-2\nu)\,\beta_3$\\
\hline
\multicolumn{2}{l}{$k=6$:\quad $\bar c_{6,j}=\mathcal{K}_{6,j}-\bar c_{1,j}-\bar c_{4,j}$}\\
$1$ & $-\tfrac{1}{60}(3763-22836\nu)+2(1-2\nu)\,\beta_3$\\
$2$ & $-\tfrac{1}{60}(17207-65064\nu)+(3-14\nu)\,\beta_3$\\
$3$ & $-\tfrac{1}{60}(19361-61620\nu)+2(1-8\nu)\,\beta_3$\\
$4$ & $-\tfrac{1}{60}(1897-19392\nu)+3(1-2\nu)\,\beta_3$\\
\hline
\multicolumn{2}{l}{$k=8$:\quad $\bar c_{8,j}=\mathcal{K}_{8,j}+\tfrac{28}{3}\,\bar c_{1,j}+\tfrac{2}{3}\,\bar c_{2,j}-3\,\bar c_{7,j}$}\\
$1$ & $-56(1-4\nu)$\\
$2$ & $-168(1-4\nu)$\\
$3$ & $-168(1-4\nu)$\\
$4$ & $-56(1-4\nu)$\\
\hline
\multicolumn{2}{l}{$k=9$:\quad $\bar c_{9,j}=\mathcal{K}_{9,j}+4\,\bar c_{1,j}+2\,\bar c_{4,j}-\bar c_{7,j}$}\\
$1$ & $\tfrac{1}{10}(1231-5024\nu)-2(1-2\nu)(\alpha_3+2\beta_3)$\\
$2$ & $\tfrac{1}{10}(3011-12426\nu)-(3-14\nu)(\alpha_3+2\beta_3)$\\
$3$ & $\tfrac{1}{10}(2711-9780\nu)-2(1-8\nu)(\alpha_3+2\beta_3)$\\
$4$ & $\tfrac{1}{10}(449-2378\nu)-3(1-2\nu)(\alpha_3+2\beta_3)$\\
\end{tabular}}
\end{ruledtabular}
\end{table}

The $E$ and $J$ balance equations cannot fix the remaining  124 parameters (36 at SO NLO, 2 at SS LO, 54 at SS NLO and 32 at SSS LO). They are expected to reflect the gauge freedom of the RR sector, i.e.\ RR-order redefinitions of the coordinates (and of the spin variables) that change $\mathbf a_{\rm rr}$ without changing the radiated $E$ and $J$.

\section{New results for $E_{\rm rad}$ and $J_{\rm rad}$ along hyperboliclike orbits}

\label{results}
We list below the mechanical losses $\Delta E^{\rm sys}=-E^{\rm rad}$ and $\Delta J^{\rm sys}=-J^{\rm rad}$ (spins being constant, $\Delta J=\Delta L$), expanded in powers of the covariant impact parameter $b$ [related to $L$ by Eq.~\eqref{L_vs_b}], with $p_\infty=\sqrt{\gamma^2-1}$ and $G=M=1$. 
For each power of $1/b$, the spin-orbit and spin-spin results contain two terms, of leading and next-to-leading PN order (the latter of relative order $\eta^2$, i.e., with two more powers of $p_\infty$), while the cubic-in-spin results contain only the leading-PN term. All the terms listed are complete: the gauge parameters $\alpha_3$, $\beta_3$, as well as the coefficients of ${\mathbf a}_{\rm rr,SO}^{\rm NLO}$, ${\mathbf a}_{\rm rr,SS}^{\rm NLO}$ and ${\mathbf a}_{\rm rr,SSS}^{\rm LO}$ left free by the balance equations, drop out of them. Higher orders in $p_\infty$, which would require, e.g., the spin-orbit tail~\cite{Blanchet:2011zv,Marsat:2013caa} and the NNLO spin-orbit radiation-reaction acceleration, are not considered here. 

Both at leading and at next-to-leading PN order our energy losses agree with the leading-order PM results of Ref.~\cite{Riva:2022fru} (Appendix~\ref{app:amp}, Eq.~\eqref{Erad_PN}) for the terms of order $1/b^4$ (spin-orbit) and $1/b^5$ (spin-spin), which are exact in $p_\infty$. Similarly, our angular momentum losses agree with the $O(G^2)$ result of Refs.~\cite{Jakobsen:2021lvp,Alessio:2022kwv}, known to all orders in spin, for the terms of order $1/b^2$ (spin-orbit) and $1/b^3$ (spin-spin), at leading and next-to-leading PN order, and $1/b^4$ (cubic in spin), at leading PN order (see Sec.~\ref{sec:discussion}). Since the mechanical losses equal minus the radiated ones by construction, this agreement is an independent check of the MPM fluxes and of their integration along the orbit.

The factors $1/(1-4\nu)$ are only apparent: the numerators vanish for $\nu=1/4$, $S=S_*$, together with their first derivative with respect to $S_*-S$ (they can be written in terms of $a_1^2+a_2^2$, $a_1a_2$ and $\delta m\,(a_1^2-a_2^2)$).
\begin{widetext}
\bea
\label{deltaE_SO_b_full}
\frac{\Delta E_{\rm SO}^{\rm sys}}{\nu^2}&=&\frac{\pi}{b^{4}}\bigg\{p_\infty^{2}\Big(\frac{13}{2}S+\frac{69}{10}S_*\Big)\nonumber\\
&+&p_\infty^{4}\Big[\Big(\frac{1951}{448}-\frac{13}{4}\nu\Big)S+\Big(\frac{8917}{2240}-\frac{69}{20}\nu\Big)S_*\Big]\bigg\}\nonumber\\
&+&\frac{1}{b^{5}}\bigg\{\frac{4864}{25}S+\frac{40832}{225}S_*\nonumber\\
&+&p_\infty^{2}\Big[\Big(\frac{2685184}{11025}-\frac{27712}{225}\nu\Big)S+\Big(\frac{1976704}{11025}-\frac{5248}{45}\nu\Big)S_*\Big]\bigg\}\nonumber\\
&+&\frac{\pi}{b^{6}p_\infty^{2}}\bigg\{\frac{537}{2}S+\frac{455}{2}S_*\nonumber\\
&+&p_\infty^{2}\Big[\Big(\frac{66211}{112}-\frac{1565}{6}\nu\Big)S+\Big(\frac{45795}{112}-\frac{465}{2}\nu\Big)S_*\Big]\bigg\}\nonumber\\
&+&\frac{1}{b^{7}p_\infty^{4}}\bigg\{\frac{6656}{3}S+\frac{5248}{3}S_*\nonumber\\
&+&p_\infty^{2}\Big[\Big(\frac{4474112}{525}-\frac{274112}{75}\nu\Big)S+\Big(\frac{1006464}{175}-\frac{77696}{25}\nu\Big)S_*\Big]\bigg\}\nonumber\\
&+&\frac{\pi}{b^{8}p_\infty^{6}}\bigg\{\frac{2499}{2}S+\frac{5593}{6}S_*\nonumber\\
&+&p_\infty^{2}\Big[\Big(\frac{808505}{96}-\frac{10927}{3}\nu\Big)S+\Big(\frac{536363}{96}-\frac{8897}{3}\nu\Big)S_*\Big]\bigg\}+O\Big(\frac{1}{b^9}\Big)\,,
\eea
\bea
\label{deltaE_SS_b_full}
\frac{1-4\nu}{\nu^2}\Delta E_{\rm SS}^{\rm sys}&=&\frac{\pi}{b^{5}}\bigg\{p_\infty\Big[\Big(-\frac{49}{8}+\frac{118}{5}\nu\Big)\big(S^2+S_*^2\big)+\Big(-\frac{227}{20}+\frac{236}{5}\nu\Big)SS_*\Big]\nonumber\\
&+&p_\infty^{3}\Big[\Big(-\frac{28953}{2240}+\frac{28883}{560}\nu-\frac{59}{5}\nu^{2}\Big)S^2+\Big(-\frac{2693}{112}+\frac{3788}{35}\nu-\frac{118}{5}\nu^{2}\Big)SS_*\nonumber\\
&+&\Big(-\frac{32047}{2240}+\frac{31977}{560}\nu-\frac{59}{5}\nu^{2}\Big)S_*^2\Big]\bigg\}\nonumber\\
&+&\frac{1}{b^{6}p_\infty}\bigg\{\Big(-\frac{32896}{225}+\frac{127744}{225}\nu\Big)\big(S^2+S_*^2\big)+\Big(-\frac{61952}{225}+\frac{255488}{225}\nu\Big)SS_*\nonumber\\
&+&p_\infty^{2}\Big[\Big(-\frac{2429824}{3675}+\frac{9829952}{3675}\nu-\frac{66432}{175}\nu^{2}\Big)S^2+\Big(-\frac{4340864}{3675}+\frac{6179072}{1225}\nu-\frac{132864}{175}\nu^{2}\Big)SS_*\nonumber\\
&+&\Big(-\frac{2144896}{3675}+\frac{1738048}{735}\nu-\frac{66432}{175}\nu^{2}\Big)S_*^2\Big]\bigg\}\nonumber\\
&+&\frac{\pi}{b^{7}p_\infty^{3}}\bigg\{\Big(-\frac{1369}{8}+668\nu\Big)\big(S^2+S_*^2\big)+\Big(-\frac{1303}{4}+1336\nu\Big)SS_*\nonumber\\
&+&p_\infty^{2}\Big[\Big(-\frac{173099}{112}+\frac{352351}{56}\nu-712\nu^{2}\Big)S^2+\Big(-\frac{221327}{84}+\frac{926657}{84}\nu-1424\nu^{2}\Big)SS_*\nonumber\\
&+&\Big(-\frac{130917}{112}+\frac{267987}{56}\nu-712\nu^{2}\Big)S_*^2\Big]\bigg\}\nonumber\\
&+&\frac{1}{b^{8}p_\infty^{5}}\bigg\{\Big(-\frac{18752}{15}+\frac{73472}{15}\nu\Big)\big(S^2+S_*^2\big)+\Big(-\frac{35968}{15}+\frac{146944}{15}\nu\Big)SS_*\nonumber\\
&+&p_\infty^{2}\Big[\Big(-\frac{1596512}{75}+\frac{1304096}{15}\nu-\frac{670592}{75}\nu^{2}\Big)S^2+\Big(-\frac{2612672}{75}+\frac{3617472}{25}\nu-\frac{1341184}{75}\nu^{2}\Big)SS_*\nonumber\\
&+&\Big(-\frac{1085024}{75}+\frac{4474528}{75}\nu-\frac{670592}{75}\nu^{2}\Big)S_*^2\Big]\bigg\}+O\Big(\frac{1}{b^9}\Big)\,,
\eea
\bea
\label{deltaE_SSS_b_full}
\frac{1-4\nu}{\nu^2}\Delta E_{\rm SSS}^{\rm sys}&=&\frac{\pi\,p_\infty^2}{b^6}\bigg[\Big(\frac{577}{32}-\frac{275}{4}\nu\Big)S^3+\Big(\frac{1661}{32}-211\nu\Big)S^2S_*
+\Big(\frac{1699}{32}-\frac{863}{4}\nu\Big)SS_*^2+\Big(\frac{615}{32}-\frac{147}{2}\nu\Big)S_*^3\bigg]\nonumber\\
&+&\frac{1}{b^7}\bigg[\Big(\frac{20736}{25}-\frac{1681408}{525}\nu\Big)S^3+\Big(\frac{48512}{21}-\frac{983552}{105}\nu\Big)S^2S_*
+\Big(\frac{395264}{175}-\frac{4791296}{525}\nu\Big)SS_*^2\nonumber\\
&+&\Big(\frac{57472}{75}-\frac{1554944}{525}\nu\Big)S_*^3\bigg]\nonumber\\
&+&\frac{\pi}{b^8\,p_\infty^2}\bigg[\Big(\frac{13657}{8}-\frac{19922}{3}\nu\Big)S^3+\Big(\frac{55895}{12}-18851\nu\Big)S^2S_*
+\Big(\frac{105931}{24}-17780\nu\Big)SS_*^2\nonumber\\
&+&\Big(\frac{2863}{2}-\frac{16709}{3}\nu\Big)S_*^3\bigg]+O\Big(\frac{1}{b^9}\Big)\,.
\eea
Similarly, for the angular momentum losses we find ($J$ is used throughout, since $\Delta J=\Delta L$ for constant spins):
\bea
\label{deltaL_SO_b_full}
\frac{\Delta J_{\rm SO}^{\rm sys}}{\nu^2}&=&\frac{S+S_*}{b^{2}}\bigg[\frac{32}{5}\,p_\infty^{3}+\Big(\frac{16}{35}-\frac{16}{5}\nu\Big)p_\infty^{5}\bigg]\nonumber\\
&+&\frac{\pi}{b^{3}}\bigg\{p_\infty\Big(\frac{99}{5}S+\frac{277}{15}S_*\Big)\nonumber\\
&+&p_\infty^{3}\Big[\Big(\frac{623}{40}-\frac{529}{30}\nu\Big)S+\Big(\frac{9637}{840}-\frac{149}{10}\nu\Big)S_*\Big]\bigg\}\nonumber\\
&+&\frac{1}{b^{4}p_\infty}\bigg\{\frac{12512}{45}S+\frac{10496}{45}S_*\nonumber\\
&+&p_\infty^{2}\Big[\Big(\frac{109136}{225}-\frac{90656}{225}\nu\Big)S+\Big(\frac{478976}{1575}-\frac{73072}{225}\nu\Big)S_*\Big]\bigg\}\nonumber\\
&+&\frac{\pi}{b^{5}p_\infty^{3}}\bigg\{\frac{1126}{5}S+\frac{866}{5}S_*\nonumber\\
&+&p_\infty^{2}\Big[\Big(\frac{41765}{56}-\frac{5541}{10}\nu\Big)S+\Big(\frac{125733}{280}-\frac{4339}{10}\nu\Big)S_*\Big]\bigg\}\nonumber\\
&+&\frac{1}{b^{6}p_\infty^{5}}\bigg\{\frac{16864}{15}S+\frac{36448}{45}S_*\nonumber\\
&+&p_\infty^{2}\Big[\Big(\frac{749488}{105}-\frac{225136}{45}\nu\Big)S+\Big(\frac{1343792}{315}-\frac{171152}{45}\nu\Big)S_*\Big]\bigg\}\nonumber\\
&+&\frac{\pi}{b^{7}p_\infty^{7}}\bigg\{\frac{1069}{3}S+\frac{733}{3}S_*\nonumber\\
&+&p_\infty^{2}\Big[\Big(\frac{113215}{24}-\frac{19063}{6}\nu\Big)S+\Big(\frac{67477}{24}-\frac{14057}{6}\nu\Big)S_*\Big]\bigg\}\nonumber\\
&+&\frac{1}{b^{8}p_\infty^{9}}\bigg\{\frac{44704}{75}S+\frac{29504}{75}S_*\nonumber\\
&+&p_\infty^{2}\Big[\Big(\frac{11171792}{525}-\frac{347328}{25}\nu\Big)S+\Big(\frac{2210016}{175}-\frac{746192}{75}\nu\Big)S_*\Big]\bigg\}+O\Big(\frac{1}{b^9}\Big)\,,
\eea
\bea
\label{deltaL_SS_b_full}
\frac{1-4\nu}{\nu^2}\Delta J_{\rm SS}^{\rm sys}&=&-\frac{(1-4\nu)(S+S_*)^2}{b^{3}}\bigg[\frac{16}{5}\,p_\infty^{2}+\Big(\frac{176}{35}-\frac{8}{5}\nu\Big)p_\infty^{4}\bigg]\nonumber\\
&+&\frac{\pi}{b^{4}}\bigg\{\Big(-\frac{51}{4}+\frac{252}{5}\nu\Big)\big(S^2+S_*^2\big)+\Big(-\frac{249}{10}+\frac{504}{5}\nu\Big)SS_*\nonumber\\
&+&p_\infty^{2}\Big[\Big(-\frac{12443}{280}+\frac{6582}{35}\nu-\frac{244}{5}\nu^{2}\Big)S^2+\Big(-\frac{2794}{35}+\frac{12163}{35}\nu-\frac{488}{5}\nu^{2}\Big)SS_*\nonumber\\
&+&\Big(-\frac{10413}{280}+\frac{5567}{35}\nu-\frac{244}{5}\nu^{2}\Big)S_*^2\Big]\bigg\}\nonumber\\
&+&\frac{1}{b^{5}p_\infty^{2}}\bigg\{\Big(-\frac{832}{5}+\frac{9856}{15}\nu\Big)\big(S^2+S_*^2\big)+\Big(-\frac{4864}{15}+\frac{19712}{15}\nu\Big)SS_*\nonumber\\
&+&p_\infty^{2}\Big[\Big(-\frac{1855136}{1575}+\frac{7797536}{1575}\nu-\frac{238144}{225}\nu^{2}\Big)S^2+\Big(-\frac{3126976}{1575}+\frac{13420928}{1575}\nu-\frac{476288}{225}\nu^{2}\Big)SS_*\nonumber\\
&+&\Big(-\frac{1326496}{1575}+\frac{5682976}{1575}\nu-\frac{238144}{225}\nu^{2}\Big)S_*^2\Big]\bigg\}\nonumber\\
&+&\frac{\pi}{b^{6}p_\infty^{4}}\bigg\{\Big(-\frac{243}{2}+480\nu\Big)\big(S^2+S_*^2\big)+\Big(-237+960\nu\Big)SS_*\nonumber\\
&+&p_\infty^{2}\Big[\Big(-\frac{48611}{28}+\frac{101695}{14}\nu-1328\nu^{2}\Big)S^2+\Big(-\frac{77923}{28}+\frac{82746}{7}\nu-2656\nu^{2}\Big)SS_*\nonumber\\
&+&\Big(-\frac{15461}{14}+\frac{66317}{14}\nu-1328\nu^{2}\Big)S_*^2\Big]\bigg\}\nonumber\\
&+&\frac{1}{b^{7}p_\infty^{6}}\bigg\{\Big(-\frac{2768}{5}+\frac{10944}{5}\nu\Big)\big(S^2+S_*^2\big)+\Big(-\frac{5408}{5}+\frac{21888}{5}\nu\Big)SS_*\nonumber\\
&+&p_\infty^{2}\Big[\Big(-\frac{1689424}{105}+\frac{2348344}{35}\nu-\frac{32800}{3}\nu^{2}\Big)S^2+\Big(-\frac{2602912}{105}+\frac{10984976}{105}\nu-\frac{65600}{3}\nu^{2}\Big)SS_*\nonumber\\
&+&\Big(-\frac{329584}{35}+\frac{4242344}{105}\nu-\frac{32800}{3}\nu^{2}\Big)S_*^2\Big]\bigg\}\nonumber\\
&+&\frac{\pi}{b^{8}p_\infty^{8}}\bigg\{\Big(-\frac{651}{4}+644\nu\Big)\big(S^2+S_*^2\big)+\Big(-\frac{637}{2}+1288\nu\Big)SS_*\nonumber\\
&+&p_\infty^{2}\Big[\Big(-\frac{246151}{24}+\frac{255979}{6}\nu-\frac{19180}{3}\nu^{2}\Big)S^2+\Big(-\frac{91901}{6}+\frac{193154}{3}\nu-\frac{38360}{3}\nu^{2}\Big)SS_*\nonumber\\
&+&\Big(-\frac{135677}{24}+\frac{145505}{6}\nu-\frac{19180}{3}\nu^{2}\Big)S_*^2\Big]\bigg\}+O\Big(\frac{1}{b^9}\Big)\,,
\eea
\bea
\label{deltaL_SSS_b_full}
\frac{1-4\nu}{\nu^2}\,\Delta J_{\rm SSS}^{\rm sys}&=& \frac{32}{5}(1-4\nu)\,\frac{p_\infty^3}{b^4}\,(S+S_*)^3\nonumber\\
&+&\frac{\pi\,p_\infty}{b^5}\bigg[\left(\frac{931}{20}-\frac{922}{5}\nu\right)S^3
+\left(\frac{2679}{20}-\frac{2688}{5}\nu\right)S^2S_*\nonumber\\
&+&\left(\frac{2601}{20}-522\,\nu\right)SS_*^2
+\left(\frac{853}{20}-\frac{844}{5}\nu\right)S_*^3\bigg]\nonumber\\
&+&\frac{1}{b^6\,p_\infty}\bigg[\left(\frac{10624}{9}-\frac{349952}{75}\nu\right)S^3
+\left(\frac{81856}{25}-\frac{2960896}{225}\nu\right)S^2S_*\nonumber\\
&+&\left(\frac{690688}{225}-\frac{2772224}{225}\nu\right)SS_*^2
+\left(\frac{218048}{225}-\frac{861184}{225}\nu\right)S_*^3\bigg]\nonumber\\
&+&\frac{\pi}{b^7\,p_\infty^3}\bigg[\left(\frac{6481}{4}-6404\,\nu\right)S^3
+\left(\frac{8777}{2}-17646\,\nu\right)S^2S_*\nonumber\\
&+&\left(\frac{16033}{4}-16080\,\nu\right)SS_*^2
+\left(1225-4838\,\nu\right)S_*^3\bigg]\nonumber\\
&+&\frac{1}{b^8\,p_\infty^5}\bigg[\left(\frac{41696}{3}-\frac{274816}{5}\nu\right)S^3
+\left(\frac{555808}{15}-\frac{2235008}{15}\nu\right)S^2S_*\nonumber\\
&+&\left(\frac{165984}{5}-\frac{1996672}{15}\nu\right)SS_*^2
+\left(9888-\frac{586112}{15}\nu\right)S_*^3\bigg]+O\Big(\frac{1}{b^9}\Big)\,.
\eea
\section{Scattering angle}
\label{sec:chi}

Besides the conserved and radiation-reacted energy and angular momentum of the system we can compute the conserved and radiation-reacted scattering angle.
Indeed, having determined the conserved (quasi-Keplerian) representation of the orbit, the conservative part of the scattering is computed via the relation
\beq
\chi_{\rm cons}=\Delta\phi-\pi=\phi_+-\phi_--\pi,
\eeq
with $\Delta\phi=\phi_+-\phi_-$ the total change of the azimuthal angle along the 3.5PN quasi-Keplerian
hyperbolic orbit (harmonic coordinates, up to cubic order in spin), re-expressed in terms of $(b,p_\infty)$.

At linear order in radiation reaction the Bini--Damour linear response~\cite{Bini:2012ji} allows one to compute $\chi_{\rm rad}$ from the knowledge of the conservative scattering and the radiative losses of energy and angular momentum,
\begin{equation}
\chi_{\rm rad}=-\frac12\left(\frac{\partial\chi_{\rm cons}}{\partial E}E^{\rm rad}+\frac{\partial\chi_{\rm cons}}{\partial J}J^{\rm rad}\right)
=\frac12\left(\frac{\partial\chi_{\rm cons}}{\partial \bar E}\Big|_{L,S}\Delta\bar E^{\rm sys}+\frac{\partial\chi_{\rm cons}}{\partial L}\Big|_{\bar E,S}\Delta L^{\rm sys}\right),
\end{equation}
with $\Delta\bar E^{\rm sys}=\Delta E^{\rm sys}/\nu$, $\Delta L^{\rm sys}=\Delta J^{\rm sys}/\nu$ the mechanical losses (orbital, SO, SS and SSS parts)
and $\Delta J=\Delta L$ for constant spins. The derivatives are computed from $\chi_{\rm cons}(b,p_\infty)$ through
$L=b\,p_\infty/h+\frac{h-1}{2\nu h}\big[(h-1)S+(h+1)S_*\big]$ and $\bar E=(h-1)/\nu$.
Only the complete orders are retained: $\eta^5,\eta^7$ (orbital), $\epsilon\eta^8,\epsilon\eta^{10}$ (SO), $\epsilon^2\eta^9,\epsilon^2\eta^{11}$ (SS)
and $\epsilon^3\eta^{12}$ (SSS); hence, at each order in $1/b$, the two lowest powers of $p_\infty$ in the orbital, SO and SS sectors and the lowest one
in the SSS sector. Recoil (linear-momentum loss) effects are neglected.
As checks, the $O(1/b^3)$ terms reproduce the PN expansion of the exact 3PM result
$\chi_{\rm rad}^{(3)}=2\nu(2\gamma^2-1)^2h\,\mathcal I(v)/(p_\infty^3b^3)$, with
$\mathcal I(v)=-\frac{16}{3}+\frac{2}{v^2}+\frac{2(3v^2-1)}{v^3}{\rm arctanh}\,v$, and the leading $1/b^4$ orbital and spin-orbit terms have been
rederived by hand from the Newtonian and leading spin-orbit angles.

\subsection{Conservative scattering angle}

At each order in $1/b$ the coefficients include all terms up to 3.5PN relative accuracy (the 4PN terms, local and nonlocal, are not included).
As checks, the $O(1/b)$ terms reproduce the exact 1PM angle $2(2\gamma^2-1)h/(p_\infty^2 b)$, $h=\sqrt{1+2\nu(\gamma-1)}$,
together with its aligned-spin generalization \cite{Vines:2017hyw} (SO at $1/b^2$, SS at $1/b^3$, SSS at $1/b^4$);
the $O(1/b^2)$ terms reproduce $\tfrac{3\pi}{4}(5\gamma^2-1)h/(p_\infty^2b^2)$; the nonspinning $O(1/b^3)$ terms reproduce the 3PM result~\cite{Bern:2019nnu},
including its $\nu$-dependent part ($\bar C(1)=4$).
We summarize our results in the following Tables \ref{tab:chi_cons}, \ref{chi_cons2}, \ref{chi_cons3}, using the notation
\beq
\chi_{\rm cons}=\sum_{n=1}^{10}\frac{1}{b^{n}}\,\chi_{b^{-n}}+\dots\,.
\eeq

\begin{table*}[p]
\caption{$\chi_{\rm cons}=\sum_{n=1}^{10}\frac{1}{b^{n}}\,\chi_{b^{-n}}+\dots$ (coefficients $\chi_{b^{-1}}$--$\chi_{b^{-4}}$).}
\label{tab:chi_cons}
\renewcommand{\arraystretch}{1.2}
\begin{ruledtabular}
\begin{tabular}{ll}
$\chi_{b^{-1}}$ & $2p_\infty^{-2}+4+\nu+p_\infty^{2}\Bigl[\frac{7}{4}\nu-\frac{1}{4}\nu^{2}\Bigr]+p_\infty^{4}\Bigl[-\frac{3}{8}\nu-\frac{3}{8}\nu^{2}+\frac{1}{8}\nu^{3}\Bigr]$\\
\hline
$\chi_{b^{-2}}$ & $3\pi p_\infty^{-2}+\frac{15}{4}\pi+\frac{3}{2}\pi\nu+p_\infty^{2}\Bigl[\frac{3}{2}\pi\nu-\frac{3}{8}\pi\nu^{2}\Bigr]+p_\infty^{-1}\Bigl[-4S-4S_*\Bigr]+p_\infty\Bigl[\Bigl(-2-2\nu\Bigr)S+\Bigl(-2-2\nu\Bigr)S_*\Bigr]$\\
 & $+p_\infty^{3}\Bigl[\Bigl(\frac{1}{2}-\frac{1}{2}\nu+\frac{1}{2}\nu^{2}\Bigr)S+\Bigl(\frac{1}{2}-\frac{1}{2}\nu+\frac{1}{2}\nu^{2}\Bigr)S_*\Bigr]$\\
\hline
$\chi_{b^{-3}}$ & $-\frac{2}{3}p_\infty^{-6}+p_\infty^{-4}\Bigl[8-\nu \Bigr]+p_\infty^{-2}\Bigl[48-\frac{15}{4}\nu -\frac{1}{4}\nu^{2} \Bigr]+\frac{128}{3}-\frac{25}{8}\nu -\frac{39}{8}\nu^{2} +\frac{1}{24}\nu^{3}+p_\infty^{-3}\Bigl[-4\pi S - 3\pi S_*\Bigr]$\\
 & $+p_\infty^{-1}\Bigl[\Bigl(-12\pi -2\pi \nu \Bigr)S + \Bigl(-9\pi -\frac{3}{2}\pi \nu \Bigr)S_*\Bigr]+p_\infty\Bigl[\Bigl(-\frac{9}{2}\pi -\frac{11}{2}\pi \nu +\frac{1}{2}\pi \nu^{2} \Bigr)S+ \Bigl(-\frac{27}{8}\pi -\frac{33}{8}\pi \nu +\frac{3}{8}\pi \nu^{2} \Bigr)S_*\Bigr]$\\
 & $+p_\infty^{-2}\Bigl[2S^{2} + 4SS_* + 2S_*^{2}\Bigr]+\Bigl[\Bigl(4+\nu \Bigr)S^{2} + \Bigl(8+2\nu \Bigr)SS_* + \Bigl(4+\nu \Bigr)S_*^{2}\Bigr]$\\
\hline
$\chi_{b^{-4}}$ & $p_\infty^{-4}\Bigl[\frac{105}{4}\pi -\frac{15}{2}\pi \nu \Bigr]+p_\infty^{-2}\Bigl[\frac{315}{4}\pi -\frac{113}{2}\pi \nu -\frac{15}{4}\pi \nu^{2} +\frac{123}{128}\pi^{3} \nu \Bigr]+p_\infty^{-5}\Bigl[-12S - 8S_*\Bigr]$\\
 & $+p_\infty^{-3}\Bigl[\Bigl(-150+4\nu \Bigr)S + \Bigl(-100+6\nu \Bigr)S_*\Bigr]+p_\infty^{-1}\Bigl[\Bigl(-\frac{525}{2}-20\nu +\frac{13}{2}\nu^{2} \Bigr)S + \Bigl(-175+\frac{9}{2}\nu +6\nu^{2} \Bigr)S_*\Bigr]$\\
 & $+p_\infty^{-4}\Bigl[\frac{3}{2}\pi S^{2} + 3\pi SS_* + \frac{3}{2}\pi S_*^{2}\Bigr]+p_\infty^{-2}\Bigl[\frac{1}{1-4\nu}\Bigl(\frac{33}{2}\pi -66\pi \nu -3\pi \nu^{2} \Bigr)S^{2} + \frac{1}{1-4\nu}\Bigl(\frac{57}{2}\pi -111\pi \nu -6\pi \nu^{2} \Bigr)SS_*$\\
 & $ + \frac{1}{1-4\nu}\Bigl(\frac{45}{4}\pi -45\pi \nu -3\pi \nu^{2} \Bigr)S_*^{2}\Bigr]+p_\infty^{-1}\Bigl[-4S^{3} - 12S^{2}S_* - 12SS_*^{2} - 4S_*^{3}\Bigr]$\\
\end{tabular}
\end{ruledtabular}
\end{table*}

\begin{table*}[p]
\caption{\label{chi_cons2} Continuation of Table~\ref{tab:chi_cons}: coefficients $\chi_{b^{-5}}$--$\chi_{b^{-6}}$.}
\renewcommand{\arraystretch}{1.2}
\begin{ruledtabular}
\begin{tabular}{ll}
$\chi_{b^{-5}}$ & $\frac{2}{5}p_\infty^{-10}+p_\infty^{-8}\Bigl[-4+\nu \Bigr]+p_\infty^{-6}\Bigl[64-\frac{105}{4}\nu +\frac{3}{4}\nu^{2} \Bigr]+p_\infty^{-4}\Bigl[640-\frac{14785}{24}\nu +\frac{1}{8}\nu^{2} +\frac{1}{8}\nu^{3} +\frac{41}{4}\pi^{2} \nu \Bigr]$\\
 & $+p_\infty^{-5}\Bigl[\Bigl(-84\pi +\frac{21}{2}\pi \nu \Bigr)S + \Bigl(-\frac{105}{2}\pi +9\pi \nu \Bigr)S_*\Bigr]+p_\infty^{-3}\Bigl[\Bigl(-420\pi +87\pi \nu +\frac{21}{4}\pi \nu^{2} \Bigr)S $\\
 & $+ \Bigl(-\frac{525}{2}\pi +\frac{351}{4}\pi \nu +\frac{9}{2}\pi \nu^{2} \Bigr)S_*\Bigr]+p_\infty^{-6}\Bigl[4S^{2} + 8SS_* + 4S_*^{2}\Bigr]$\\
 & $+p_\infty^{-4}\Bigl[\frac{1}{1-4\nu}\Bigl(192-778\nu +8\nu^{2} \Bigr)S^{2} + \frac{1}{1-4\nu}\Bigl(304-1204\nu +16\nu^{2} \Bigr)SS_*$\\
 & $+ \frac{1}{1-4\nu}\Bigl(112-458\nu +8\nu^{2} \Bigr)S_*^{2}\Bigr]+p_\infty^{-3}\Bigl[-12\pi S^{3} - 33\pi S^{2}S_* - 30\pi SS_*^{2} - 9\pi S_*^{3}\Bigr]$\\
\hline
$\chi_{b^{-6}}$ & $p_\infty^{-6}\Bigl[\frac{1155}{4}\pi -\frac{625}{2}\pi \nu +\frac{105}{8}\pi \nu^{2} +\frac{615}{128}\pi^{3} \nu \Bigr]+p_\infty^{-9}\Bigl[\frac{20}{3}S + 4S_*\Bigr]$\\
 & $+p_\infty^{-7}\Bigl[\Bigl(-210+\frac{118}{3}\nu \Bigr)S + \Bigl(-126+30\nu \Bigr)S_*\Bigr]$\\
 & $+p_\infty^{-5}\Bigl[\Bigl(-\frac{6615}{2}+\frac{6967}{6}\nu +\frac{7}{6}\nu^{2} \Bigr)S + \Bigl(-\frac{3969}{2}+\frac{1915}{2}\nu -\frac{5}{2}\nu^{2} \Bigr)S_*\Bigr]$\\
 & $+p_\infty^{-6}\Bigl[\frac{1}{1-4\nu}\Bigl(105\pi -\frac{855}{2}\pi \nu +15\pi \nu^{2} \Bigr)S^{2} + \frac{1}{1-4\nu}\Bigl(\frac{315}{2}\pi -630\pi \nu +30\pi \nu^{2} \Bigr)SS_*$\\
 & $+ \frac{1}{1-4\nu}\Bigl(\frac{225}{4}\pi -\frac{465}{2}\pi \nu +15\pi \nu^{2} \Bigr)S_*^{2}\Bigr]+p_\infty^{-5}\Bigl[-120S^{3} - 320S^{2}S_* - 280SS_*^{2} - 80S_*^{3}\Bigr]$\\
\end{tabular}
\end{ruledtabular}
\end{table*}

\begin{table*}[p]
\caption{\label{chi_cons3} Continuation of Table~\ref{tab:chi_cons}: coefficients $\chi_{b^{-7}}$--$\chi_{b^{-10}}$.}
\renewcommand{\arraystretch}{1.2}
\begin{ruledtabular}
\begin{tabular}{ll}
$\chi_{b^{-7}}$ & $-\frac{2}{7}p_\infty^{-14}+p_\infty^{-12}\Bigl[\frac{16}{5}-\nu \Bigr]+p_\infty^{-10}\Bigl[-32+\frac{357}{20}\nu -\frac{5}{4}\nu^{2} \Bigr]+p_\infty^{-8}\Bigl[640-\frac{88223}{120}\nu +\frac{2249}{40}\nu^{2} -\frac{5}{8}\nu^{3} +\frac{41}{4}\pi^{2} \nu \Bigr]$\\
 & $+p_\infty^{-7}\Bigl[\Bigl(-1485\pi +\frac{5265}{8}\pi \nu -\frac{75}{4}\pi \nu^{2} \Bigr)S+ \Bigl(-\frac{3465}{4}\pi +495\pi \nu -\frac{135}{8}\pi \nu^{2} \Bigr)S_*\Bigr]+p_\infty^{-10}\Bigl[-2S^{2} - 4SS_* - 2S_*^{2}\Bigr]$\\
 & $+p_\infty^{-8}\Bigl[\frac{1}{1-4\nu}\Bigl(260-1061\nu +52\nu^{2} \Bigr)S^{2} + \frac{1}{1-4\nu}\Bigl(376-1514\nu +104\nu^{2} \Bigr)SS_*$\\
 & $ + \frac{1}{1-4\nu}\Bigl(132-549\nu +52\nu^{2} \Bigr)S_*^{2}\Bigr]+p_\infty^{-7}\Bigl[-60\pi S^{3} - \frac{315}{2}\pi S^{2}S_* - 135\pi SS_*^{2} - \frac{75}{2}\pi S_*^{3}\Bigr]$\\
\hline
$\chi_{b^{-8}}$ & $p_\infty^{-13}\Bigl[-\frac{28}{5}S - \frac{16}{5}S_*\Bigr]+p_\infty^{-11}\Bigl[\Bigl(\frac{546}{5}-\frac{144}{5}\nu \Bigr)S + \Bigl(\frac{312}{5}-\frac{98}{5}\nu \Bigr)S_*\Bigr]+p_\infty^{-9}\Bigl[\Bigl(-\frac{33033}{10}+\frac{8409}{5}\nu -\frac{843}{10}\nu^{2} \Bigr)S$\\
 & $ + \Bigl(-\frac{9438}{5}+\frac{11921}{10}\nu -\frac{343}{5}\nu^{2} \Bigr)S_*\Bigr]+p_\infty^{-9}\Bigl[-140S^{3} - 364S^{2}S_* - 308SS_*^{2} - 84S_*^{3}\Bigr]$\\
\hline
$\chi_{b^{-9}}$ & $\frac{2}{9}p_\infty^{-18}+p_\infty^{-16}\Bigl[-\frac{20}{7}+\nu \Bigr]+p_\infty^{-14}\Bigl[\frac{192}{7}-\frac{495}{28}\nu +\frac{7}{4}\nu^{2} \Bigr]+p_\infty^{-12}\Bigl[-\frac{896}{3}+\frac{305141}{840}\nu -\frac{2717}{56}\nu^{2} +\frac{35}{24}\nu^{3} -\frac{41}{10}\pi^{2} \nu \Bigr]$\\
 & $+p_\infty^{-14}\Bigl[\frac{8}{5}S^{2} + \frac{16}{5}SS_* + \frac{8}{5}S_*^{2}\Bigr]+p_\infty^{-12}\Bigl[\frac{1}{1-4\nu}\Bigl(-\frac{672}{5}+\frac{2748}{5}\nu -\frac{176}{5}\nu^{2} \Bigr)S^{2}+ \frac{1}{1-4\nu}\Bigl(-\frac{928}{5}+\frac{3768}{5}\nu -\frac{352}{5}\nu^{2} \Bigr)SS_*$\\
 & $ + \frac{1}{1-4\nu}\Bigl(-64+268\nu -\frac{176}{5}\nu^{2} \Bigr)S_*^{2}\Bigr]$\\
\hline
$\chi_{b^{-10}}$ & $p_\infty^{-17}\Bigl[\frac{36}{7}S + \frac{20}{7}S_*\Bigr]+p_\infty^{-15}\Bigl[\Bigl(-\frac{3366}{35}+\frac{1042}{35}\nu \Bigr)S + \Bigl(-\frac{374}{7}+\frac{666}{35}\nu \Bigr)S_*\Bigr]+p_\infty^{-13}\Bigl[\Bigl(\frac{21879}{14}-\frac{65599}{70}\nu +\frac{5387}{70}\nu^{2} \Bigr)S$\\
 & $ + \Bigl(\frac{12155}{14}-\frac{43083}{70}\nu +\frac{3951}{70}\nu^{2} \Bigr)S_*\Bigr]+p_\infty^{-13}\Bigl[\frac{336}{5}S^{3} + \frac{864}{5}S^{2}S_* + 144SS_*^{2} + \frac{192}{5}S_*^{3}\Bigr]$\\
\end{tabular}
\end{ruledtabular}
\end{table*}

\subsection{Radiation-reaction part of the scattering angle}
Note that $E_{\rm rad}$ and $J_{\rm rad}$ do not depend on the unknown gauge parameters, so the latter cannot be fixed from the present computation.

In this case, the linear response formula leads to the following expressions summarized in Tables \ref{chi_rad1}, \ref{chi_rad2}, \ref{chi_rad3}.

\begin{table*}[p]
\caption{\label{chi_rad1} $\chi_{\rm rad}=\sum_{n=3}^{9}\frac{1}{b^{n}}\,\chi_{b^{-n}}+\dots$ (coefficients $\chi_{b^{-3}}$--$\chi_{b^{-5}}$).}
\label{tab:chi_rad}
\renewcommand{\arraystretch}{1.2}
\begin{ruledtabular}
\begin{tabular}{ll}
$\chi_{b^{-3}}$ & $\frac{16}{5}\nu p_\infty^{-1}+p_\infty\Bigl[\frac{80}{7}\nu +\frac{8}{5}\nu^{2} \Bigr]$\\
\hline
$\chi_{b^{-4}}$ & $\frac{121}{15}\pi \nu p_\infty^{-3}+p_\infty^{-1}\Bigl[\frac{23111}{840}\pi \nu +\frac{47}{30}\pi \nu^{2} \Bigr]+\Bigl[-\frac{96}{5}\nu S - \frac{96}{5}\nu S_*\Bigr]+p_\infty^{2}\Bigl[\Bigl(-\frac{1392}{35}\nu -\frac{48}{5}\nu^{2} \Bigr)S + \Bigl(-\frac{1392}{35}\nu -\frac{48}{5}\nu^{2} \Bigr)S_*\Bigr]$\\
\hline
$\chi_{b^{-5}}$ & $\frac{3008}{45}\nu p_\infty^{-5}+p_\infty^{-3}\Bigl[\frac{86368}{525}\nu -\frac{1184}{45}\nu^{2} +\frac{84}{5}\pi^{2} \nu \Bigr]+p_\infty^{-2}\Bigl[-\frac{1889}{30}\pi \nu S - \frac{597}{10}\pi \nu S_*\Bigr]+\Bigl[\Bigl(-\frac{425699}{2240}\pi \nu -\frac{401}{20}\pi \nu^{2} \Bigr)S$ \\
& $+ \Bigl(-\frac{224323}{1344}\pi \nu -\frac{1081}{60}\pi \nu^{2} \Bigr)S_*\Bigr]+p_\infty^{-1}\Bigl[\frac{64}{5}\nu S^{2} + \frac{128}{5}\nu SS_* + \frac{64}{5}\nu S_*^{2}\Bigr]+p_\infty\Bigl[\Bigl(\frac{2496}{35}\nu +\frac{32}{5}\nu^{2} \Bigr)S^{2}$\\
 & $ + \Bigl(\frac{4992}{35}\nu +\frac{64}{5}\nu^{2} \Bigr)SS_* + \Bigl(\frac{2496}{35}\nu +\frac{32}{5}\nu^{2} \Bigr)S_*^{2}\Bigr]$\\
\end{tabular}
\end{ruledtabular}
\end{table*}

\begin{table*}[p]
\caption{\label{chi_rad2} Continuation of Table~\ref{tab:chi_rad}: coefficients $\chi_{b^{-6}}$--$\chi_{b^{-7}}$.}
\renewcommand{\arraystretch}{1.2}
\begin{ruledtabular}
\begin{tabular}{ll}
$\chi_{b^{-6}}$ & $\frac{85}{3}\pi \nu p_\infty^{-7}+p_\infty^{-5}\Bigl[\frac{15679}{60}\pi \nu -\frac{169}{3}\pi \nu^{2} \Bigr]+p_\infty^{-4}\Bigl[\Bigl(-\frac{138176}{225}\nu -\frac{168}{5}\pi^{2} \nu \Bigr)S + \Bigl(-\frac{127232}{225}\nu -\frac{126}{5}\pi^{2} \nu \Bigr)S_*\Bigr]$\\
 & $+p_\infty^{-2}\Bigl[\Bigl(-\frac{25580896}{11025}\nu +\frac{32672}{225}\nu^{2} -\frac{12837}{70}\pi^{2} \nu -\frac{178}{15}\pi^{2} \nu^{2} \Bigr)S + \Bigl(-\frac{2143744}{1225}\nu +\frac{1408}{9}\nu^{2} -\frac{43621}{280}\pi^{2} \nu -\frac{89}{10}\pi^{2} \nu^{2} \Bigr)S_*\Bigr]$\\
 & $+p_\infty^{-3}\Bigl[\frac{1}{1-4\nu}\Bigl(\frac{5137}{120}\pi \nu -\frac{2546}{15}\pi \nu^{2} \Bigr)S^{2} + \frac{1}{1-4\nu}\Bigl(\frac{5047}{60}\pi \nu -\frac{5092}{15}\pi \nu^{2} \Bigr)SS_* + \frac{1}{1-4\nu}\Bigl(\frac{5137}{120}\pi \nu -\frac{2546}{15}\pi \nu^{2} \Bigr)S_*^{2}\Bigr]$\\
 & $+p_\infty^{-1}\Bigl[\frac{1}{1-4\nu}\Bigl(\frac{471619}{1344}\pi \nu -\frac{467167}{336}\pi \nu^{2} -\frac{257}{5}\pi \nu^{3} \Bigr)S^{2} + \frac{1}{1-4\nu}\Bigl(\frac{371247}{560}\pi \nu -\frac{367761}{140}\pi \nu^{2} -\frac{514}{5}\pi \nu^{3} \Bigr)SS_*$\\
 & $ + \frac{1}{1-4\nu}\Bigl(\frac{2099809}{6720}\pi \nu -\frac{2077549}{1680}\pi \nu^{2} -\frac{257}{5}\pi \nu^{3} \Bigr)S_*^{2}\Bigr]+\Bigl[-64\nu S^{3} - 192\nu S^{2}S_* - 192\nu SS_*^{2} - 64\nu S_*^{3}\Bigr]$\\
\hline
$\chi_{b^{-7}}$ & $\frac{2576}{45}\nu p_\infty^{-9}+p_\infty^{-7}\Bigl[\frac{1587856}{1575}\nu -\frac{19864}{45}\nu^{2} +36\pi^{2} \nu \Bigr]+p_\infty^{-6}\Bigl[-827\pi \nu S - \frac{1963}{3}\pi \nu S_*\Bigr]$\\
 & $+p_\infty^{-4}\Bigl[\Bigl(-\frac{12492161}{2240}\pi \nu +\frac{108673}{180}\pi \nu^{2} \Bigr)S + \Bigl(-\frac{27853621}{6720}\pi \nu +\frac{34711}{60}\pi \nu^{2} \Bigr)S_*\Bigr]$\\
 & $+p_\infty^{-5}\Bigl[\frac{1}{1-4\nu}\Bigl(\frac{10304}{25}\nu -\frac{40576}{25}\nu^{2} +\frac{84}{5}\pi^{2} \nu -\frac{336}{5}\pi^{2} \nu^{2} \Bigr)S^{2} + \frac{1}{1-4\nu}\Bigl(\frac{19968}{25}\nu -\frac{81152}{25}\nu^{2} +\frac{168}{5}\pi^{2} \nu -\frac{672}{5}\pi^{2} \nu^{2} \Bigr)SS_*$\\
 & $ + \frac{1}{1-4\nu}\Bigl(\frac{10304}{25}\nu -\frac{40576}{25}\nu^{2} +\frac{84}{5}\pi^{2} \nu -\frac{336}{5}\pi^{2} \nu^{2} \Bigr)S_*^{2}\Bigr]$\\
 & $+p_\infty^{-3}\Bigl[\frac{1}{1-4\nu}\Bigl(\frac{51054592}{11025}\nu -\frac{205138336}{11025}\nu^{2} +\frac{676288}{1575}\nu^{3} +\frac{11464}{35}\pi^{2} \nu -\frac{45793}{35}\pi^{2} \nu^{2} -\frac{131}{5}\pi^{2} \nu^{3} \Bigr)S^{2}$\\
 & $ + \frac{1}{1-4\nu}\Bigl(\frac{90937856}{11025}\nu -\frac{122215168}{3675}\nu^{2} +\frac{1352576}{1575}\nu^{3} +\frac{20688}{35}\pi^{2} \nu -\frac{81961}{35}\pi^{2} \nu^{2} -\frac{262}{5}\pi^{2} \nu^{3} \Bigr)SS_*$\\
 & $ + \frac{1}{1-4\nu}\Bigl(\frac{40729088}{11025}\nu -\frac{32767264}{2205}\nu^{2} +\frac{676288}{1575}\nu^{3} +\frac{35993}{140}\pi^{2} \nu -\frac{7186}{7}\pi^{2} \nu^{2} -\frac{131}{5}\pi^{2} \nu^{3} \Bigr)S_*^{2}\Bigr]$\\
 & $+p_\infty^{-2}\Bigl[\frac{1}{1-4\nu}\Bigl(-\frac{51301}{160}\pi \nu +\frac{5107}{4}\pi \nu^{2} \Bigr)S^{3} + \frac{1}{1-4\nu}\Bigl(-\frac{149397}{160}\pi \nu +\frac{18699}{5}\pi \nu^{2} \Bigr)S^{2}S_*$\\
 & $ + \frac{1}{1-4\nu}\Bigl(-\frac{145671}{160}\pi \nu +\frac{72987}{20}\pi \nu^{2} \Bigr)SS_*^{2} + \frac{1}{1-4\nu}\Bigl(-\frac{47719}{160}\pi \nu +\frac{11863}{10}\pi \nu^{2} \Bigr)S_*^{3}\Bigr]$\\
\end{tabular}
\end{ruledtabular}
\end{table*}

\begin{table*}[p]
\caption{\label{chi_rad3} Continuation of Table~\ref{tab:chi_rad}: coefficients $\chi_{b^{-8}}$--$\chi_{b^{-9}}$.}
\renewcommand{\arraystretch}{1.2}
\begin{ruledtabular}
\begin{tabular}{ll}
$\chi_{b^{-8}}$ & $p_\infty^{-9}\Bigl[\frac{18311}{40}\pi \nu -\frac{1127}{6}\pi \nu^{2} \Bigr]+p_\infty^{-8}\Bigl[\Bigl(-\frac{841504}{225}\nu -72\pi^{2} \nu \Bigr)S + \Bigl(-\frac{206816}{75}\nu -54\pi^{2} \nu \Bigr)S_*\Bigr]$\\
 & $+p_\infty^{-6}\Bigl[\Bigl(-\frac{108930832}{3675}\nu +\frac{315536}{45}\nu^{2} -\frac{10479}{5}\pi^{2} \nu +\frac{1411}{5}\pi^{2} \nu^{2} \Bigr)S + \Bigl(-\frac{227506928}{11025}\nu +\frac{1393616}{225}\nu^{2} -\frac{30219}{20}\pi^{2} \nu +\frac{1137}{5}\pi^{2} \nu^{2} \Bigr)S_*\Bigr]$\\
 & $+p_\infty^{-7}\Bigl[\frac{1}{1-4\nu}\Bigl(\frac{27113}{60}\pi \nu -\frac{26798}{15}\pi \nu^{2} \Bigr)S^{2} + \frac{1}{1-4\nu}\Bigl(\frac{26483}{30}\pi \nu -\frac{53596}{15}\pi \nu^{2} \Bigr)SS_* + \frac{1}{1-4\nu}\Bigl(\frac{27113}{60}\pi \nu -\frac{26798}{15}\pi \nu^{2} \Bigr)S_*^{2}\Bigr]$\\
 & $+p_\infty^{-5}\Bigl[\frac{1}{1-4\nu}\Bigl(\frac{3464709}{320}\pi \nu -\frac{10500229}{240}\pi \nu^{2} +\frac{22861}{15}\pi \nu^{3} \Bigr)S^{2} + \frac{1}{1-4\nu}\Bigl(\frac{4422311}{240}\pi \nu -\frac{1115176}{15}\pi \nu^{2} +\frac{45722}{15}\pi \nu^{3} \Bigr)SS_*$\\
 & $ + \frac{1}{1-4\nu}\Bigl(\frac{7418281}{960}\pi \nu -\frac{7524383}{240}\pi \nu^{2} +\frac{22861}{15}\pi \nu^{3} \Bigr)S_*^{2}\Bigr]+p_\infty^{-4}\Bigl[\frac{1}{1-4\nu}\Bigl(-\frac{985856}{225}\nu +\frac{27334912}{1575}\nu^{2} -\frac{2743}{10}\pi^{2} \nu +\frac{5468}{5}\pi^{2} \nu^{2} \Bigr)S^{3}$\\
 & $ + \frac{1}{1-4\nu}\Bigl(-\frac{3912064}{315}\nu +\frac{5234176}{105}\nu^{2} -\frac{30759}{40}\pi^{2} \nu +\frac{15402}{5}\pi^{2} \nu^{2} \Bigr)S^{2}S_*$\\
 & $ {+} \frac{1}{1{-}4\nu}\Bigl({-}\frac{18689024}{1575}\nu {+}\frac{8335616}{175}\nu^{2} {-}\frac{14391}{20}\pi^{2} \nu {+}2880\pi^{2} \nu^{2} \Bigr)SS_*^{2} {+} \frac{1}{1{-}4\nu}\Bigl({-}\frac{861056}{225}\nu {+}\frac{23842816}{1575}\nu^{2} {-}\frac{8959}{40}\pi^{2} \nu {+}\frac{4466}{5}\pi^{2} \nu^{2} \Bigr)S_*^{3}\Bigr]$\\
\hline
$\chi_{b^{-9}}$ & $-\frac{4864}{225}\nu p_\infty^{-13}+p_\infty^{-11}\Bigl[\frac{1206976}{1575}\nu -\frac{88064}{225}\nu^{2} \Bigr]+p_\infty^{-10}\Bigl[-\frac{15011}{10}\pi \nu S - \frac{10497}{10}\pi \nu S_*\Bigr]+p_\infty^{-8}\Bigl[\Bigl(-\frac{72232809}{2240}\pi \nu +\frac{1539097}{180}\pi \nu^{2} \Bigr)S$\\
 & $ + \Bigl(-\frac{147011101}{6720}\pi \nu +\frac{412049}{60}\pi \nu^{2} \Bigr)S_*\Bigr]+p_\infty^{-9}\Bigl[\frac{1}{1-4\nu}\Bigl(\frac{416384}{225}\nu -\frac{1642496}{225}\nu^{2} +36\pi^{2} \nu -144\pi^{2} \nu^{2} \Bigr)S^{2}$\\
 & $ + \frac{1}{1-4\nu}\Bigl(\frac{809728}{225}\nu -\frac{3284992}{225}\nu^{2} +72\pi^{2} \nu -288\pi^{2} \nu^{2} \Bigr)SS_* + \frac{1}{1-4\nu}\Bigl(\frac{416384}{225}\nu -\frac{1642496}{225}\nu^{2} +36\pi^{2} \nu -144\pi^{2} \nu^{2} \Bigr)S_*^{2}\Bigr]$\\
 & $+p_\infty^{-7}\Bigl[\frac{1}{1-4\nu}\Bigl(\frac{684999104}{11025}\nu -\frac{2788642496}{11025}\nu^{2} +\frac{2930688}{175}\nu^{3} +\frac{18168}{5}\pi^{2} \nu -\frac{73518}{5}\pi^{2} \nu^{2} +498\pi^{2} \nu^{3} \Bigr)S^{2}$\\
 & $ + \frac{1}{1-4\nu}\Bigl(\frac{223959296}{2205}\nu -\frac{4566527104}{11025}\nu^{2} +\frac{5861376}{175}\nu^{3} +\frac{29328}{5}\pi^{2} \nu -23622\pi^{2} \nu^{2} +996\pi^{2} \nu^{3} \Bigr)SS_*$\\
 & $ + \frac{1}{1-4\nu}\Bigl(\frac{450509632}{11025}\nu -\frac{1850684608}{11025}\nu^{2} +\frac{2930688}{175}\nu^{3} +\frac{23547}{10}\pi^{2} \nu -9588\pi^{2} \nu^{2} +498\pi^{2} \nu^{3} \Bigr)S_*^{2}\Bigr]$\\
 & $+p_\infty^{-6}\Bigl[\frac{1}{1-4\nu}\Bigl(-\frac{1492383}{160}\pi \nu +\frac{443855}{12}\pi \nu^{2} \Bigr)S^{3} + \frac{1}{1-4\nu}\Bigl(-\frac{822395}{32}\pi \nu +\frac{309514}{3}\pi \nu^{2} \Bigr)S^{2}S_*$\\
 & $ + \frac{1}{1-4\nu}\Bigl(-\frac{11418943}{480}\pi \nu +\frac{1144547}{12}\pi \nu^{2} \Bigr)SS_*^{2} + \frac{1}{1-4\nu}\Bigl(-\frac{3536023}{480}\pi \nu +\frac{58391}{2}\pi \nu^{2} \Bigr)S_*^{3}\Bigr]$\\
\end{tabular}
\end{ruledtabular}
\end{table*}

\end{widetext}

\section{Discussion}
\label{sec:discussion}

We have computed the energy and angular momentum losses of a binary system with aligned, constant spins along hyperboliclike orbits, using the harmonic-coordinate relative acceleration including radiation-reaction terms up to cubic order in spin. At leading PN order, the spin-orbit and spin-spin losses agree with the MPM results of Refs.~\cite{Bini:2023mdz,Bini:2026oie}. At leading and next-to-leading PN order the energy losses agree with the leading-order PM results of Ref.~\cite{Riva:2022fru} (Appendix~\ref{app:amp}) which, being exact in the velocity, provide nontrivial checks of the terms of order $1/b^4$ (spin-orbit) and $1/b^5$ (spin-spin), and the angular momentum losses agree with the $O(G^2)$ results of Refs.~\cite{Jakobsen:2021lvp,Alessio:2022kwv} (see below).

Requiring agreement with the MPM losses fixes four of the six coefficients of the self-interaction part of ${\mathbf a}_{\rm rr,SS}^{\rm LO}$, Eq.~\eqref{a_rr_SS_LO} [see Eqs.~\eqref{alpha_beta_fix}]; the two remaining ones, $\alpha_3$ and $\beta_3$, parametrize the residual gauge freedom of the radiation-reaction acceleration and drop out of all the gauge-invariant quantities at the orders considered here. Similarly, the balance equations fix 28 of the 64 coefficients of ${\mathbf a}_{\rm rr,SO}^{\rm NLO}$, 54 of the 108 coefficients of ${\mathbf a}_{\rm rr,SS}^{\rm NLO}$ and 40 of the 72 coefficients of ${\mathbf a}_{\rm rr,SSS}^{\rm LO}$ (Tables~\ref{tab:rel_SO}--\ref{tab:rel_SSS}); the remaining ones do not affect the radiated energy and angular momentum at the orders considered.
The balance equations at different orders $\epsilon^k\eta^n$ are independent (the relations of each sector involve, besides its own coefficients, only the free parameters $\alpha_3$, $\beta_3$ of ${\mathbf a}_{\rm rr,SS}^{\rm LO}$), so that each sector can be included or excluded without affecting the others. Table~\ref{tab:counting} summarizes the number of coefficients when the cubic-in-spin and/or the NLO spin-spin sectors are not included; of course, the corresponding losses, Eqs.~\eqref{deltaE_SSS_b_full}, \eqref{deltaL_SSS_b_full} and the NLO terms of Eqs.~\eqref{deltaE_SS_b_full}, \eqref{deltaL_SS_b_full}, are then lost.

Our losses are therefore complete at next-to-leading PN order in the spin-orbit and spin-spin sectors, Eqs.~\eqref{deltaE_SO_b_full}, \eqref{deltaE_SS_b_full}, \eqref{deltaL_SO_b_full} and \eqref{deltaL_SS_b_full}, and at leading PN order in the cubic-in-spin sector, Eqs.~\eqref{deltaE_SSS_b_full} and \eqref{deltaL_SSS_b_full}. Going further requires the NNLO spin-orbit fluxes and radiation-reaction acceleration, as well as the spin-dependent tail contributions, so far available for quasicircular orbits~\cite{Blanchet:2011zv,Bohe:2013cla,Marsat:2013caa}; PM results at fixed order in $G$, such as those of Ref.~\cite{Jakobsen:2023hig}, can then provide independent checks.\\

{\it PM results and further constraints.}\\ 

One may ask whether the PM results reviewed in Sec.~\ref{sec:soa} can provide further constraints on the coefficients of the RR acceleration. The answer is negative, for the following reasons.

\begin{enumerate}
\item PM results are gauge-invariant asymptotic observables ($E_{\rm rad}$, $J_{\rm rad}$, $P_{\rm rad}$, $\chi$, waveform).
By construction, the 124 coefficients left free do not contribute to $E_{\rm sys}$ and $J_{\rm sys}$: no asymptotic datum can fix them.
\item At the orders considered, the PM results are a subset of the information already contained in the MPM fluxes.
For instance, Ref.~\cite{Riva:2022fru} covers only the $1/b^4$ (SO) and $1/b^5$ (SS) terms, whereas the balance is imposed at all orders in $1/b$.
\item The other observables carry no additional information. Indeed, 
\begin{itemize}
\item $\chi_{\rm rad}$: linear response holds also at 4PM SO (verified in Ref.~\cite{Jakobsen:2023hig}), so $\chi_{\rm rad}$ is fixed by $E_{\rm rad}$ and $J_{\rm rad}$;
\item $P_{\rm rad}$: it concerns the CM recoil, not the relative dynamics and it is not considered here;
\item spin kick: it vanishes for aligned spins, since the RR torques vanish identically in this case (Sec.~\ref{sec:ham_to_lag}).
\end{itemize}
\end{enumerate}

{\it Check of $J_{\rm rad}$ at $O(G^2)$ to all orders in spin.}\\

Ref.~\cite{Alessio:2022kwv} [Eqs.~(F27)--(F28)] gives a closed form for Kerr black holes, which reduces to that of Ref.~\cite{Jakobsen:2021lvp} up to quadratic order in spin. In the conventions of the present work
($a_i>0$ for spins parallel to $\mathbf L$, $G=1$), with
\begin{equation}
x=\frac{S+S_*}{Mb}=\frac{a_1+a_2}{b}\,,\qquad c=\frac{2\gamma p_\infty}{2\gamma^2-1}=\frac{2v}{1+v^2}\,,
\end{equation}
one has
\begin{equation}
\label{J2}
J^{(2)}_{\rm rad}=\frac{2\nu^2(2\gamma^2-1)\,\mathcal I(v)}{h\,b}\;\frac{1-c\,x}{1-x^2}\,,
\end{equation}
with the Damour function $\mathcal I(v)$ given by \cite{Damour:2020tta}
\bea
\mathcal I(v)&=&-\frac{16}{3}+\frac{2}{v^2}+\frac{2(3v^2-1)}{v^3}\,{\rm arctanh}\,v\,,\nonumber\\ 
&=& \frac85 v^2+\frac{32}{35}v^4+O(v^6), 
\eea
the same function entering $\chi^{(3)}_{\rm rad}$ in Sec.~\ref{sec:chi} 
and 
$v=p_\infty/\gamma$, $h=\sqrt{1+2\nu(\gamma-1)}$.
Expanding in $x$, with $\Delta J^{\rm sys}=-J_{\rm rad}$:
\bea
&&\Delta J^{\rm sys}_{\rm SO}\big|_{b^{-2}}=\frac{4\nu^2\gamma p_\infty\,\mathcal I(v)}{h\,b^2}(S+S_*)\nonumber\\
&&=\frac{\nu^2(S+S_*)}{b^2}\Big[\frac{32}{5}p_\infty^3+\Big(\frac{16}{35}-\frac{16}{5}\nu\Big)p_\infty^5+\dots\Big]\,,\nonumber\\
&&\Delta J^{\rm sys}_{\rm SS}\big|_{b^{-3}}=-\frac{2\nu^2(2\gamma^2-1)\,\mathcal I(v)}{h\,b^3}(S+S_*)^2\nonumber\\
&&=-\frac{\nu^2(S+S_*)^2}{b^3}\Big[\frac{16}{5}p_\infty^2+\Big(\frac{176}{35}-\frac{8}{5}\nu\Big)p_\infty^4+\dots\Big]\,,\nonumber\\
&&\Delta J^{\rm sys}_{\rm SSS}\big|_{b^{-4}}=\frac{4\nu^2\gamma p_\infty\,\mathcal I(v)}{h\,b^4}(S+S_*)^3\nonumber\\
&&=\frac{\nu^2(S+S_*)^3}{b^4}\Big[\frac{32}{5}p_\infty^3+\Big(\frac{16}{35}-\frac{16}{5}\nu\Big)p_\infty^5+\dots\Big]\,.\nonumber\\
\eea
\begin{itemize}
\item SO: exact agreement with the $1/b^2$ term of Eq.~\eqref{deltaL_SO_b_full}, at LO and NLO;
\item SS: exact agreement with the $1/b^3$ term of Eq.~\eqref{deltaL_SS_b_full}, at LO and NLO
(valid for black holes, $C_{E,i}=1$);
\item SSS: the LO term, $\frac{32}{5}p_\infty^3$, agrees with the $1/b^4$ term of Eq.~\eqref{deltaL_SSS_b_full}.
\end{itemize}

{\it Constraints on higher-order ans\"atze.}\\ 

Finally,  PM results do provide genuine constraints, but on higher-order PN ans\"atze. In fact, 
being exact in the velocity, the PM results contain terms beyond the present accuracy:
\begin{itemize}
\item  The $v^4$ terms of Eq.~\eqref{Erad_PN}
(already given in the appendix):
\begin{itemize}
\item at $1/b^4$ they give relations for $\mathbf a_{\rm rr,SO}^{\rm NNLO}$, free of tail contamination, since the SO tail enters $E_{\rm rad}$ only from $1/b^5$ on;
\item at $1/b^5$ they give relations for $\mathbf a_{\rm rr,SS}^{\rm NNLO}$.
\end{itemize}
One also needs the 4.5PN orbital radiation reaction~\cite{Gopakumar:1997ng,Blanchet:2026suq} (coupled to $E_{\rm SO}^{\rm LO}$) and the corresponding conservative dynamics.
\item Eq.~\eqref{J2} gives:
\begin{itemize}
\item the NNLO terms at $1/b^2$ (SO) and $1/b^3$ (SS);
\item the NLO term of the SSS sector at $1/b^4$: $\big(\frac{16}{35}-\frac{16}{5}\nu\big)p_\infty^5\,\nu^2(S+S_*)^3$;
\item the LO term of the $S^4$ sector at $1/b^5$: $-\frac{16}{5}p_\infty^2\,\nu^2(S+S_*)^4$.
\end{itemize}
\item $J^{(3)}_{\rm rad}$ and $E^{(4)}_{\rm rad}$ (spin-orbit), exact in $v$ \cite{Heissenberg:2023uvo,Jakobsen:2023hig}: they give the NNLO terms, but tails may enter there.
\end{itemize}
However, these inputs only constrain the relations coming from the lowest orders in $1/b$. Constraining the full NNLO ansatz requires the NNLO MPM fluxes.

{\it Generic spin orientations.}\\ 

The extension of the present analysis to precessing spins requires, besides the RR acceleration, a parametrization of the RR spin torques, which then enter the balance laws through the terms discussed in Sec.~\ref{balance}. The total radiated angular momentum is then shared between the orbit and the spins, $\Delta J\neq\Delta L$, and the balance of $E$ and $J$ alone does not separate the two contributions. As shown in Ref.~\cite{Morras:2026gzn} for bound orbits, how the in-plane-spin terms are shared between the torque and the change of the oscillation of $|{\mathbf L}|$ depends on the reaction coordinates (e.g., Burke--Thorne-type coordinates \cite{Maia:2017gxn,Maia:2017yok} or the harmonic ones of Refs.~\cite{Iyer:1993xi,Iyer:1995rn,Wang:2007ntb}
), and only their sum is coordinate independent, in close analogy with the residual gauge freedom of the RR acceleration discussed below. In that case PM results for generic orientations, such as the spin kick including radiation reaction \cite{Jakobsen:2022zsx}, could provide genuine constraints on the torque coefficients.

{\it The 124 free parameters.}\\

Fixing them (see Table~\ref{tab:counting}) requires either a gauge choice (deriving the RR force from a definite prescription), or a \emph{local} Iyer--Will-type balance~\cite{Iyer:1993xi,Iyer:1995rn}
with a polynomial ansatz for the Schott terms, which reduces the free parameters to the actual number of gauge degrees of freedom.
None of the works cited above allows one to do this.

\section*{Acknowledgments}
We thank  L. Blanchet, T. Damour,  A. Geralico, Q. Henry 
for useful discussions and suggestions. We acknowledge  membership to
the Italian Gruppo Nazionale per la Fisica Matematica
(GNFM) of the Istituto Nazionale di Alta Matematica
(INDAM).

\section*{Data availability}
The data that support the findings of this article are
openly available \cite{anc}.

\section*{Use of AI} 
All computational strategies were devised by the authors. Due to the large expressions involved AI tools were used to assist with the LaTeX transcription of the results and to improve the grammatical and lexical accuracy of the manuscript.

\appendix

\begin{widetext}

\section{Passing from the Hamiltonian to the Lagrangian description}
\label{sec:ham_to_lag}

Since the harmonic-coordinate results used below are formulated in Lagrangian terms, i.e., in terms of $(x,\dot x)$ rather than $(x,p)$, it is useful to show explicitly how the dissipative Hamiltonian system \eqref{new_eq_parentesi_poiss} is mapped into a Lagrangian one.
The Legendre transformation is performed on the orbital variables only, the spins being kept as independent variables, with their own Poisson algebra; strictly speaking, the resulting function is then a Routhian, but we will keep calling it Lagrangian.
All the functions below depend in general on $(x,v,S)$, and the spins evolve according to the last of Eqs.~\eqref{new_eq_parentesi_poiss}, torques included ($a=1,2$ labels the bodies). The case of aligned and constant spins will be recovered at the end of the next subsection.

The first set of Hamilton's equations \eqref{new_eq_parentesi_poiss} is not affected by the radiation-reaction force and defines the velocity as a function on phase space
\beq
\label{v_of_xp}
v^i\equiv\dot x^i=\frac{\partial H}{\partial p_i}(x,p,S)\,.
\eeq
The Jacobian of this map with respect to the momenta is the Hessian matrix $Q^{ij}$ introduced above, which is non-degenerate within the PN expansion. For instance, at the Newtonian level $H_{\rm N}=\frac{1}{2\mu}\left(p_r^2+\frac{p_\phi^2}{r^2}\right)-\frac{\mu}{r}$, where $\mu$ denotes the reduced mass $\mu=m_1 m_2/M$, and
\beq
\label{Q_N}
Q^{ij}_{\rm N}=\frac{1}{\mu}{\rm diag}\left[1\,,\,\frac{1}{r^2}\right]\,,
\eeq
PN and spin corrections being small. Eq.~\eqref{v_of_xp} can then be inverted (perturbatively in $\eta$) as $p_i=P_i(x,v,S)$, and the Lagrangian is defined as the Legendre transform of the Hamiltonian with respect to the orbital momenta,
\beq
\label{Legendre}
{\mathcal L}(x,v,S)=P_i(x,v,S)\,v^i-H\big(x,P(x,v,S),S\big)\,.
\eeq
Differentiating Eq.~\eqref{Legendre} with respect to $v^i$, $x^i$ and $\bS_a$, all the terms containing derivatives of $P_j$ cancel because of Eq.~\eqref{v_of_xp}, leaving the relations
\bea
\label{Legendre_rel}
\frac{\partial{\mathcal L}}{\partial v^i}&=&P_i(x,v,S)\,,\qquad
\frac{\partial{\mathcal L}}{\partial x^i}\bigg|_{v,S}=-\frac{\partial H}{\partial x^i}\bigg|_{p,S}\,,\nonumber\\
\frac{\partial{\mathcal L}}{\partial \bS_a}\bigg|_{x,v}&=&-\frac{\partial H}{\partial \bS_a}\bigg|_{x,p}=-{\boldsymbol\Omega}_a\,,
\eea
so that the spin evolution equations \eqref{new_eq_parentesi_poiss} read, in Lagrangian variables,
\beq
\label{spin_lagr}
\dot\bS_a=-\frac{\partial{\mathcal L}}{\partial\bS_a}\times\bS_a+{\boldsymbol{\mathcal T}}_a\,.
\eeq
Furthermore, differentiating Eq.~\eqref{v_of_xp} at fixed $(x,S)$ gives $\delta v^i=Q^{ij}\delta p_j$, so that the kinetic matrix of the Lagrangian is the inverse of the Hessian of the Hamiltonian,
\beq
\label{W_def}
W_{ij}\equiv\frac{\partial^2{\mathcal L}}{\partial v^i\partial v^j}=\frac{\partial P_i}{\partial v^j}=\left(Q^{-1}\right)_{ij}\,,
\eeq
while differentiating it at fixed $(v,S)$ and at fixed $(x,v)$ gives, respectively,
\bea
\label{mixed_der}
\frac{\partial^2{\mathcal L}}{\partial v^i\partial x^j}&=&\frac{\partial P_i}{\partial x^j}=-W_{ik}\,\frac{\partial^2 H}{\partial p_k\partial x^j}\,,\\
\label{mixed_der_S}
\frac{\partial^2{\mathcal L}}{\partial v^i\partial \bS_a}&=&\frac{\partial P_i}{\partial \bS_a}=-W_{ik}\,\frac{\partial {\boldsymbol\Omega}_a}{\partial p_k}\,,
\eea
where here and below all functions of the momenta are evaluated at $p=P(x,v,S)$.

\subsection{Equations of motion}

By virtue of Eqs.~\eqref{Legendre_rel}, the equations $\dot p_i=-\partial H/\partial x^i+{\mathcal F}_i$ become
\beq
\label{EL_F}
\frac{d}{dt}\frac{\partial{\mathcal L}}{\partial\dot x^i}-\frac{\partial{\mathcal L}}{\partial x^i}=\bar{\mathcal F}_i(x,\dot x,S)\,,
\eeq
where
\beq
\label{F_bar}
\bar{\mathcal F}_i(x,v,S)\equiv{\mathcal F}_i\big(x,P(x,v,S),S\big)
\eeq
is the radiation-reaction force re-expressed in terms of the velocities, and $d/dt$ denotes the total time derivative along the full flow, spin evolution \eqref{spin_lagr} included. Eq.~\eqref{EL_F}, together with Eq.~\eqref{spin_lagr}, is the Lagrangian counterpart of Eqs.~\eqref{new_eq_parentesi_poiss}, and calls for two comments.
First, since it adds to $\dot p_i$, the force carries a lower index: it is a covector, i.e., a generalized force in the sense of Lagrange, whose virtual work is $\bar{\mathcal F}_i\,\delta x^i$, and it transforms as a gradient under point transformations $x\to x'(x)$. Denoting by ${\boldsymbol{\mathcal F}}$ the corresponding force vector, ${\boldsymbol{\mathcal F}}\cdot d{\mathbf x}={\mathcal F}_r\,dr+{\mathcal F}_\phi\,d\phi$ implies
\beq
\label{F_polar}
{\mathcal F}_r={\boldsymbol{\mathcal F}}\cdot\bn\,,\qquad{\mathcal F}_\phi=r\,{\boldsymbol{\mathcal F}}\cdot\blam\,,
\eeq
with $\blam=\hat{\bm z}\times\bn$.
Second, even when ${\mathcal F}_i$ has no explicit dependence on the spins, $\bar{\mathcal F}_i$ acquires one through the Legendre map $P_i(x,v,S)$ (see the example below).

Expanding the total time derivative in Eq.~\eqref{EL_F}, which acts also on the spin dependence of $\partial{\mathcal L}/\partial v^i$, gives
\bea
W_{ij}\ddot x^j&=&\frac{\partial{\mathcal L}}{\partial x^i}-\frac{\partial^2{\mathcal L}}{\partial v^i\partial x^k}\,v^k\nonumber\\
&-&\sum_{a=1}^{2}\frac{\partial^2{\mathcal L}}{\partial v^i\partial \bS_a}\cdot\dot\bS_a+\bar{\mathcal F}_i\,,
\eea
that is, by Eq.~\eqref{W_def},
\bea
\label{acc_lagr}
\ddot x^i&=&Q^{ij}\left(\frac{\partial{\mathcal L}}{\partial x^j}-\frac{\partial^2{\mathcal L}}{\partial v^j\partial x^k}\,v^k
-\sum_{a=1}^{2}\frac{\partial^2{\mathcal L}}{\partial v^j\partial \bS_a}\cdot\dot\bS_a\right)\nonumber\\
&+&Q^{ij}\,\bar{\mathcal F}_j\,.
\eea
Using Eqs.~\eqref{Legendre_rel}, \eqref{mixed_der} and \eqref{v_of_xp}, the first two terms in the bracket give
\beq
-Q^{ij}\frac{\partial H}{\partial x^j}+\frac{\partial^2 H}{\partial p_i\partial x^k}\frac{\partial H}{\partial p_k}\,,
\eeq
i.e., the orbital part of $\{\{x^i,H\},H\}$, while, by Eq.~\eqref{mixed_der_S} and the spin evolution equations, the last one gives
\bea
&&\sum_{a=1}^{2}\frac{\partial{\boldsymbol\Omega}_a}{\partial p_i}\cdot\left({\boldsymbol\Omega}_a\times\bS_a\right)
+\sum_{a=1}^{2}\frac{\partial{\boldsymbol\Omega}_a}{\partial p_i}\cdot{\boldsymbol{\mathcal T}}_a\,.
\eea
The precession term is precisely the spin-sector contribution to $\{\{x^i,H\},H\}$ [see Eqs.~\eqref{poisson_def} and \eqref{cons_parts}], so that Eq.~\eqref{acc_lagr} coincides with Eq.~\eqref{eq_rddot_phiddot}, as it should. The split ${\mathbf a}={\mathbf a}_{\rm cons}+{\mathbf a}_{\rm rr}$ used in the next section is therefore given by
\bea
\label{a_split_HL}
a^i_{\rm cons}(x,v,S)&=&\{\{x^i,H\},H\}\big|_{p=P(x,v,S)}\,,\nonumber\\
a^i_{\rm rr}(x,v,S)&=&Q^{ij}\,\bar{\mathcal F}_j
+\sum_{a=1}^{2}\frac{\partial{\boldsymbol\Omega}_a}{\partial p_i}\cdot{\boldsymbol{\mathcal T}}_a\,,
\eea
with $Q^{ij}$ and $\partial{\boldsymbol\Omega}_a/\partial p_i$ evaluated at $p=P(x,v,S)$: the RR force enters the RR acceleration through the inverse kinetic matrix $W^{-1}=Q$, the torques through the momentum derivatives of the precession frequencies (in polar coordinates the RR parts of $\ddot r$ and $\ddot\phi$ are ${\mathbf a}_{\rm rr}\cdot\bn$ and ${\mathbf a}_{\rm rr}\cdot\blam/r$, respectively). Spin-dependent terms in ${\mathbf a}_{\rm rr}$ thus arise from four sources: the explicit spin dependence of ${\mathcal F}_i$, the spin dependence of the Legendre map $P_i(x,v,S)$ entering Eq.~\eqref{F_bar}, that of $Q^{ij}$, and the torques.

For aligned spins the Hamiltonian is invariant under rotations of the orbital variables around the $z$ axis, so that $\phi$ is cyclic, ${\mathcal L}={\mathcal L}(r,\dot r,\dot\phi,S)$, and Eqs.~\eqref{EL_F} read
\bea
\label{EL_F_polar}
\frac{d}{dt}\frac{\partial{\mathcal L}}{\partial\dot r}-\frac{\partial{\mathcal L}}{\partial r}&=&\bar{\mathcal F}_r\,,\nonumber\\
\frac{d}{dt}\frac{\partial{\mathcal L}}{\partial\dot\phi}&=&\bar{\mathcal F}_\phi\,.
\eea
Moreover, ${\boldsymbol\Omega}_a$, $\hat{\bm z}$ and $\bS_a$ are all parallel, so that the precession terms in Eqs.~\eqref{spin_lagr} and \eqref{acc_lagr} vanish identically and $\dot\bS_a={\boldsymbol{\mathcal T}}_a$. The spins then remain aligned only if ${\boldsymbol{\mathcal T}}_a$ is parallel to $\hat{\bm z}$, and they are constant, as assumed in this work, if and only if ${\boldsymbol{\mathcal T}}_a=0$.
For aligned spins this is not an additional assumption. The RR torques preserve the spin magnitudes, $\bS_a\cdot{\boldsymbol{\mathcal T}}_a=0$, while the reflection symmetry about the orbital plane, under which the configuration is invariant and the in-plane components of any axial vector change sign, forces ${\boldsymbol{\mathcal T}}_a\parallel\hat{\bm z}$; hence ${\boldsymbol{\mathcal T}}_a=0$. Explicitly, each term of the leading quadratic-in-spin RR torque of Refs.~\cite{Wang:2007ntb,Maia:2017yok} (see Sec.~II~B of Ref.~\cite{Morras:2026gzn}, where the sign of the spin-induced-quadrupole term of Ref.~\cite{Maia:2017yok} is corrected) contains one of the factors $\bS_1\times\bS_2$, $\bS_a\cdot{\mathbf x}$ or $\bS_a\cdot\bv$, and vanishes for aligned spins; by the same symmetry argument, so does the linear-in-spin torque \cite{Will:2005sn,Maia:2017gxn}. For misaligned spins, instead, the orbital average of the quadratic-in-spin torque is nonzero and changes the loss of orbital angular momentum at the same order as the spin-spin fluxes \cite{Morras:2026gzn}. In this case the spins enter all the expressions above only as parameters, the time derivatives in Eqs.~\eqref{EL_F_polar} do not act on them, and ${\mathbf a}_{\rm rr}$ reduces to $Q^{ij}\bar{\mathcal F}_j$.

The energy function associated with ${\mathcal L}$,
\beq
\label{E_lagr}
E(x,v,S)\equiv v^i\frac{\partial{\mathcal L}}{\partial v^i}-{\mathcal L}=H\big(x,P(x,v,S),S\big)\,,
\eeq
is conserved by the conservative dynamics (spin precession included), while along the full dynamics Eqs.~\eqref{EL_F}, \eqref{Legendre_rel} and \eqref{spin_lagr} give
\bea
\label{dEdt_power}
\frac{dE}{dt}&=&v^i\left(\frac{d}{dt}\frac{\partial{\mathcal L}}{\partial v^i}-\frac{\partial{\mathcal L}}{\partial x^i}\right)-\sum_{a=1}^{2}\frac{\partial{\mathcal L}}{\partial \bS_a}\cdot\dot\bS_a\nonumber\\
&=&\bar{\mathcal F}_i\,v^i+\sum_{a=1}^{2}{\boldsymbol\Omega}_a\cdot{\boldsymbol{\mathcal T}}_a\,,
\eea
since ${\boldsymbol\Omega}_a\cdot({\boldsymbol\Omega}_a\times\bS_a)=0$: the RR force contributes through its power, $\bar{\mathcal F}_i\,v^i=\bar{\mathcal F}_r\,\dot r+\bar{\mathcal F}_\phi\,\dot\phi$, the torques through ${\boldsymbol\Omega}_a\cdot{\boldsymbol{\mathcal T}}_a$.
Eq.~\eqref{dEdt_power} is consistent with the split \eqref{a_split_HL}. In fact, $\partial E/\partial v^i=W_{ij}v^j$ and $\partial E/\partial\bS_a|_{x,v}={\boldsymbol\Omega}_a-v^jW_{jk}\,\partial{\boldsymbol\Omega}_a/\partial p_k$, so that
\bea
\label{dEdt_check}
\frac{\partial E}{\partial v^i}\,a^i_{\rm rr}+\sum_{a=1}^{2}\frac{\partial E}{\partial \bS_a}\cdot{\boldsymbol{\mathcal T}}_a
&=&\bar{\mathcal F}_k\,v^k\nonumber\\
&+&\sum_{a=1}^{2}{\boldsymbol\Omega}_a\cdot{\boldsymbol{\mathcal T}}_a\,,
\eea
the terms containing $\partial{\boldsymbol\Omega}_a/\partial p_k$ cancelling between the two contributions, while the remaining terms of $dE/dt$, i.e., $(\partial E/\partial x^i)\,v^i+(\partial E/\partial v^i)\,a^i_{\rm cons}+\sum_a(\partial E/\partial\bS_a)\cdot({\boldsymbol\Omega}_a\times\bS_a)$, sum to zero. The left-hand side of Eq.~\eqref{dEdt_check} is the integrand of $E_{\rm sys}$ entering the energy balance discussed below (for ${\boldsymbol{\mathcal T}}_a=0$ it reduces to $(\partial E/\partial v^i)\,a^i_{\rm rr}$).

Similarly, for aligned spins the canonical orbital angular momentum $L_{\rm can}\equiv\partial{\mathcal L}/\partial\dot\phi=P_\phi$ satisfies
\beq
\label{dJdt_torque}
\frac{dL_{\rm can}}{dt}=\bar{\mathcal F}_\phi=r\,{\boldsymbol{\mathcal F}}\cdot\blam=({\mathbf x}\times{\boldsymbol{\mathcal F}})\cdot\hat{\bm z}\,,
\eeq
while the total angular momentum $J=L_{\rm can}+S_1+S_2$ ($z$ components), i.e., the generator of rotations, which is conserved by the conservative dynamics, satisfies
\beq
\label{dJtot_dt}
\frac{dJ}{dt}=\bar{\mathcal F}_\phi+\sum_{a=1}^{2}{\mathcal T}_a^z\,.
\eeq
Eqs.~\eqref{dEdt_power} and \eqref{dJtot_dt} are the mechanical losses entering the left-hand side of the balance laws \eqref{balance_laws}; for ${\boldsymbol{\mathcal T}}_a=0$ they reduce to the power and to the torque of the RR force, respectively.

As an example let us consider the Newtonian and leading-order spin-orbit dynamics.
Keeping only $O(\epsilon\eta^3)$  contributions, the canonical Hamiltonian for aligned spins reads \cite{Damour:2007nc,Damour:2008qf}
\beq
\label{H_N_SO}
H=\frac{1}{2\mu}\left(p_r^2+\frac{p_\phi^2}{r^2}\right)-\frac{\mu}{r}+\frac{g}{r^3}\,p_\phi\,,
\eeq
with $g\equiv 2S+\frac32 S_*$, where $S$ and $S_*$ denote the $z$ components of $\bS$ and $\bS_*$. Correspondingly,
\beq
{\boldsymbol\Omega}_a=\frac{g_a\,p_\phi}{r^3}\,\hat{\bm z}\,,\qquad g_1=2+\frac{3m_2}{2m_1}\,,\quad g_2=2+\frac{3m_1}{2m_2}\,,
\eeq
with $g=g_1S_1+g_2S_2$, are parallel to the spins, and the precession terms vanish, in agreement with the general discussion above. The spin-orbit term is linear in the momenta and does not modify the Hessian, $Q^{ij}=Q^{ij}_{\rm N}$. Eq.~\eqref{v_of_xp} gives
\beq
\dot r=\frac{p_r}{\mu}\,,\qquad \dot\phi=\frac{p_\phi}{\mu r^2}+\frac{g}{r^3}\,,
\eeq
whence $P_r=\mu\dot r$, $P_\phi=\mu r^2\left(\dot\phi-g/r^3\right)$, and Eq.~\eqref{Legendre} yields
\bea
\label{L_N_SO}
{\mathcal L}&=&\frac{\mu}{2}\left[\dot r^2+r^2\left(\dot\phi-\frac{g}{r^3}\right)^2\right]+\frac{\mu}{r}\nonumber\\
&=&\frac{\mu}{2}v^2+\frac{\mu}{r}-\frac{g}{r^3}\,L_{\rm N}+O(\epsilon^2)\,,
\eea
with $L_{\rm N}=\mu r^2\dot\phi$, in agreement with the general rule that a small correction $H_1$ to the Hamiltonian enters the Lagrangian as ${\mathcal L}_1=-H_1|_{p=P(x,v,S)}$. The energy \eqref{E_lagr} and the canonical orbital angular momentum are then
\bea
\label{EJ_can}
E&=&\frac{\mu}{2}v^2-\frac{\mu}{r}+O(\epsilon^2)\,,\nonumber\\
L_{\rm can}&=&L_{\rm N}-\frac{\mu g}{r}\,,
\eea
i.e., in canonical variables the energy has no leading-order spin-orbit term, the latter being linear in the velocities in Eq.~\eqref{L_N_SO}. Finally, the force in Lagrangian variables is
\beq
\label{F_bar_SO}
\bar{\mathcal F}_{r,\phi}={\mathcal F}_{r,\phi}\left(r,\,\mu\dot r,\,\mu r^2\dot\phi-\frac{\mu g}{r}\right)\,,
\eeq
so that, once expanded at linear order in $g$, the leading-order (spin-independent) RR force generates spin-orbit terms of $O(\epsilon\eta^8)$, i.e., of the same order as ${\mathbf a}_{\rm rr,SO}^{\rm LO}$ (Table~\ref{acc_rr}).
In the presence of (aligned) torques, since $\partial{\boldsymbol\Omega}_a/\partial p_r=0$ and $\partial{\boldsymbol\Omega}_a/\partial p_\phi=(g_a/r^3)\,\hat{\bm z}$, Eq.~\eqref{a_split_HL} would give the additional contribution $\dot g/r^3$ to the RR part of $\ddot\phi$ only, with $\dot g=g_1{\mathcal T}_1^z+g_2{\mathcal T}_2^z$, while Eq.~\eqref{dEdt_power} would acquire the term $p_\phi\,\dot g/r^3$.

\subsection{Harmonic coordinates and generalized Lagrangians}

The Lagrangian \eqref{Legendre} is an ordinary one (it depends on positions and velocities only, besides the spins) and is expressed in the same variables as the Hamiltonian, e.g., ADM-type coordinates with canonical spins. From 2PN on, instead, the harmonic-coordinate equations of motion derive from a generalized Lagrangian, depending also on accelerations \cite{Damour:1981ntn,Damour:1985mt,Blanchet:2013haa}. The two descriptions are physically equivalent, the corresponding position variables being related by a velocity-dependent (contact) transformation
\beq
\label{contact}
x^i=x_{\rm h}^i+\xi^i(x_{\rm h},v_{\rm h},S)\,,
\eeq
such that ${\mathcal L}_{\rm h}(x_{\rm h},v_{\rm h},a_{\rm h})={\mathcal L}(x_{\rm h}+\xi,v_{\rm h}+\dot\xi)$, up to a total time derivative and to terms quadratic in the equations of motion (``double zeros''), which do not affect the conservative dynamics \cite{Damour:1985mt,Damour:1990jh, Damour:2000ni,deAndrade:2000gf,Schafer:2018jfw}.
Here and below we restrict to aligned constant spins, i.e., ${\boldsymbol{\mathcal T}}_a=0$, so that $\xi$ has no explicit time dependence; for nonvanishing torques $\dot\xi$ would also contain terms in $\dot\bS_a$, and ${\mathcal L}_{\rm h}$ would depend on $\dot\bS_a$ as well.
In the presence of RR the generalized Euler-Lagrange equations read
\beq
\label{EL_gen}
\frac{\partial{\mathcal L}_{\rm h}}{\partial x_{\rm h}^j}-\frac{d}{dt}\frac{\partial{\mathcal L}_{\rm h}}{\partial v_{\rm h}^j}+\frac{d^2}{dt^2}\frac{\partial{\mathcal L}_{\rm h}}{\partial a_{\rm h}^j}=-{\mathcal F}^{\rm h}_j\,,
\eeq
and the harmonic RR force follows from the variation of the action under Eq.~\eqref{contact}, $\delta x^i=(\delta^i_j+\partial\xi^i/\partial x_{\rm h}^j)\,\delta x_{\rm h}^j+(\partial\xi^i/\partial v_{\rm h}^j)\,\delta v_{\rm h}^j$, after an integration by parts:
\beq
\label{F_h}
{\mathcal F}^{\rm h}_j=\left(\delta^i_j+\frac{\partial\xi^i}{\partial x_{\rm h}^j}\right)\bar{\mathcal F}_i-\frac{d}{dt}\left(\frac{\partial\xi^i}{\partial v_{\rm h}^j}\,\bar{\mathcal F}_i\right)\,,
\eeq
with $\bar{\mathcal F}_i$ evaluated at $(x_{\rm h}+\xi,v_{\rm h}+\dot\xi)$. For a point transformation ($\partial\xi^i/\partial v_{\rm h}^j=0$) Eq.~\eqref{F_h} reduces to the covector transformation law mentioned above. If double-zero terms are added to ${\mathcal L}_{\rm h}$, their variation is proportional to the equations of motion, hence, in the presence of dissipation, to the force itself: they produce further terms linear in ${\mathcal F}$ (and its time derivatives), which must be included consistently. Note also that the energy function of ${\mathcal L}_{\rm h}$,
\bea
\label{E_gen}
E_{\rm h}&=&\left(\frac{\partial{\mathcal L}_{\rm h}}{\partial v_{\rm h}^i}-\frac{d}{dt}\frac{\partial{\mathcal L}_{\rm h}}{\partial a_{\rm h}^i}\right)v_{\rm h}^i\nonumber\\
&+&\frac{\partial{\mathcal L}_{\rm h}}{\partial a_{\rm h}^i}\,a_{\rm h}^i-{\mathcal L}_{\rm h}\,,
\eea
satisfies, by Eq.~\eqref{EL_gen}, $dE_{\rm h}/dt={\mathcal F}^{\rm h}_i\,v_{\rm h}^i$, generalizing Eq.~\eqref{dEdt_power} with ${\boldsymbol{\mathcal T}}_a=0$.

In the orbital sector the harmonic and ADM position variables differ starting at 2PN \cite{Damour:1985mt}, so that $\xi=O(\eta^4)$ and the corrections in Eq.~\eqref{F_h} are $O(\eta^9)$, beyond the accuracy needed in the SO sector. In the spin sector, instead, the passage from canonical spin variables to the covariant spin supplementary condition generally adopted in harmonic coordinates \cite{Kidder:1995zr,Faye:2006gx,Bohe:2012mr} involves a shift of $O(\epsilon\eta^3)$. At leading order
\beq
\label{xi_SO}
\boldsymbol{\xi}=-\frac12\,\bS_*\times\bv\,,\qquad \dot{\boldsymbol{\xi}}=-\frac12\,\bS_*\times{\mathbf a}_{\rm N}\,,
\eeq
with ${\mathbf a}_{\rm N}=-{\mathbf x}/r^3$. Indeed, replacing ${\mathbf x}\to{\mathbf x}+\boldsymbol{\xi}$ and $\bv\to\bv+\dot{\boldsymbol{\xi}}$ in Eqs.~\eqref{EJ_can} one recovers exactly the terms $E_{\rm SO}^{\rm LO}$ and $(L_{\rm SO}^{\rm LO})_z$ of Tables~\ref{E_cons} and \ref{J_cons}, which shows that the nonvanishing harmonic $E_{\rm SO}^{\rm LO}$ is entirely due to the shift \eqref{xi_SO}. Correspondingly, Eq.~\eqref{F_h} gives, in Cartesian components,
\bea
\label{F_h_SO}
{\boldsymbol{\mathcal F}}^{\rm h}&=&\bar{\boldsymbol{\mathcal F}}
-\frac12\Big[(\bS_*\times\bv)\cdot\nabla_{\mathbf x}+(\bS_*\times{\mathbf a}_{\rm N})\cdot\nabla_{\bv}\Big]\bar{\boldsymbol{\mathcal F}}\nonumber\\
&+&\frac12\,\dot{\bar{\boldsymbol{\mathcal F}}}\times\bS_*+O(\epsilon^2)\,,
\eea
all quantities being evaluated at $({\mathbf x}_{\rm h},\bv_{\rm h})$. The extra terms are of $O(\epsilon\eta^8)$: the change of spin supplementary condition affects the RR force already at the level of ${\mathbf a}_{\rm rr,SO}^{\rm LO}$, on top of the residual gauge freedom of the RR force itself \cite{Iyer:1993xi,Iyer:1995rn,Bini:2026suo}. At NLO accuracy, $O(\epsilon\eta^{10})$ [in the present work ${\mathbf a}_{\rm rr,SO}^{\rm NLO}$ is parametrized directly in harmonic coordinates, Sec.~\ref{sec:acc_rr_spin}], if ${\mathcal F}^{\rm h}$ is obtained from a canonical force through Eq.~\eqref{F_h}, the NLO spin-orbit part of $\boldsymbol\xi$, of $O(\epsilon\eta^5)$, contributes as well (through the LO RR force), together with the LO shift \eqref{xi_SO} acting on the NLO RR force.

 Note that at quadratic order in spin a   $\xi_{\rm SS}=O(\epsilon^2 \eta^4)$ once inserted in the LO radiation reaction force implies a contribution $O(\epsilon^2 \eta^9)$ which should be coherently taken into account. The present work bypasses the construction of the canonical quadratic-in-spin RR force by performing a comparison at the level of observables, i.e.\ the radiated energy and the radiated angular momentum (Sec.~\ref{balance}),  using for ${\mathbf a}^{\rm LO}_{\rm rr,SS}$ (and for ${\mathbf a}^{\rm NLO}_{\rm rr,SO}$, ${\mathbf a}^{\rm NLO}_{\rm rr,SS}$) directly in harmonic coordinates an ansatz with undetermined coefficients [Eqs.~\eqref{a_rr_SO_NLO}, \eqref{a_rr_SS_param} and \eqref{a_rr_SS_NLO}], so that $\xi_{\rm SS}$ is automatically accounted for. 
 The same strategy is adopted for ${\mathbf a}^{\rm LO}_{\rm rr,SSS}$ [Eq.~\eqref{a_rr_SSS_LO}], whose coefficients are only partially fixed by the balance equations (see Secs.~\ref{sec:acc_rr_spin} and \ref{balance}).

\section{Modified harmonic-coordinate relative acceleration}
\label{app:acc}

The relative acceleration consists of several contributions. Tables \ref{acc_terms} and \ref{acc_terms_rad} summarize the original works in which these terms have been computed over the years. Nevertheless, it is useful to collect all of them here: Tables~\ref{acc_all}, \ref{acc_SO}, \ref{acc_SS}, \ref{acc_SSS} and \ref{acc_rr} list, respectively, the orbital (up to 3PN), spin-orbit, spin-spin, cubic-in-spin and radiation-reaction contributions, with the PN bookkeeping of Eq.~\eqref{a_rel_all}. The self-interaction part of ${\mathbf a}_{\rm rr,SS}^{\rm LO}$ is derived in Sec.~\ref{sec:acc_rr_spin}. As a check of the transcription, the conserved energy and angular momentum of Appendix~\ref{app:cons} are conserved by these accelerations (for aligned spins) up to $O(\eta^7)$.

We work here in units $G=c=1$  (keeping $M$ explicit, whereas $G=M=1$ in the main text, and with $\eta$ used only as a PN bookkeeping parameter in the total acceleration)  and use standard notation:  $\mathbf{n}=\mathbf{x}/r$, $\mathbf{v}=\dot{\mathbf{x}}$, $v^2=\mathbf{v}\cdot\mathbf{v}$, $\dot r=\mathbf{n}\cdot\mathbf{v}$;
$M=m_1+m_2$, $\nu=m_1m_2/M^2$, $\mu=M\nu$;
$\mathbf{S}=\mathbf{S}_1+\mathbf{S}_2$, $\mathbf{S}_*=\frac{m_2}{m_1}\mathbf{S}_1+\frac{m_1}{m_2}\mathbf{S}_2$.
Moreover, we denote the triple product as
$(\mathbf{a},\mathbf{b},\mathbf{c})\equiv\mathbf{a}\cdot(\mathbf{b}\times\mathbf{c})$.

\begin{table}[h]
\caption{\label{acc_all} Harmonic-coordinate conservative relative acceleration ($G=c=1$): orbital contributions up to 3PN.
Notation: $\mathbf n=\mathbf x/r$, $\mathbf v=\dot{\mathbf x}$, $v^2=\mathbf v\cdot\mathbf v$, $\dot r=\mathbf n\cdot\mathbf v$, $(\mathbf a,\mathbf b,\mathbf c)\equiv\mathbf a\cdot(\mathbf b\times\mathbf c)$, $\tilde{\mathbf L}_N=\mathbf x\times\mathbf v$.
}
\begin{ruledtabular}
\begin{tabular}{ll}
$\mathbf{a}_{\mathrm{N}}$ & $-\frac{M}{r^2}\,\mathbf{n}$\\
\hline
$\mathbf{a}_{1\mathrm{PN}}$ & $-\frac{M}{r^2}\Bigg\{\mathbf{n}\bigg[\left(1+3\nu\right)v^{2}-\frac{3}{2}\nu \dot{r}^{2}+\frac{M}{r}\left(-4-2\nu\right)\bigg]+\left(-4+2\nu\right)\dot{r}\,\mathbf{v}\Bigg\}$\\
\hline
$\mathbf{a}_{2\mathrm{PN}}$ & $-\frac{M}{r^2}\Bigg\{\mathbf{n}\bigg[\left(3\nu-4\nu^{2}\right)v^{4}+\left(-\frac{9}{2}\nu+6\nu^{2}\right)\dot{r}^{2}v^{2}+\left(\frac{15}{8}\nu-\frac{45}{8}\nu^{2}\right)\dot{r}^{4}
+\frac{M}{r}\bigg(\left(-\frac{13}{2}\nu+2\nu^{2}\right)v^{2}+\left(-2-25\nu-2\nu^{2}\right)\dot{r}^{2}\bigg)$\\
& $+\frac{M^{2}}{r^{2}}\left(9+\frac{87}{4}\nu\right)\bigg]+\dot{r}\,\mathbf{v}\bigg[\left(-\frac{15}{2}\nu-2\nu^{2}\right)v^{2}+\left(\frac{9}{2}\nu+3\nu^{2}\right)\dot{r}^{2}+\frac{M}{r}\left(2+\frac{41}{2}\nu+4\nu^{2}\right)\bigg]\Bigg\}$\\
\hline
$\mathbf{a}_{3\mathrm{PN}}$ & $-\frac{M}{r^2}\Bigg\{\mathbf{n}\bigg[\left(\frac{11}{4}\nu-\frac{49}{4}\nu^{2}+13\nu^{3}\right)v^{6}+\left(-\frac{15}{2}\nu+\frac{237}{8}\nu^{2}-\frac{45}{2}\nu^{3}\right)\dot{r}^{2}v^{4}
+\left(\frac{15}{2}\nu-\frac{135}{4}\nu^{2}+\frac{255}{8}\nu^{3}\right)\dot{r}^{4}v^{2}$\\
&$+\left(-\frac{35}{16}\nu+\frac{175}{16}\nu^{2}-\frac{175}{16}\nu^{3}\right)\dot{r}^{6}+\frac{M}{r}\bigg(\left(\frac{75}{4}\nu+8\nu^{2}-10\nu^{3}\right)v^{4}+\left(-121\nu+16\nu^{2}+20\nu^{3}\right)\dot{r}^{2}v^{2}$\\
& $+\left(79\nu-\frac{69}{2}\nu^{2}-30\nu^{3}\right)\dot{r}^{4}\bigg)+\frac{M^{2}}{r^{2}}\bigg(\left(\left(-\frac{20827}{840}-\frac{123}{64}\pi^2\right)\nu+\nu^{3}\right)v^{2}$\\
& $+\left(1+\left(\frac{22717}{168}+\frac{615}{64}\pi^2\right)\nu+\frac{11}{8}\nu^{2}-7\nu^{3}\right)\dot{r}^{2}\bigg)+\frac{M^{3}}{r^{3}}\left(-16+\left(-\frac{1399}{12}+\frac{41}{16}\pi^2\right)\nu-\frac{71}{2}\nu^{2}\right)\bigg]$\\
& $+\dot{r}\,\mathbf{v}\bigg[\left(-\frac{65}{8}\nu+19\nu^{2}+6\nu^{3}\right)v^{4}+\left(12\nu-\frac{111}{4}\nu^{2}-12\nu^{3}\right)\dot{r}^{2}v^{2}+\left(-\frac{45}{8}\nu+15\nu^{2}+\frac{15}{4}\nu^{3}\right)\dot{r}^{4}$\\
& $+\frac{M}{r}\bigg(\left(-15\nu-27\nu^{2}-10\nu^{3}\right)v^{2}+\left(\frac{329}{6}\nu+\frac{59}{2}\nu^{2}+18\nu^{3}\right)\dot{r}^{2}\bigg)+\frac{M^{2}}{r^{2}}\left(-4+\left(-\frac{5849}{840}-\frac{123}{32}\pi^2\right)\nu+25\nu^{2}+8\nu^{3}\right)\bigg]\Bigg\}$\\
\end{tabular}
\end{ruledtabular}
\end{table}

\begin{table}[h]
\caption{\label{acc_SO} Harmonic-coordinate conservative relative acceleration ($G=c=1$):  spin-orbit contributions.
Notation as in Table~\ref{acc_all}.
}
\begin{ruledtabular}
\begin{tabular}{ll}
$\mathbf{a}_{\mathrm{SO}}^{\mathrm{LO}}$ & $\frac{1}{r^3}\Big\{-6\,\mathbf{n}\,(\mathbf{n},\mathbf{S}+\mathbf{S}_*,\mathbf{v})+3\,\dot r\,\mathbf{n}\times(2\mathbf{S}+\mathbf{S}_*)+(4\mathbf{S}+3\mathbf{S}_*)\times\mathbf{v}\Big\}$\\
\hline
$\mathbf{a}_{\mathrm{SO}}^{\mathrm{NLO}}$ & $\frac{1}{r^3}\Bigg\{3\nu\left(5\dot r^{2}-4v^{2}\right)\mathbf{n}\,(\mathbf{n},\mathbf{S}+\mathbf{S}_*,\mathbf{v})+\dot r\,\mathbf{v}\Big[\left(6-\frac{9}{2}\nu\right)(\mathbf{n},\mathbf{S},\mathbf{v})+\left(\frac{9}{2}-6\nu\right)(\mathbf{n},\mathbf{S}_*,\mathbf{v})\Big]
+(\mathbf{n}\times\mathbf{S})\,\frac{3}{2}\nu\,\dot r\left(7v^{2}-5\dot r^{2}\right)$\\
&$+(\mathbf{n}\times\mathbf{S}_*)\Big(\left(-\frac{3}{2}+12\nu\right)\dot r v^{2}-15\nu\,\dot r^{3}\Big)+(\mathbf{S}\times\mathbf{v})\,\nu\left(7v^{2}-6\dot r^{2}\right)+(\mathbf{S}_*\times\mathbf{v})\Big(7\nu v^{2}-\left(\frac{3}{2}+9\nu\right)\dot r^{2}\Big)$\\
& $+\frac{M}{r}\bigg[\mathbf{n}\Big(\left(20+\frac{29}{2}\nu\right)(\mathbf{n},\mathbf{S},\mathbf{v})+\left(24+\frac{37}{2}\nu\right)(\mathbf{n},\mathbf{S}_*,\mathbf{v})\Big)-\dot r\,\mathbf{n}\times\Big(\left(16+\frac{27}{2}\nu\right)\mathbf{S}+\left(12+\frac{31}{2}\nu\right)\mathbf{S}_*\Big)$\\
&$-\left(12+\frac{19}{2}\nu\right)(\mathbf{S}+\mathbf{S}_*)\times\mathbf{v}\bigg]\Bigg\}$\\
\hline
$\mathbf{a}_{\mathrm{SO}}^{\mathrm{NNLO}}$ & $\frac{1}{r^3}\Bigg\{\mathbf{n}\,(\mathbf{n},\mathbf{S}+\mathbf{S}_*,\mathbf{v})\Big[\left(-9\nu+24\nu^{2}\right)v^{4}+\left(30\nu-75\nu^{2}\right)\dot{r}^{2}v^{2}+\left(-\frac{105}{4}\nu+\frac{315}{4}\nu^{2}\right)\dot{r}^{4}\Big]$\\
& $+\mathbf{v}\Big((\mathbf{n},\mathbf{S},\mathbf{v})\Big[\left(-\frac{3}{8}\nu+\frac{27}{2}\nu^{2}\right)\dot{r}v^{2}-\frac{45}{2}\nu^{2}\dot{r}^{3}\Big]
+(\mathbf{n},\mathbf{S}_*,\mathbf{v})\Big[\left(\frac{3}{8}+\frac{15}{4}\nu+\frac{141}{8}\nu^{2}\right)\dot{r}v^{2}+\left(-\frac{15}{2}\nu-\frac{105}{4}\nu^{2}\right)\dot{r}^{3}\Big]\Big)$\\
& $+(\mathbf{n}\times\mathbf{S})\Big(\left(\frac{51}{8}\nu-\frac{51}{2}\nu^{2}\right)\dot{r}v^{4}+\left(-15\nu+60\nu^{2}\right)\dot{r}^{3}v^{2}+\left(\frac{105}{8}\nu-\frac{105}{2}\nu^{2}\right)\dot{r}^{5}\Big)$\\
& $+(\mathbf{n}\times\mathbf{S}_*)\Big(\left(-\frac{3}{8}+\frac{57}{4}\nu-\frac{237}{8}\nu^{2}\right)\dot{r}v^{4}+\left(-\frac{75}{2}\nu+\frac{345}{4}\nu^{2}\right)\dot{r}^{3}v^{2}+\left(\frac{105}{4}\nu-\frac{525}{8}\nu^{2}\right)\dot{r}^{5}\Big)$\\
& $+(\mathbf{S}\times\mathbf{v})\Big(\left(5\nu-14\nu^{2}\right)v^{4}+\left(-\frac{117}{8}\nu+\frac{69}{2}\nu^{2}\right)\dot{r}^{2}v^{2}+\left(\frac{105}{8}\nu-\frac{135}{4}\nu^{2}\right)\dot{r}^{4}\Big)$\\
& $+(\mathbf{S}_*\times\mathbf{v})\Big(\left(\frac{11}{2}\nu-14\nu^{2}\right)v^{4}+\left(-\frac{3}{8}-\frac{69}{4}\nu+\frac{351}{8}\nu^{2}\right)\dot{r}^{2}v^{2}+\left(15\nu-\frac{315}{8}\nu^{2}\right)\dot{r}^{4}\Big)$\\
& $+\frac{M}{r}\bigg[\mathbf{n}\Big((\mathbf{n},\mathbf{S},\mathbf{v})\Big[\left(-\frac{303}{8}\nu-9\nu^{2}\right)v^{2}+\left(\frac{3393}{8}\nu+\frac{213}{4}\nu^{2}\right)\dot{r}^{2}\Big]+(\mathbf{n},\mathbf{S}_*,\mathbf{v})\Big[\left(-\frac{131}{8}\nu-19\nu^{2}\right)v^{2}+\left(\frac{3147}{8}\nu+\frac{255}{4}\nu^{2}\right)\dot{r}^{2}\Big]\Big)$\\
& $+\dot{r}\,\mathbf{v}\Big(\left(-198\nu-\frac{37}{2}\nu^{2}\right)(\mathbf{n},\mathbf{S},\mathbf{v})+\left(-\frac{381}{2}\nu-25\nu^{2}\right)(\mathbf{n},\mathbf{S}_*,\mathbf{v})\Big)+(\mathbf{n}\times\mathbf{S})\Big(\left(\frac{1189}{8}\nu+\frac{33}{2}\nu^{2}\right)\dot{r}v^{2}+\left(-\frac{2667}{8}\nu-\frac{141}{4}\nu^{2}\right)\dot{r}^{3}\Big)$\\
& $+(\mathbf{n}\times\mathbf{S}_*)\Big(\left(\frac{945}{8}\nu+23\nu^{2}\right)\dot{r}v^{2}+\left(-\frac{2193}{8}\nu-\frac{279}{4}\nu^{2}\right)\dot{r}^{3}\Big)+(\mathbf{S}\times\mathbf{v})\Big(\left(\frac{217}{8}\nu+7\nu^{2}\right)v^{2}+\left(-\frac{1491}{8}\nu-\frac{99}{4}\nu^{2}\right)\dot{r}^{2}\Big)$\\
& $+(\mathbf{S}_*\times\mathbf{v})\Big(\left(\frac{177}{8}\nu+7\nu^{2}\right)v^{2}+\left(-\frac{1325}{8}\nu-\frac{147}{4}\nu^{2}\right)\dot{r}^{2}\Big)\bigg]+\frac{M^{2}}{r^{2}}\bigg[\mathbf{n}\Big(\left(-42-77\nu+3\nu^{2}\right)(\mathbf{n},\mathbf{S},\mathbf{v})$\\
&$+\left(-\frac{111}{2}-\frac{441}{4}\nu+5\nu^{2}\right)(\mathbf{n},\mathbf{S}_*,\mathbf{v})\Big)+\dot{r}\,\mathbf{n}\times\Big(\left(32+\frac{175}{4}\nu-2\nu^{2}\right)\mathbf{S}+\left(\frac{57}{2}+\frac{85}{4}\nu-6\nu^{2}\right)\mathbf{S}_*\Big)$\\
& $+\Big(\left(24+36\nu\right)\mathbf{S}+\left(\frac{57}{2}+\frac{65}{2}\nu\right)\mathbf{S}_*\Big)\times\mathbf{v}\bigg]\Bigg\}$\\
\end{tabular}
\end{ruledtabular}
\end{table}

\begin{table}[h]
\caption{\label{acc_SS} Harmonic-coordinate conservative relative acceleration ($G=c=1$):  spin-spin  contributions.
Notation as in Table~\ref{acc_all}.
}
\begin{ruledtabular}
\begin{tabular}{ll}
$\mathbf{a}_{\mathrm{SS}}^{\mathrm{LO}}$ & $-\frac{3}{2Mr^4}\Big[(\mathbf S+\mathbf S_*)^2\,\mathbf n+2\,(\mathbf S+\mathbf S_*)\,\big(\mathbf n\cdot(\mathbf S+\mathbf S_*)\big)-5\,\mathbf n\,\big(\mathbf n\cdot(\mathbf S+\mathbf S_*)\big)^2\Big]$\\
\hline
$\mathbf{a}_{\mathrm{SS}}^{\mathrm{NLO}}$ & $\frac{1}{Mr^4}\Bigg\{\mathbf n\bigg[\Big(\frac{15}{2}(1+3\nu)\,v^2-\frac{105}{4}\nu\,\dot r^2\Big)\Big((\mathbf n\cdot\mathbf S)^2+2(\mathbf n\cdot\mathbf S)(\mathbf n\cdot\mathbf S_*)+(\mathbf n\cdot\mathbf S_*)^2\Big)$\\
& $\qquad+\frac{15}{2}\nu\,\dot r\,(\mathbf n\cdot\mathbf S)(\mathbf v\cdot\mathbf S)+\frac{15}{2}(\nu-3)\,\dot r\,(\mathbf n\cdot\mathbf S)(\mathbf v\cdot\mathbf S_*)$\\
& $\qquad+\frac{15}{2}\nu\,\dot r\,(\mathbf n\cdot\mathbf S_*)(\mathbf v\cdot\mathbf S)+\frac{15}{2}(\nu-3)\,\dot r\,(\mathbf n\cdot\mathbf S_*)(\mathbf v\cdot\mathbf S_*)+\frac{9}{2}(\mathbf v\cdot\mathbf S)(\mathbf v\cdot\mathbf S_*)+\frac{9}{2}(\mathbf v\cdot\mathbf S_*)^2$\\
& $\qquad+\frac{v^2}{1-4\nu}\Big((-\tfrac32+18\nu^2)\mathbf S^2+(-3+6\nu+36\nu^2)\,\mathbf S\cdot\mathbf S_*+(-3+6\nu+18\nu^2)\mathbf S_*^2\Big)$\\
& $\qquad+\frac{\dot r^2}{1-4\nu}\Big((\tfrac{45}{4}\nu-15\nu^2)\mathbf S^2-(\tfrac{15}{2}\nu+30\nu^2)\,\mathbf S\cdot\mathbf S_*+(\tfrac{15}{2}-\tfrac{75}{4}\nu-15\nu^2)\mathbf S_*^2\Big)\bigg]$\\
& $+\mathbf v\bigg[\dot r\Big((-30+15\nu)(\mathbf n\cdot\mathbf S)^2+(-30+30\nu)(\mathbf n\cdot\mathbf S)(\mathbf n\cdot\mathbf S_*)+15\nu(\mathbf n\cdot\mathbf S_*)^2\Big)$\\
& $\qquad+\Big(12-\frac{9}{2}\nu\Big)(\mathbf n\cdot\mathbf S)(\mathbf v\cdot\mathbf S)+\Big(\frac{21}{2}-\frac{9}{2}\nu\Big)(\mathbf n\cdot\mathbf S)(\mathbf v\cdot\mathbf S_*)$\\
& $\qquad+\Big(6-\frac{9}{2}\nu\Big)(\mathbf n\cdot\mathbf S_*)(\mathbf v\cdot\mathbf S)+\frac{9}{2}(1-\nu)(\mathbf n\cdot\mathbf S_*)(\mathbf v\cdot\mathbf S_*)$\\
& $\qquad+\frac{\dot r}{1-4\nu}\Big((6-30\nu+12\nu^2)\mathbf S^2+(6-24\nu+24\nu^2)\,\mathbf S\cdot\mathbf S_*+(-3+6\nu+12\nu^2)\mathbf S_*^2\Big)\bigg]$\\
& $+\frac{\mathbf S}{1-4\nu}\bigg[(\mathbf n\cdot\mathbf S)\Big((-3+6\nu+36\nu^2)v^2-(\tfrac{15}{2}\nu+30\nu^2)\dot r^2\Big)$\\
& $\qquad+(\mathbf n\cdot\mathbf S_*)\Big((-3+36\nu^2)v^2+(\tfrac{45}{2}\nu-30\nu^2)\dot r^2\Big)$\\
& $\qquad+\dot r\Big((\tfrac92\nu+6\nu^2)(\mathbf v\cdot\mathbf S)+(\tfrac92-\tfrac{51}{2}\nu+6\nu^2)(\mathbf v\cdot\mathbf S_*)\Big)\bigg]$\\
& $+\frac{\mathbf S_*}{1-4\nu}\bigg[(\mathbf n\cdot\mathbf S)\Big((-6+12\nu+36\nu^2)v^2+(15-\tfrac{75}{2}\nu-30\nu^2)\dot r^2\Big)$\\
& $\qquad+(\mathbf n\cdot\mathbf S_*)\Big((-3+6\nu+36\nu^2)v^2-(\tfrac{15}{2}\nu+30\nu^2)\dot r^2\Big)$\\
& $\qquad+\dot r\Big((-6+\tfrac{33}{2}\nu+6\nu^2)(\mathbf v\cdot\mathbf S)+(\tfrac92-\tfrac{27}{2}\nu+6\nu^2)(\mathbf v\cdot\mathbf S_*)\Big)\bigg]$\\
& $+\frac{M}{r}\,\frac{1}{1-4\nu}\bigg[\mathbf n\Big((-42+141\nu+96\nu^2)(\mathbf n\cdot\mathbf S)^2+(-99+354\nu+192\nu^2)(\mathbf n\cdot\mathbf S)(\mathbf n\cdot\mathbf S_*)$\\
& $\qquad+(-60+213\nu+96\nu^2)(\mathbf n\cdot\mathbf S_*)^2+(8-25\nu-20\nu^2)\mathbf S^2+(18-66\nu-40\nu^2)\,\mathbf S\cdot\mathbf S_*+(12-41\nu-20\nu^2)\mathbf S_*^2\Big)$\\
& $\qquad+\mathbf S\Big((14-48\nu-36\nu^2)(\mathbf n\cdot\mathbf S)+(18-62\nu-36\nu^2)(\mathbf n\cdot\mathbf S_*)\Big)$\\
& $\qquad+\mathbf S_*\Big((21-74\nu-36\nu^2)(\mathbf n\cdot\mathbf S)+(24-88\nu-36\nu^2)(\mathbf n\cdot\mathbf S_*)\Big)\bigg]\Bigg\}$\\
\end{tabular}
\end{ruledtabular}
\end{table}

\begin{table}[h]
\caption{\label{acc_SSS} Harmonic-coordinate conservative relative acceleration ($G=c=1$): cubic-in-spin contributions.
Notation as in Table~\ref{acc_all}.
}
\begin{ruledtabular}
\begin{tabular}{ll}
$\mathbf{a}_{\mathrm{SSS}}^{\mathrm{LO}}$ & $\frac{1}{M^2 r^5(1-4\nu)}\Bigg\{\mathbf n\bigg[(\mathbf n,\mathbf S,\mathbf v)\Big((35-140\nu)(\mathbf n\cdot\mathbf S)^2-280\nu(\mathbf n\cdot\mathbf S)(\mathbf n\cdot\mathbf S_*)+(105-140\nu)(\mathbf n\cdot\mathbf S_*)^2$\\
& $\qquad+(-5+20\nu)\mathbf S^2+40\nu\,\mathbf S\cdot\mathbf S_*+(-15+20\nu)\mathbf S_*^2\Big)$\\
& $\qquad+(\mathbf n,\mathbf S_*,\mathbf v)\Big((105-140\nu)(\mathbf n\cdot\mathbf S)^2-280\nu(\mathbf n\cdot\mathbf S)(\mathbf n\cdot\mathbf S_*)+(35-140\nu)(\mathbf n\cdot\mathbf S_*)^2$\\
& $\qquad+(-15+20\nu)\mathbf S^2+40\nu\,\mathbf S\cdot\mathbf S_*+(-5+20\nu)\mathbf S_*^2\Big)+30\,(\mathbf v,\mathbf S,\mathbf S_*)\big(\mathbf n\cdot(\mathbf S_*-\mathbf S)\big)\bigg]$\\
& $+\mathbf S\Big[(\mathbf n,\mathbf S,\mathbf v)\big((-10+40\nu)(\mathbf n\cdot\mathbf S)+40\nu(\mathbf n\cdot\mathbf S_*)\big)$\\
& $\qquad+(\mathbf n,\mathbf S_*,\mathbf v)\big((-30+40\nu)(\mathbf n\cdot\mathbf S)+40\nu(\mathbf n\cdot\mathbf S_*)\big)+6\,(\mathbf v,\mathbf S,\mathbf S_*)\Big]$\\
& $+\mathbf S_*\Big[(\mathbf n,\mathbf S,\mathbf v)\big(40\nu(\mathbf n\cdot\mathbf S)+(-30+40\nu)(\mathbf n\cdot\mathbf S_*)\big)$\\
& $\qquad+(\mathbf n,\mathbf S_*,\mathbf v)\big(40\nu(\mathbf n\cdot\mathbf S)+(-10+40\nu)(\mathbf n\cdot\mathbf S_*)\big)-6\,(\mathbf v,\mathbf S,\mathbf S_*)\Big]$\\
& $+(\mathbf n\times\mathbf S)\Big[\dot r\Big((-35+140\nu)(\mathbf n\cdot\mathbf S)^2+280\nu(\mathbf n\cdot\mathbf S)(\mathbf n\cdot\mathbf S_*)+(-105+140\nu)(\mathbf n\cdot\mathbf S_*)^2$\\
& $\qquad+(5-20\nu)\mathbf S^2-40\nu\,\mathbf S\cdot\mathbf S_*+(15-20\nu)\mathbf S_*^2\Big)$\\
& $\qquad+(10-40\nu)(\mathbf n\cdot\mathbf S)(\mathbf v\cdot\mathbf S)-40\nu(\mathbf n\cdot\mathbf S)(\mathbf v\cdot\mathbf S_*)$\\
& $\qquad-40\nu(\mathbf n\cdot\mathbf S_*)(\mathbf v\cdot\mathbf S)+(30-40\nu)(\mathbf n\cdot\mathbf S_*)(\mathbf v\cdot\mathbf S_*)\Big]$\\
& $+(\mathbf n\times\mathbf S_*)\Big[\dot r\Big((-\tfrac{105}{2}-70\nu)(\mathbf n\cdot\mathbf S)^2+(105-140\nu)(\mathbf n\cdot\mathbf S)(\mathbf n\cdot\mathbf S_*)+(\tfrac{35}{2}-70\nu)(\mathbf n\cdot\mathbf S_*)^2$\\
& $\qquad+(\tfrac{15}{2}+10\nu)\mathbf S^2+(-15+20\nu)\,\mathbf S\cdot\mathbf S_*+(-\tfrac52+10\nu)\mathbf S_*^2\Big)$\\
& $\qquad+(15+20\nu)(\mathbf n\cdot\mathbf S)(\mathbf v\cdot\mathbf S)+(-15+20\nu)(\mathbf n\cdot\mathbf S)(\mathbf v\cdot\mathbf S_*)$\\
& $\qquad+(-15+20\nu)(\mathbf n\cdot\mathbf S_*)(\mathbf v\cdot\mathbf S)+(-5+20\nu)(\mathbf n\cdot\mathbf S_*)(\mathbf v\cdot\mathbf S_*)\Big]$\\
& $+(\mathbf S\times\mathbf v)\Big[(-10+40\nu)(\mathbf n\cdot\mathbf S)^2+80\nu(\mathbf n\cdot\mathbf S)(\mathbf n\cdot\mathbf S_*)+(-30+40\nu)(\mathbf n\cdot\mathbf S_*)^2$\\
& $\qquad+(2-8\nu)\mathbf S^2-16\nu\,\mathbf S\cdot\mathbf S_*+(6-8\nu)\mathbf S_*^2\Big]$\\
& $+(\mathbf S_*\times\mathbf v)\Big[(-\tfrac{45}{2}+10\nu)(\mathbf n\cdot\mathbf S)^2+(15+20\nu)(\mathbf n\cdot\mathbf S)(\mathbf n\cdot\mathbf S_*)+(-\tfrac52+10\nu)(\mathbf n\cdot\mathbf S_*)^2$\\
& $\qquad+(\tfrac92-2\nu)\mathbf S^2-(3+4\nu)\,\mathbf S\cdot\mathbf S_*+(\tfrac12-2\nu)\mathbf S_*^2\Big]$\\
& $+(\mathbf S\times\mathbf S_*)\Big[\dot r\big((15+60\nu)(\mathbf n\cdot\mathbf S)+(-45+60\nu)(\mathbf n\cdot\mathbf S_*)\big)-(3+12\nu)(\mathbf v\cdot\mathbf S)+(9-12\nu)(\mathbf v\cdot\mathbf S_*)\Big]\Bigg\}$\\
\end{tabular}
\end{ruledtabular}
\end{table}

\begin{table}[h]
\caption{\label{acc_rr} Harmonic-coordinate relative acceleration ($G=c=1$): radiation-reaction contributions.
Notation as in Table~\ref{acc_all}.
The term ${\mathbf a}_{\rm rr,SO}^{\rm LO}$ is Eq.~(B4b) of Ref.~\cite{Will:2005sn}, valid for the covariant spin supplementary condition; ${\mathbf a}_{\rm rr,S_1S_2}^{\rm LO}$ is from Ref.~\cite{Wang:2007ntb}. The self-interaction term ${\mathbf a}_{\rm rr,S_1^2,S_2^2}^{\rm LO}$ is written for aligned spins ($S$, $S_*$ denote $z$ components) and black holes ($C_{E,1}=C_{E,2}=1$), with $\alpha_{1,2}$, $\beta_{1,2}$ fixed by Eqs.~\eqref{alpha_beta_fix}; the full ${\mathbf a}_{\rm rr,SS}^{\rm LO}$ is given in Eq.~\eqref{a_rr_SS_LO}. The parametrized ${\mathbf a}_{\rm rr,SO}^{\rm NLO}$, ${\mathbf a}_{\rm rr,SS}^{\rm NLO}$ and ${\mathbf a}_{\rm rr,SSS}^{\rm LO}$ are given in Eqs.~\eqref{a_rr_SO_NLO}, \eqref{a_rr_SS_NLO} and \eqref{a_rr_SSS_LO}}.
\begin{ruledtabular}
\begin{tabular}{ll}
${\mathbf a}_{\rm rr}^{\rm LO}$ & $-\frac{M}{r^2}\left(A_{2.5}\,\mathbf n+B_{2.5}\,\mathbf v\right)$\\
$A_{2.5}$ & $\frac{8M\nu}{5r}\,\dot r\left(-\frac{17M}{3r}-3v^2\right)$\\
$B_{2.5}$ & $\frac{8M\nu}{5r}\left(\frac{3M}{r}+v^2\right)$\\
\hline
${\mathbf a}_{\rm rr}^{\rm NLO}$ & $-\frac{M}{r^2}\left(A_{3.5}\,\mathbf n+B_{3.5}\,\mathbf v\right)$\\
$A_{3.5}$ & $\frac{M\nu}{r}\,\dot r\bigg[\frac{M^2}{r^2}\left(\frac{3956}{35}+\frac{184}{5}\nu\right)+\frac{M v^2}{r}\left(\frac{692}{35}-\frac{724}{15}\nu\right)+v^4\left(\frac{366}{35}+12\nu\right)$\\
& $\qquad+\frac{M\dot r^2}{r}\left(\frac{294}{5}+\frac{376}{5}\nu\right)-v^2\dot r^2\left(114+12\nu\right)+112\,\dot r^4\bigg]$\\
$B_{3.5}$ & $\frac{M\nu}{r}\bigg[\frac{M^2}{r^2}\left(-\frac{1060}{21}-\frac{104}{5}\nu\right)+\frac{M v^2}{r}\left(\frac{164}{21}+\frac{148}{5}\nu\right)+v^4\left(-\frac{626}{35}-\frac{12}{5}\nu\right)$\\
& $\qquad+\frac{M\dot r^2}{r}\left(-\frac{82}{3}-\frac{848}{15}\nu\right)+v^2\dot r^2\left(\frac{678}{5}+\frac{12}{5}\nu\right)-120\,\dot r^4\bigg]$\\
\hline
${\mathbf a}_{\rm rr,SO}^{\rm LO}$ & $-\frac{\nu M}{5r^4}\Bigg\{\frac{\dot r\,\mathbf n}{r}\bigg[\left(120v^2+280\dot r^2+453\frac{M}{r}\right)\tilde{\mathbf L}_N\cdot\mathbf S+\left(120v^2+280\dot r^2+458\frac{M}{r}\right)\tilde{\mathbf L}_N\cdot\mathbf S_*\bigg]$\\
& $\qquad+\frac{\mathbf v}{r}\bigg[\left(87v^2-675\dot r^2-\frac{901}{3}\frac{M}{r}\right)\tilde{\mathbf L}_N\cdot\mathbf S+4\left(18v^2-150\dot r^2-66\frac{M}{r}\right)\tilde{\mathbf L}_N\cdot\mathbf S_*\bigg]$\\
& $\qquad-\frac{2}{3}\,\dot r\,\mathbf v\times\mathbf S\left(48v^2+15\dot r^2+364\frac{M}{r}\right)+\frac{1}{3}\,\dot r\,\mathbf v\times\mathbf S_*\left(291v^2-705\dot r^2-772\frac{M}{r}\right)$\\
& $\qquad+\frac{1}{2}\,\mathbf n\times\mathbf S\left(31v^4-260v^2\dot r^2+245\dot r^4-\frac{689}{3}v^2\frac{M}{r}+537\dot r^2\frac{M}{r}+\frac{4}{3}\frac{M^2}{r^2}\right)$\\
& $\qquad+\frac{1}{2}\,\mathbf n\times\mathbf S_*\left(115v^4-1130v^2\dot r^2+1295\dot r^4-\frac{869}{3}v^2\frac{M}{r}+849\dot r^2\frac{M}{r}+\frac{44}{3}\frac{M^2}{r^2}\right)\Bigg\}$\\
\hline
${\mathbf a}_{\rm rr,S_1S_2}^{\rm LO}$ & $\frac{1}{r^5}\bigg\{\mathbf n\Big[\Big(287\dot r^2-99v^2+\frac{541}{5}\frac{M}{r}\Big)\dot r\,(\mathbf S_1\cdot\mathbf S_2)-\Big(2646\dot r^2-714v^2+\frac{1961}{5}\frac{M}{r}\Big)\dot r\,(\mathbf n\cdot\mathbf S_1)(\mathbf n\cdot\mathbf S_2)$\\
& $\qquad+\Big(1029\dot r^2-123v^2+\frac{629}{10}\frac{M}{r}\Big)\Big((\mathbf n\cdot\mathbf S_1)(\mathbf v\cdot\mathbf S_2)+(\mathbf n\cdot\mathbf S_2)(\mathbf v\cdot\mathbf S_1)\Big)-336\,\dot r\,(\mathbf v\cdot\mathbf S_1)(\mathbf v\cdot\mathbf S_2)\Big]$\\
& $\qquad+\mathbf v\Big[\Big(\frac{171}{5}v^2-195\dot r^2-67\frac{M}{r}\Big)(\mathbf S_1\cdot\mathbf S_2)-\Big(174v^2-1386\dot r^2-\frac{1038}{5}\frac{M}{r}\Big)(\mathbf n\cdot\mathbf S_1)(\mathbf n\cdot\mathbf S_2)$\\
& $\qquad-438\,\dot r\Big((\mathbf n\cdot\mathbf S_1)(\mathbf v\cdot\mathbf S_2)+(\mathbf n\cdot\mathbf S_2)(\mathbf v\cdot\mathbf S_1)\Big)+96\,(\mathbf v\cdot\mathbf S_1)(\mathbf v\cdot\mathbf S_2)\Big]$\\
& $\qquad+\Big(\frac{27}{10}v^2-\frac{75}{2}\dot r^2-\frac{509}{30}\frac{M}{r}\Big)\Big[(\mathbf v\cdot\mathbf S_2)\,\mathbf S_1+(\mathbf v\cdot\mathbf S_1)\,\mathbf S_2\Big]$\\
& $\qquad+\Big(\frac{15}{2}v^2+\frac{77}{2}\dot r^2+\frac{199}{10}\frac{M}{r}\Big)\dot r\Big[(\mathbf n\cdot\mathbf S_2)\,\mathbf S_1+(\mathbf n\cdot\mathbf S_1)\,\mathbf S_2\Big]\bigg\}$\\
${\mathbf a}_{\rm rr,S_1^2,S_2^2}^{\rm LO}$ & $\frac{\nu \big[ (1-2\nu)\big(S^2+S_*^2\big)-4\nu\,S S_* \big] }{(1-4\nu)r^5}\Big[\mathbf n\,\dot r\Big(\alpha_1v^2+\alpha_2\dot r^2+\alpha_3\frac{M}{r}\Big)+\mathbf v\Big(\beta_1v^2+\beta_2\dot r^2+\beta_3\frac{M}{r}\Big)\Big]$\\
\end{tabular}
\end{ruledtabular}
\end{table}

\section{Conserved energy and angular momentum}
\label{app:cons}
Tables~\ref{E_cons} and \ref{J_cons} list the conserved energy and orbital angular momentum in (modified) harmonic coordinates, for aligned constant-magnitude spins and $G=M=1$. They enter Eqs.~\eqref{balance_laws} through $E_{\rm sys}$ and $J_{\rm sys}$ [Eqs.~\eqref{EJ_sys_def}], and are used to derive the relations of Appendix~\ref{orb_elem}.

\begin{table*}[h]
\caption{\label{E_cons} The various contributions to the conserved energy (harmonic gauge, modified harmonic at 3PN, $G=M=1$). Spin-orbit terms are for aligned constant-magnitude spins,
$v^2=\dot r^2+(r\dot \phi)^2$; they follow from Eqs.~(3.9b)--(3.9d) of Ref.~\cite{Bohe:2012mr} with $\delta m\,\Sigma=S_*-S$.}
\begin{ruledtabular}
\begin{tabular}{ll}
$E_{\rm N}$ & $\mu \left(\frac{1}{2}v^2-\frac{1}{r}\right)$\\
$E_{\rm 1PN}$ & $\mu \Bigg[ \frac{3}{8}\left(1-3\nu\right)v^4+\frac{1}{2}\left(3+\nu\right)\frac{v^2}{r}  + \frac{1}{2}\nu \frac{1}{r}\dot{r}^2+\frac{1}{2}\left(\frac{1}{r}\right)^2 \Bigg]$\\
$E_{\rm 2PN}$&$\mu \Bigg[\frac{5}{16}(1-7\nu+13\nu^2)v^6+\frac{1}{8}(21-23\nu-27\nu^2)\frac{v^4}{r}+\frac{1}{4}\nu(1-15\nu)\frac{v^2\dot r^2}{r}-\frac{3}{8}\nu(1-3\nu)\frac{\dot r^4}{r}$\\
&$+\frac{1}{8}(14-55\nu+4\nu^2)\frac{v^2}{r^2}+\frac{1}{8}(4+69\nu+12\nu^2)\frac{\dot r^2}{r^2}-\frac{1}{4}(2+15\nu)\frac{1}{r^3}\Bigg]$\\
$E_{\rm 3PN}$ &$\mu \Bigg[\left(\frac{35}{128}-\frac{413}{128}\nu+\frac{833}{64}\nu^2-\frac{2261}{128}\nu^3\right)v^8+\left(\frac{55}{16}-\frac{215}{16}\nu+\frac{29}{4}\nu^2+\frac{325}{16}\nu^3\right)\frac{v^6}{r}$\\
&$+\left(\frac{5}{16}\nu-\frac{25}{16}\nu^2+\frac{25}{16}\nu^3\right)\frac{\dot r^6}{r}+\left(-\frac{21}{16}\nu-\frac{75}{16}\nu^2+\frac{375}{16}\nu^3\right)\frac{v^4\dot r^2}{r}$\\
&$+\left(-\frac{9}{16}\nu+\frac{21}{4}\nu^2-\frac{165}{16}\nu^3\right)\frac{v^2\dot r^4}{r}+\left(\frac{135}{16}-\frac{97}{8}\nu+\frac{203}{8}\nu^2-\frac{27}{4}\nu^3\right)\frac{v^4}{r^2}$\\
&$+\left(\frac{3}{4}+\frac{31}{2}\nu-\frac{815}{16}\nu^2-\frac{81}{4}\nu^3\right)\frac{v^2\dot r^2}{r^2}+\left(-\frac{731}{48}\nu+\frac{41}{4}\nu^2+6\nu^3\right)\frac{\dot r^4}{r^2}$\\
&$+\left(\frac{5}{4}+\left(-\frac{6747}{280}+\frac{41}{64}\pi^2\right)\nu-\frac{21}{4}\nu^2+\frac{1}{2}\nu^3\right)\frac{v^2}{r^3}$\\
&$+\left(\frac{3}{2}+\left(\frac{2321}{280}-\frac{123}{64}\pi^2\right)\nu+\frac{51}{4}\nu^2+\frac{7}{2}\nu^3\right)\frac{\dot r^2}{r^3}+\left(\frac{3}{8}+\frac{18469}{840}\nu\right)\frac{1}{r^4}\Bigg]$\\
$E_{\rm SO}^{\rm LO}$ &$\frac{L_{\rm N}}{r^3}S_*$\\
$E_{\rm SO}^{\rm NLO}$ &$\mu\,\frac{r\dot \phi}{r^2}\Bigg\{S\Big[(\nu-2)v^2-\frac{3}{2}\nu\dot r^2+\frac{\nu}{2r}\Big]+S_*\Big[\frac{1}{2}(1-5\nu)v^2+\frac{3\nu}{2r}\Big]\Bigg\}$\\
$E_{\rm SO}^{\rm NNLO}$ & $-\mu\, r\dot \phi\Bigg\{\frac{1}{r^2}\Big[S\Big(\big(3-\frac{21}{2}\nu+\frac{11}{2}\nu^2\big)v^4+\big(\frac{15}{4}\nu-\frac{45}{4}\nu^2\big)\dot r^2v^2+\big(-\frac{15}{8}\nu+\frac{15}{4}\nu^2\big)\dot r^4\Big)$\\
&$+S_*\Big(\big(-\frac{3}{8}+\frac{53}{8}\nu-\frac{99}{8}\nu^2\big)v^4-\big(3\nu+\frac{3}{2}\nu^2\big)\dot r^2v^2+\frac{15}{8}\nu^2\dot r^4\Big)\Big]$\\
&$+\frac{1}{r^3}\Big[S\Big(\big(\frac{195}{8}\nu+\frac{7}{2}\nu^2\big)\dot r^2+\big(8-\frac{141}{8}\nu-\frac{1}{4}\nu^2\big)v^2\Big)+S_*\Big(\big(\frac{179}{8}\nu+\frac{3}{2}\nu^2\big)\dot r^2+\big(-2-\frac{145}{8}\nu+\frac{41}{4}\nu^2\big)v^2\Big)\Big]$\\
&$-\frac{1}{r^4}\Big[\big(\frac{45}{4}\nu+\frac{1}{2}\nu^2\big)S+\big(\frac{1}{2}+\frac{17}{2}\nu+\frac{3}{2}\nu^2\big)S_*\Big]\Bigg\}$\\
$E_{\rm SS}^{\rm LO}$ & $-\frac{(S+S_*)^2\nu}{2r^3}$\\
$E_{\rm SS}^{\rm NLO}$ & $\frac{1}{1-4\nu}\Bigg\{S^2\Big[\frac{1}{r^4}\Big(\frac{\nu}{2}-2\nu^2\Big)+\frac{\dot r^2}{r^3}\Big(\frac{3\nu}{4}-\nu^2-4\nu^3\Big)+\frac{\dot \phi^2}{r}\Big(\frac{3\nu}{4}-\frac{13\nu^2}{4}-\nu^3\Big)\Big]$\\
& $+S S_*\Big[\frac{1}{r^4}\Big(2\nu-8\nu^2\Big)+\frac{\dot r^2}{r^3}\Big(-\frac{\nu}{2}+2\nu^2-8\nu^3\Big)+\frac{\dot\phi^2}{r}\Big(-\frac{\nu}{2}+\frac{7\nu^2}{2}-2\nu^3\Big)\Big]$\\
&$+S_*^2\Big[\frac{1}{r^4}\Big(2\nu-8\nu^2\Big)+\frac{\dot r^2}{r^3}\Big(-\frac{\nu}{4}+3\nu^2-4\nu^3\Big)+\frac{\dot \phi^2}{r}\Big(-\frac{7\nu}{4}+\frac{27\nu^2}{4}-\nu^3\Big)\Big]\Bigg\}$\\
$E_{\rm SSS}^{\rm LO}$ & $\frac{3S_*(S+S_*)^2\nu\dot \phi}{2r^3}$
\end{tabular}
\end{ruledtabular}
\end{table*}

\begin{table*}[h]
\caption{\label{J_cons} The various contributions to the conserved angular momentum ($z$ components for aligned spins, same conventions as in Table~\ref{E_cons}; spin-orbit terms from Ref.~\cite{Bohe:2012mr}, Appendix~D).}
\begin{ruledtabular}
\begin{tabular}{ll}
$L_{\rm N}$ & $ \mu\, [{\mathbf x}\times {\mathbf v}]_z$\\
$L_{\rm 1PN}$ & $ L_{\rm N} \left[ \frac{1}{2}\left(1-3\nu\right)v^2+\left(3+\nu\right)\frac{1}{r} \right]$\\
$L_{\rm 2PN}$&$L_{\rm N}\Big[\frac{3}{8}(1-7\nu+13\nu^2)v^4+\frac{1}{2}(7-10\nu-9\nu^2)\frac{v^2}{r}-\frac{1}{2}\nu(2+5\nu)\frac{\dot r^2}{r}+\frac{1}{4}(14-41\nu+4\nu^2)\frac{1}{r^2}\Big]$\\
$L_{\rm 3PN}$ &$L_{\rm N}\Bigg[\left(\frac{5}{16}-\frac{59}{16}\nu+\frac{119}{8}\nu^2-\frac{323}{16}\nu^3\right)v^6+\left(\frac{33}{8}-\frac{71}{4}\nu+\frac{53}{4}\nu^2+\frac{195}{8}\nu^3\right)\frac{v^4}{r}$\\
&$+\left(-3\nu+\frac{7}{4}\nu^2+\frac{75}{4}\nu^3\right)\frac{v^2\dot r^2}{r}+\left(\frac{3}{4}\nu-\frac{3}{4}\nu^2-\frac{33}{8}\nu^3\right)\frac{\dot r^4}{r}$\\
&$+\left(\frac{45}{4}-\frac{161}{6}\nu+\frac{105}{4}\nu^2-9\nu^3\right)\frac{v^2}{r^2}+\left(\frac{1}{2}-\frac{287}{24}\nu-\frac{317}{8}\nu^2-\frac{27}{2}\nu^3\right)\frac{\dot r^2}{r^2}$\\
&$+\left(\frac{5}{2}+\left(-\frac{5199}{280}+\frac{41}{32}\pi^2\right)\nu-7\nu^2+\nu^3\right)\frac{1}{r^3}\Bigg]$\\
$L_{\rm SO}^{\rm LO}$ &$\mu\left[-\frac{1}{r}\left(2S+S_*\right)+\frac{1}{2} S_* v^2\right] $\\
$L_{\rm SO}^{\rm NLO}$ &$\mu\Bigg\{\Big[\frac{\nu}{8}S+\big(\frac{3}{8}-\frac{5}{4}\nu\big)S_*\Big]v^4+\frac{1}{r}\Big[\big((2-\nu)S+\frac{7}{2}\nu S_*\big)\dot r^2+\big((-3+\frac{3}{2}\nu)S+(\frac{3}{2}-\nu)S_*\big)v^2\Big]+\frac{1}{r^2}\Big[\frac{\nu}{2}S+\big(\frac{1}{2}+\frac{3}{2}\nu\big)S_*\Big]\Bigg\}$\\
$L_{\rm SO}^{\rm NNLO}$ & $\mu\Bigg\{\Big[\frac{3\nu-10\nu^2}{16}S+\big(\frac{5}{16}-\frac{19}{8}\nu+\frac{75}{16}\nu^2\big)S_*\Big]v^6+\frac{1}{r}\Big[\Big(\big(\frac{3}{2}\nu-\frac{21}{4}\nu^2\big)S+\big(-\frac{33}{8}\nu+\frac{9}{8}\nu^2\big)S_*\Big)\dot r^4$\\
&$+\Big(\big(3-12\nu+\frac{47}{4}\nu^2\big)S+\big(\frac{39}{4}\nu-17\nu^2\big)S_*\Big)\dot r^2v^2+\Big(\big(-\frac{15}{4}+\frac{113}{8}\nu-\frac{13}{2}\nu^2\big)S+\big(\frac{21}{8}-\frac{33}{4}\nu+\frac{47}{8}\nu^2\big)S_*\Big)v^4\Big]$\\
&$+\frac{1}{r^2}\Big[\Big(\big(8-15\nu+\nu^2\big)S+\big(\frac{1}{2}-\frac{43}{8}\nu+\frac{33}{2}\nu^2\big)S_*\Big)\dot r^2+\Big(\big(-12+\frac{55}{2}\nu+\frac{5}{4}\nu^2\big)S+\big(\frac{7}{4}+\frac{153}{8}\nu-\frac{31}{4}\nu^2\big)S_*\Big)v^2\Big]$\\
&$+\frac{1}{r^3}\Big[\big(-1+\frac{5}{4}\nu+\frac{1}{2}\nu^2\big)S+\big(-\frac{1}{2}+2\nu+\frac{3}{2}\nu^2\big)S_*\Big]\Bigg\}$\\
$L_{\rm SS}^{\rm LO}$ &  $0$\\
$L_{\rm SS}^{\rm NLO}$ & $\frac{L_{\rm N}}{r^3(1-4\nu)}\Bigg[S^2\Big(\frac{3}{2}-\frac{13\nu}{2}-2\nu^2\Big)+SS_*\Big(1-\nu-4\nu^2\Big)+S_*^2\Big(-\frac{1}{2}+\frac{3\nu}{2}-2\nu^2\Big)\Bigg]$\\
$L_{\rm SSS}^{\rm LO}$ & $\frac{(S_*-2S)(S_*+S)^2\nu}{2r^3}$
\end{tabular}
\end{ruledtabular}
\end{table*}
The total angular momentum is   given by
\beq
{\mathbf J}={\mathbf L}+{\mathbf S}\,,\qquad {\mathbf S}={\mathbf S}_1+{\mathbf S}_2\,.
\eeq
For aligned constant spins both ${\mathbf J}$ and ${\mathbf L}$ are along $\hat{\bm z}$, are conserved by the conservative dynamics and change only because of radiation reaction, with $\Delta J=\Delta L$, as used in Eqs.~\eqref{deltaL_SO_b_full}--\eqref{deltaL_SSS_b_full}.

\section{Orbital elements}\label{orb_elem}
We list here the relations between the radial semi-major axis and eccentricity $(a_r,e_r)$ and the binding energy $\bar E$ and orbital angular momentum $L$, Eqs.~\eqref{ar_of_EL}--\eqref{L_of_ae}, together with the orbital parameters of the quasi-Keplerian representation~\eqref{QK} (Tables~\ref{n_K} and \ref{orb_par}). 

\begin{equation} 
\label{ar_of_EL}
\begin{split}
a_r&=\frac{1}{2\bar{E}}
+\eta^2\left(\frac{7}{4}-\frac{1}{4}\nu\right)
-\frac{\epsilon\,\eta^3}{L}\left(2S+S_*\right)
+\frac{\eta^4}{L^2}\left[4-7\nu+L^2\bar{E}\left(\frac{1}{8}+\frac{1}{8}\nu^2\right)\right]
+\frac{\epsilon^2\eta^4}{2L^2}\left(S+S_*\right)^2\\
&+\frac{\epsilon\,\eta^5}{L^3}\Big\{S\left[-16+5\nu+L^2\bar{E}\left(-2+2\nu\right)\right]+S_*\left[-8+4\nu+L^2\bar{E}\left(-1+\nu\right)\right]\Big\}\\
&+\frac{\eta^6}{L^4}\Big\{32+\left(-\frac{22003}{210}+\frac{41}{16}\pi^2\right)\nu+9\nu^2+L^2\bar{E}\left[8+\left(-\frac{13463}{210}+\frac{41}{32}\pi^2\right)\nu+14\nu^2\right]\\
&\qquad+L^4\bar{E}^2\left(-\frac{1}{16}+\frac{1}{16}\nu-\frac{1}{16}\nu^3\right)\Big\}\\
&+\frac{\epsilon^2\eta^6}{L^4(1-4\nu)}\Big\{S^2\Big[21-\frac{175}{2}\nu+6\nu^2+L^2\bar{E}\left(2-10\nu+4\nu^2\right)\Big]
+SS_*\Big[28-111\nu+12\nu^2+L^2\bar{E}\left(2-8\nu+8\nu^2\right)\Big]\\
&\qquad+S_*^2\Big[8-\frac{71}{2}\nu+6\nu^2+L^2\bar{E}\left(-2\nu+4\nu^2\right)\Big]\Big\}\\
&-\frac{\epsilon\,\eta^7}{L^5}\Big\{S\left[192-215\nu+8\nu^2+L^2\bar{E}\left(64-155\nu+15\nu^2\right)+L^4\bar{E}^2\left(-\nu+2\nu^2\right)\right]\\
&\qquad+S_*\left[96-154\nu+7\nu^2+L^2\bar{E}\left(24-102\nu+12\nu^2\right)+L^4\bar{E}^2\left(-\frac{1}{2}\nu+\nu^2\right)\right]\Big\}\\
&-\frac{2\epsilon^3\eta^7}{L^5}\left(S+S_*\right)^2\left[6S+3S_*+L^2\bar{E}\,S\right]\,,
\end{split}
\end{equation}

\begin{equation}
\label{er_of_EL}
\begin{split}
e_r&=\sqrt{1+2L^2\bar{E}}
+\frac{\bar{E}\,\eta^2}{\sqrt{1+2L^2\bar{E}}}\left[-6+\nu+L^2\bar{E}\left(-\frac{15}{2}+\frac{5}{2}\nu\right)\right]\\
&+\frac{\epsilon\,\bar{E}\,\eta^3}{L\sqrt{1+2L^2\bar{E}}}\left[S\left(8+8L^2\bar{E}\right)+S_*\left(4+2L^2\bar{E}\right)\right]\\
&+\frac{\bar{E}\,\eta^4}{L^2\left(1+2L^2\bar{E}\right)^{3/2}}\bigg[-16+28\nu+L^2\bar{E}\left(-35+99\nu\right)+L^4\bar{E}^2\left(25+74\nu+\frac{1}{2}\nu^2\right)\\
&\qquad+L^6\bar{E}^3\left(\frac{415}{8}-\frac{105}{4}\nu+\frac{7}{8}\nu^2\right)\bigg]
-\frac{2\epsilon^2\bar{E}\,\eta^4}{L^2\sqrt{1+2L^2\bar{E}}}\left(S+S_*\right)^2\left(1+L^2\bar{E}\right)\\
&+\frac{\epsilon\,\bar{E}\,\eta^5}{L^3\left(1+2L^2\bar{E}\right)^{3/2}}\Big\{S\left[64-20\nu+L^2\bar{E}\left(180-70\nu\right)+L^4\bar{E}^2\left(36-57\nu\right)+L^6\bar{E}^3\left(-100+10\nu\right)\right]\\
&\qquad+S_*\left[32-16\nu+L^2\bar{E}\left(90-56\nu\right)+L^4\bar{E}^2\left(21-48\nu\right)+L^6\bar{E}^3\left(-35+3\nu\right)\right]\Big\}\\
&-\frac{\bar{E}\,\eta^6}{L^4\left(1+2L^2\bar{E}\right)^{5/2}}\Big\{128+\left(-\frac{44006}{105}+\frac{41}{4}\pi^2\right)\nu+36\nu^2
+L^2\bar{E}\left[632+\left(-\frac{82723}{35}+\frac{123}{2}\pi^2\right)\nu+226\nu^2\right]\\
&\qquad+L^4\bar{E}^2\left[936+\left(-\frac{93658}{21}+\frac{1025}{8}\pi^2\right)\nu+489\nu^2\right]
+L^6\bar{E}^3\left[\frac{773}{2}+\left(-\frac{14849}{5}+\frac{205}{2}\pi^2\right)\nu+\frac{3191}{8}\nu^2\right]\\
&\qquad+L^8\bar{E}^4\left[\frac{949}{4}+\left(-\frac{345697}{840}+\frac{41}{2}\pi^2\right)\nu+\frac{349}{4}\nu^2+\frac{1}{8}\nu^3\right]
+L^{10}\bar{E}^5\left(\frac{5679}{16}-\frac{3735}{16}\nu+\frac{405}{16}\nu^2+\frac{3}{16}\nu^3\right)\Big\}\\
&-\frac{\epsilon^2\bar{E}\,\eta^6}{L^4(1-4\nu)\left(1+2L^2\bar{E}\right)^{3/2}}\Big\{
S^2\Big[84-350\nu+24\nu^2+L^2\bar{E}\left(257-1083\nu+92\nu^2\right)+L^4\bar{E}^2\left(119-535\nu+92\nu^2\right)\\
&\qquad+L^6\bar{E}^3\left(-77+299\nu+4\nu^2\right)\Big]
+2SS_*\Big[56-222\nu+24\nu^2+L^2\bar{E}\left(171-675\nu+92\nu^2\right)+L^4\bar{E}^2\left(79-303\nu+92\nu^2\right)\\
&\qquad+L^6\bar{E}^3\left(-45+187\nu+4\nu^2\right)\Big]
+S_*^2\Big[32-142\nu+24\nu^2+L^2\bar{E}\left(91-419\nu+92\nu^2\right)+L^4\bar{E}^2\left(22-147\nu+92\nu^2\right)\\
&\qquad+L^6\bar{E}^3\left(-37+139\nu+4\nu^2\right)\Big]\Big\}\\
&+\frac{\epsilon\,\bar{E}\,\eta^7}{L^5\left(1+2L^2\bar{E}\right)^{5/2}}\bigg\{S\bigg[768-860\nu+32\nu^2+L^2\bar{E}\left(3936-4932\nu+216\nu^2\right)
+L^4\bar{E}^2\left(6196-9529\nu+524\nu^2\right)\\
&\qquad+L^6\bar{E}^3\left(2584-\frac{13147}{2}\nu+\frac{1049}{2}\nu^2\right)
+L^8\bar{E}^4\left(199-\frac{1635}{2}\nu+\frac{343}{2}\nu^2\right)+L^{10}\bar{E}^5\left(987-235\nu+2\nu^2\right)\bigg]\\
&\qquad+S_*\bigg[384-616\nu+28\nu^2+L^2\bar{E}\left(1936-3548\nu+186\nu^2\right)
+L^4\bar{E}^2\left(2938-6935\nu+442\nu^2\right)\\
&\qquad+L^6\bar{E}^3\left(1032-\frac{9909}{2}\nu+\frac{857}{2}\nu^2\right)
+L^8\bar{E}^4\left(-58-\frac{1441}{2}\nu+\frac{261}{2}\nu^2\right)+L^{10}\bar{E}^5\left(\frac{1559}{4}-\frac{175}{2}\nu+\frac{3}{4}\nu^2\right)\bigg]\bigg\}\\
&+\frac{4\epsilon^3\bar{E}\,\eta^7}{L^5\left(1+2L^2\bar{E}\right)^{3/2}}\left(S+S_*\right)^2\Big[6\left(2S+S_*\right)+L^2\bar{E}\left(40S+19S_*\right)+L^4\bar{E}^2\left(28S+11S_*\right)-L^6\bar{E}^3\left(4S+3S_*\right)\Big]\,,
\end{split}
\end{equation}
with $\bar E=(E-M)/\mu$ being the binding energy and $L$ the dimensionless orbital angular momentum (rescaled by $M\mu$), i.e., the harmonic-coordinate $L$ of Table~\ref{J_cons}.

The final expressions for the conserved binding energy and angular momentum read

\begin{equation}
\label{Ebar_of_ae}
\begin{split}
\bar E&=\frac{1}{2a_r}
+\frac{\eta^2}{a_r^2}\left(\frac{7}{8}-\frac{1}{8}\nu\right)
-\frac{\epsilon\,\eta^3}{a_r^{5/2}\sqrt{e_r^2-1}}\left(S+\frac{1}{2}S_*\right)\\
&+\frac{\eta^4}{a_r^3\left(e_r^2-1\right)}\left[\frac{7}{16}-\frac{49}{16}\nu-\frac{1}{16}\nu^2+e_r^2\left(\frac{25}{16}-\frac{7}{16}\nu+\frac{1}{16}\nu^2\right)\right]
+\frac{\epsilon^2\eta^4}{4a_r^3\left(e_r^2-1\right)}\left(S+S_*\right)^2\\
&+\frac{\epsilon\,\eta^5}{a_r^{7/2}\left(e_r^2-1\right)^{3/2}}\Big\{S\left[-2+\frac{3}{2}\nu+e_r^2\left(-3+\frac{1}{2}\nu\right)\right]
+S_*\left[-1+\frac{3}{2}\nu+e_r^2\left(-\frac{3}{2}+\frac{1}{4}\nu\right)\right]\Big\}\\
&-\frac{\eta^6}{a_r^4\left(e_r^2-1\right)^2}\Big\{-\frac{235}{128}+\left(\frac{46031}{4480}-\frac{123}{128}\pi^2\right)\nu+\frac{27}{64}\nu^2+\frac{5}{128}\nu^3\\
&\qquad+e_r^2\left[\frac{43}{64}+\left(\frac{120619}{6720}-\frac{41}{128}\pi^2\right)\nu-\frac{35}{32}\nu^2-\frac{5}{64}\nu^3\right]
+e_r^4\left(-\frac{363}{128}+\frac{149}{128}\nu-\frac{21}{64}\nu^2+\frac{5}{128}\nu^3\right)\Big\}\\
&+\frac{\epsilon^2\eta^6}{8a_r^4\left(e_r^2-1\right)^2(1-4\nu)}\Big\{S^2\Big[25-109\nu+12\nu^2+e_r^2\left(15-63\nu+4\nu^2\right)\Big]
+2SS_*\Big[17-65\nu+12\nu^2+e_r^2\left(11-43\nu+4\nu^2\right)\Big]\\
&\qquad+S_*^2\Big[5-29\nu+12\nu^2+e_r^2\left(7-31\nu+4\nu^2\right)\Big]\Big\}\\
&-\frac{\epsilon\,\eta^7}{a_r^{9/2}\left(e_r^2-1\right)^{5/2}}\Big\{S\left[\frac{11}{2}-\frac{37}{4}\nu+e_r^2\left(\frac{1}{2}-\frac{191}{8}\nu+\frac{1}{4}\nu^2\right)+e_r^4\left(\frac{15}{2}-\frac{19}{8}\nu+\frac{3}{8}\nu^2\right)\right]\\
&\qquad+S_*\left[\frac{11}{4}-\frac{89}{8}\nu+e_r^2\left(\frac{1}{4}-\frac{351}{16}\nu+\frac{1}{2}\nu^2\right)+e_r^4\left(\frac{15}{4}-\frac{19}{16}\nu+\frac{3}{16}\nu^2\right)\right]\Big\}\\
&-\frac{3\epsilon^3\eta^7\left(3+e_r^2\right)}{8a_r^{9/2}\left(e_r^2-1\right)^{5/2}}\left(S+S_*\right)^2\left(2S+S_*\right)
\end{split}
\end{equation}

\begin{equation}
\label{L_of_ae}
\begin{split}
L&=\sqrt{a_r}\sqrt{e_r^2-1}
+\frac{\eta^2}{\sqrt{a_r}\sqrt{e_r^2-1}}\left[2+e_r^2\left(1-\frac{1}{2}\nu\right)\right]
-\frac{\epsilon\,\eta^3}{a_r\left(e_r^2-1\right)}\left[S\left(3+e_r^2\right)+2S_*\right]\\
&+\frac{\eta^4}{a_r^{3/2}\left(e_r^2-1\right)^{3/2}}\bigg[\frac{5}{2}-\frac{9}{2}\nu+e_r^2\left(-\frac{1}{2}-\frac{53}{8}\nu-\frac{1}{2}\nu^2\right)
+e_r^4\left(\frac{3}{2}-\frac{11}{8}\nu+\frac{3}{8}\nu^2\right)\bigg]
+\frac{\epsilon^2\eta^4\left(3+e_r^2\right)}{4a_r^{3/2}\left(e_r^2-1\right)^{3/2}}\left(S+S_*\right)^2\\
&-\frac{\epsilon\,\eta^5}{a_r^2\left(e_r^2-1\right)^2}\Big\{S\left[\frac{9}{2}-\frac{21}{8}\nu+e_r^2\left(1-\frac{7}{4}\nu\right)+e_r^4\left(\frac{5}{2}-\frac{13}{8}\nu\right)\right]\\
&\qquad+S_*\left[\frac{11}{8}-\frac{5}{2}\nu+e_r^2\left(\frac{9}{4}-3\nu\right)+e_r^4\left(\frac{3}{8}-\frac{1}{2}\nu\right)\right]\Big\}\\
&+\frac{\eta^6}{a_r^{5/2}\left(e_r^2-1\right)^{5/2}}\Big\{4+\left(-\frac{26063}{840}+\frac{205}{128}\pi^2\right)\nu+\nu^2
+e_r^2\left[\frac{1}{2}+\left(-\frac{10347}{560}+\frac{205}{64}\pi^2\right)\nu-\frac{17}{2}\nu^2-\frac{1}{2}\nu^3\right]\\
&\qquad+e_r^4\left[-\frac{3}{2}+\left(-\frac{7171}{280}+\frac{41}{128}\pi^2\right)\nu+\frac{63}{16}\nu^2+\frac{3}{4}\nu^3\right]
+e_r^6\left(\frac{5}{2}-\frac{51}{16}\nu+\frac{27}{16}\nu^2-\frac{5}{16}\nu^3\right)\Big\}\\
&+\frac{\epsilon^2\eta^6}{8a_r^{5/2}\left(e_r^2-1\right)^{5/2}(1-4\nu)}\Big\{S^2\Big[32-142\nu+16\nu^2+e_r^2\left(30-145\nu+20\nu^2\right)+e_r^4\left(10-45\nu+12\nu^2\right)\Big]\\
&\qquad+2SS_*\Big[18-66\nu+16\nu^2+e_r^2\left(34-121\nu+20\nu^2\right)+e_r^4\left(4-17\nu+12\nu^2\right)\Big]\\
&\qquad+S_*^2\Big[-1-10\nu+16\nu^2+e_r^2\left(8-57\nu+20\nu^2\right)+e_r^4\left(1-9\nu+12\nu^2\right)\Big]\Big\}\\
&+\frac{\epsilon\,\eta^7}{a_r^3\left(e_r^2-1\right)^3}\bigg\{S\bigg[-\frac{93}{8}+\frac{325}{16}\nu-\frac{1}{2}\nu^2+e_r^2\left(\frac{11}{8}+\frac{207}{16}\nu+2\nu^2\right)
+e_r^4\left(\frac{1}{8}+\frac{483}{16}\nu+\frac{1}{2}\nu^2\right)+e_r^6\left(-\frac{47}{8}+\frac{105}{16}\nu-2\nu^2\right)\bigg]\\
&\qquad+S_*\bigg[-\frac{43}{8}+\frac{287}{16}\nu-\frac{1}{2}\nu^2+e_r^2\left(\frac{11}{8}+\frac{685}{16}\nu+\frac{13}{4}\nu^2\right)
+e_r^4\left(-\frac{21}{8}+\frac{465}{16}\nu-2\nu^2\right)+e_r^6\left(-\frac{11}{8}+\frac{35}{16}\nu-\frac{3}{4}\nu^2\right)\bigg]\bigg\}\\
&-\frac{\epsilon^3\eta^7}{2a_r^3\left(e_r^2-1\right)^3}\left(S+S_*\right)^2\Big[\left(5+10e_r^2+e_r^4\right)S+\left(2+6e_r^2\right)S_*\Big]\,.
\end{split}
\end{equation}
In a compact form we can write
\bea
\bar E&=& E_{\rm O}+ E_S S+E_{S_*} S_*+E_{SS} S^2+E_{SS_*} SS_*+E_{S_*S_*} S_*{}^{2}\nonumber\\
&+& E_{SSS} S^3+E_{SSS_*} S^2S_*+E_{SS_*S_*} SS_*{}^{2}+E_{S_*S_*S_*} S_*{}^3\,, 
\eea
and similarly for the angular momentum and other gauge-invariant quantities like the periastron advance, the radial and azimuthal periods, etc.

\begin{table*}[h]
\caption{\label{n_K} The  (gauge-invariant as functions of $E$ and $J$) quantities $n$ and $K$ along hyperboliclike motion expressed in terms of $a_r$ and $e_r$ and including spin-orbit, spin-spin and cubic-in-spin corrections up to $O(\eta^7)$ (constant-magnitude spins, modified harmonic gauge at 3PN).}
\begin{ruledtabular}
\begin{tabular}{ll}
$n$&$\frac{1}{a_r^{3/2}}-\eta^2\,\frac{1}{a_r^{5/2}}\left(-\frac{9}{2}+\frac{\nu}{2}\right) -\epsilon\,\eta^3\,\frac{1}{a_r^{3}\sqrt{e_r^2-1}}\left(\frac{3}{2}\,S_*+3\,S\right) +\eta^4\Bigg\{\frac{1}{a_r^{7/2}\,(e_r^2-1)}\Big[-\frac{99}{8}-\frac{59\,\nu}{8}-\frac{3\,\nu^2}{8}+e_r^2\Big(\frac{147}{8}-\frac{25\,\nu}{8}+\frac{3\,\nu^2}{8}\Big)\Big]$\\
&$+\epsilon^2\frac{3(S+S_*)^2}{4a_r^\frac{7}{2}(e_r^2-1)}\Bigg\}+\frac{\epsilon\,\eta^{5}}{a_r^{4}(e_r^2-1)^{3/2}}\Big\{S\Big[6-21\,e_r^{2}+\left(\frac{7}{2}+\frac{5}{2}\,e_r^{2}\right)\nu\Big]+S_*\Big[3-\frac{21}{2}\,e_r^{2}+\left(4+\frac{5}{4}\,e_r^{2}\right)\nu\Big]\Big\}$\\
&$+\eta^6\Bigg\{\frac{1}{a_r^{9/2}\,(e_r^2-1)^{2}}\Big[\frac{749}{16}+\Big(\frac{1109}{560}+\frac{369\,\pi^2}{128}\Big)\nu-\frac{11\,\nu^2}{4}-\frac{5\,\nu^3}{16} +e_r^4\Big(\frac{1181}{16}-\frac{235\,\nu}{16}+3\,\nu^2-\frac{5\,\nu^3}{16}\Big)$\\
&$+e_r^2\Big(-\frac{869}{8}+\Big(-\frac{2641}{35}+\frac{123\,\pi^2}{128}\Big)\nu+\frac{11\,\nu^2}{4}+\frac{5\,\nu^3}{8}\Big)\Big]+\frac{\epsilon^2}{(1-4\nu)a_r^{9/2}(e_r^2-1)^2}\Big[S^2\Big(\frac{39}{8}-\frac{181\nu}{8}+\frac{7\nu^2}{2}+e_r^2\Big(\frac{81}{8}-\frac{335\nu}{8}+\frac{5\nu^2}{2}\Big)\Big)$\\
&$+S_*^2\Big(-\frac{3}{2}+\frac{23\nu}{8}+\frac{7\nu^2}{2}+e_r^2\Big(6-\frac{203\nu}{8}+\frac{5\nu^2}{2}\Big)\Big)+SS_*\Big(\frac{21}{4}-\frac{73\nu}{4}+7\nu^2+e_r^2\Big(\frac{63}{4}-\frac{251\nu}{4}+5\nu^2\Big)\Big)\Big]\Bigg\}$\\
&$+\frac{\epsilon\,\eta^{7}}{a_r^{5}(e_r^2-1)^{5/2}}\Big\{S\Big[-45+\frac{243}{2}\,e_r^{2}-117\,e_r^{4}+\left(\frac{7}{4}+\frac{673}{8}\,e_r^{2}+\frac{165}{8}\,e_r^{4}\right)\nu+\left(\frac{1}{2}+\frac{1}{4}\,e_r^{2}-\frac{21}{8}\,e_r^{4}\right)\nu^2\Big]$\\
&$\qquad+S_*\Big[-\frac{45}{2}+\frac{243}{4}\,e_r^{2}-\frac{117}{2}\,e_r^{4}+\left(\frac{91}{8}+\frac{1297}{16}\,e_r^{2}+\frac{165}{16}\,e_r^{4}\right)\nu+\left(1-\frac{7}{4}\,e_r^{2}-\frac{21}{16}\,e_r^{4}\right)\nu^2\Big]\Big\}$\\
& $+\frac{\eta^7\epsilon^3}{a_r^5(e_r^2-1)^{5/2}}\Big[\Big(-3-\frac{3e_r^2}{2}\Big)S_*^3+(-12-6e_r^2)S_*^2S+\Big(-15-\frac{15e_r^2}{2}\Big)S_*S^2+(-6-3e_r^2)S^3\Big]$\\
\hline
$K$&$1+\eta^2\,\frac{3}{a_r\,(e_r^2-1)} -\epsilon\,\eta^3\,\frac{3S_*+4S}{a_r^{3/2}\,(e_r^2-1)^{3/2}} +\eta^4\Bigg\{\frac{1}{a_r^{2}\,(e_r^2-1)^{2}}\left[\frac{21}{2}-6\,\nu+e_r^2\left(-\frac{9}{4}+\frac{3\,\nu}{2}\right)\right]+\frac{\epsilon^2}{a_r^2(e_r^2-1)^2}\Big[\frac{3}{2}S_*^2+3S_*S+\frac{3S^2}{2}\Big]\Bigg\}$\\
&$+\frac{\epsilon\,\eta^{5}}{a_r^{5/2}(e_r^2-1)^{5/2}}\Big\{S\Big[-30+6\,e_r^{2}+\left(\frac{13}{2}-2\,e_r^{2}\right)\nu\Big]+S_*\Big[-\frac{33}{2}+3\,e_r^{2}+\left(6-\frac{3}{2}\,e_r^{2}\right)\nu\Big]\Big\}$\\
&$+\eta^6\Bigg\{\frac{1}{a_r^{3}\,(e_r^2-1)^{3}}\Big[\frac{87}{2}-\frac{39\,e_r^2}{4} +\Big(-127+\frac{3\,e_r^4}{2}+\frac{123\,\pi^2}{32}+e_r^2\Big(\frac{7}{2}+\frac{123\,\pi^2}{128}\Big)\Big)\nu +\Big(3-\frac{3\,e_r^2}{2}-\frac{3\,e_r^4}{8}\Big)\nu^2\Big]$\\
&$-\frac{\epsilon^2}{a_r^3(e_r^2-1)^3(1-4\nu)}\Bigg[S^2\Big(-36+\frac{297\nu}{2}-6\nu^2+e_r^2\Big(3-12\nu+3\nu^2\Big)\Big)+SS_*\Big(-51+201\nu-12\nu^2+e_r^2\Big(\frac{3}{2}-9\nu+6\nu^2\Big)\Big)$\\
&$+S_*^2\Big(-15+\frac{129\nu}{2}-6\nu^2+e_r^2\Big(\frac{3}{4}-3\nu+3\nu^2\Big)\Big)\Bigg]\Bigg\}$\\
&$+\frac{\epsilon\,\eta^{7}}{a_r^{7/2}(e_r^2-1)^{7/2}}\Big\{S\Big[-\frac{375}{2}+42\,e_r^{2}-\frac{3}{2}\,e_r^{4}+\left(\frac{1217}{8}-56\,e_r^{2}-\frac{7}{2}\,e_r^{4}\right)\nu+\left(-\frac{7}{4}+\frac{5}{4}\,e_r^{2}+\frac{1}{2}\,e_r^{4}\right)\nu^2\Big]$\\
&$\qquad+S_*\Big[-\frac{813}{8}+\frac{75}{4}\,e_r^{2}-\frac{3}{8}\,e_r^{4}+\left(\frac{489}{4}-\frac{219}{8}\,e_r^{2}-\frac{21}{8}\,e_r^{4}\right)\nu+\left(-\frac{15}{8}+\frac{3}{2}\,e_r^{2}+\frac{3}{8}\,e_r^{4}\right)\nu^2\Big]\Big\}$\\
& $+\frac{\eta^7\epsilon^3}{a_r^{7/2}(e_r^2-1)^{7/2}}\Big[S_*^3\Big(-\frac{51}{4}-\frac{15e_r^2}{4}\Big)+S_*^2S\Big(-\frac{93}{2}-\frac{21e_r^2}{2}\Big)+S^2S_*\Big(-\frac{219}{4}-\frac{39e_r^2}{4}\Big)+S^3\Big(-21-3e_r^2\Big)\Big]$\\
\end{tabular}
\end{ruledtabular}
\end{table*}

\begin{table*}[h]
\caption{\label{orb_par} The orbital parameters along hyperboliclike motion expressed in terms of $a_r$ and $e_r$ and including spin-orbit, spin-spin and cubic-in-spin corrections up to $O(\eta^7)$.}
\begin{ruledtabular}
\begin{tabular}{ll}
$f_\phi$&$-\eta^4\,\frac{e_r^2}{a_r^{2}\,(e_r^2-1)^{2}}\left(-\frac{1}{8}-\frac{19\,\nu}{8}+\frac{3\,\nu^2}{8}\right)+\frac{\epsilon\,\eta^{5}}{a_r^{5/2}(e_r^2-1)^{5/2}}\Big\{S\Big[-\frac{5}{4}\,e_r^{2}\,\nu\Big]+S_*\Big[-\frac{1}{4}\,e_r^{2}-\frac{1}{2}\,e_r^{2}\,\nu\Big]\Big\}$\\
&$+\eta^6\Bigg\{-\frac{\,e_r^2}{a_r^{3}\,(e_r^2-1)^{3}}\Big(-1-\frac{3347\,\nu}{840}-\frac{229\,e_r^2\nu}{48}+\frac{287\,\pi^2\nu}{256}+\frac{11\,\nu^2}{8}+\frac{59\,e_r^2\nu^2}{32} +\nu^3-\frac{3\,e_r^2\nu^3}{32}\Big)$\\
&$+\frac{\epsilon^2e_r^2}{a_r^3(e_r^2-1)^3(1-4\nu)}\Big[S^2\Big(\frac{3}{4}-\frac{7\nu}{4}-\frac{3\nu^2}{2}\Big)+S_*^2\Big(\frac{11}{8}-\frac{17\nu}{4}-\frac{3\nu^2}{2}\Big)+SS_*\Big(\frac{7}{4}-8\nu-3\nu^2\Big)\Big]\Bigg\}$\\
&$+\frac{\epsilon\,\eta^{7}}{a_r^{7/2}(e_r^2-1)^{7/2}}\Big\{S\Big[-8\,e_r^{2}+\left(-\frac{41}{2}\,e_r^{2}-\frac{51}{8}\,e_r^{4}\right)\nu+\left(-\frac{1}{2}\,e_r^{2}+2\,e_r^{4}\right)\nu^2\Big]$\\
&$\qquad+S_*\Big[-\frac{23}{8}\,e_r^{2}+\frac{1}{8}\,e_r^{4}+\left(-\frac{213}{8}\,e_r^{2}-\frac{93}{16}\,e_r^{4}\right)\nu+\left(\frac{13}{8}\,e_r^{2}+\frac{27}{16}\,e_r^{4}\right)\nu^2\Big]\Big\}$\\
& $+\frac{\eta^7\epsilon^3e_r^2}{a_r^{7/2}(e_r^2-1)^{7/2}}\Big[-\frac{3}{2}S_*^3-4S_*^2S-\frac{7}{2}S_*S^2-S^3\Big]$\\
\hline
$g_\phi$&$\eta^4\,\frac{e_r^3}{a_r^{2}\,(e_r^2-1)^{2}}\left(\frac{\nu}{32}-\frac{3\,\nu^2}{32}\right)+\frac{\epsilon\,\eta^{5}}{a_r^{5/2}(e_r^2-1)^{5/2}}\Big\{S\Big[-\frac{1}{8}\,e_r^{3}\,\nu\Big]\Big\}$\\
&$+\eta^6\Bigg\{-\frac{\,e_r^3\,\nu}{a_r^{3}\,(e_r^2-1)^{3}}\Big(-\frac{1991}{560}-\frac{27\,e_r^2}{256}+\frac{41\,\pi^2}{256} +\frac{53\,\nu}{32}+\frac{87\,e_r^2\nu}{256}+\frac{7\,\nu^2}{32}-\frac{23\,e_r^2\nu^2}{256}\Big)$\\
&$+\frac{e_r^3\epsilon^2}{a_r^3(e_r^2-1)^3(1-4\nu)}\Big[S^2\Big(\frac{3\nu}{16}-\frac{\nu^2}{4}\Big)+S_*^2\Big(\frac{1}{8}-\frac{5\nu}{16}-\frac{\nu^2}{4}\Big)+SS_*\Big(-\frac{\nu}{8}-\frac{\nu^2}{2}\Big)\Big]\Bigg\}$\\
&$+\frac{\epsilon\,\eta^{7}}{a_r^{7/2}(e_r^2-1)^{7/2}}\Big\{S\Big[\left(-\frac{219}{32}\,e_r^{3}-\frac{37}{128}\,e_r^{5}\right)\nu+\left(\frac{7}{8}\,e_r^{3}+\frac{29}{64}\,e_r^{5}\right)\nu^2\Big]$\\
&$\qquad+S_*\Big[\left(-\frac{227}{32}\,e_r^{3}-\frac{3}{32}\,e_r^{5}\right)\nu+\left(\frac{17}{16}\,e_r^{3}+\frac{33}{128}\,e_r^{5}\right)\nu^2\Big]\Big\}+\frac{\eta^7\epsilon^3e_r^3}{a_r^{7/2}(e_r^2-1)^{7/2}}\Big[-\frac{S_*^3}{8}-\frac{S_*^2 S}{4}-\frac{S_*S^2}{8}\Big]$\\
\hline
$e_\phi$&$e_r-\eta^2\,\frac{e_r}{a_r}\,\frac{\nu}{2} +\epsilon\,\eta^3\,\frac{e_r\,S_*}{a_r^{3/2}\sqrt{e_r^2-1}} +\eta^4\Bigg\{\frac{e_r}{a_r^{2}\,(e_r^2-1)}\left(-5-\frac{41\,\nu}{4}-\frac{29\,e_r^2\nu}{32}+\frac{15\,e_r^2\nu^2}{32}\right)+\frac{\epsilon^2 e_r}{a_r^2(e_r^2-1)}\Big[-\frac{S_*^2}{2}-SS_*-\frac{S^2}{2}\Big]\Bigg\}$\\
&$+\frac{\epsilon\,\eta^{5}}{a_r^{5/2}(e_r^2-1)^{3/2}}\Big\{S\Big[16\,e_r+\left(\frac{1}{2}\,e_r+\frac{9}{8}\,e_r^{3}\right)\nu\Big]+S_*\Big[\frac{15}{2}\,e_r-\frac{1}{2}\,e_r^{3}+\frac{1}{2}\,e_r\,\nu\Big]\Big\}$\\
&$+\eta^6\Bigg\{\frac{\,e_r}{a_r^{3}\,(e_r^2-1)^{2}}\Big(-20+4 e_r^2+\frac{11679\,\nu}{140} -\frac{2243 e_r^2\nu}{112}-\frac{213 e_r^4\nu}{128}+\frac{41 \pi^2\nu}{32}$\\
&$\qquad+\frac{205 e_r^2\pi^2\nu}{256}-\frac{25\,\nu^2}{4}+\frac{293 e_r^2\nu^2}{32} +\frac{213 e_r^4\nu^2}{128}+\frac{\nu^3}{2}+\frac{23 e_r^2\nu^3}{32} -\frac{61 e_r^4\nu^3}{128}\Big)$\\
& $+\frac{e_r\epsilon^2}{a_r^3(e_r^2-1)^2(1-4\nu)}\Big[S_*^2\Big(-\frac{23}{2}+\frac{179\nu}{4}+\nu^2+e_r^2\Big(\frac{7}{8}-\frac{67\nu}{16}+\frac{\nu^2}{4}\Big)\Big)+S^2\Big(-24+\frac{379\nu}{4}+\nu^2+e_r^2\Big(-\frac{11\nu}{16}+\frac{\nu^2}{4}\Big)\Big)$\\
&$+SS_*\Big(-33+\frac{267\nu}{2}+2\nu^2+e_r^2\Big(1-\frac{23\nu}{8}+\frac{\nu^2}{2}\Big)\Big)\Big]\Bigg\}$ \\
&$+\frac{\epsilon\,\eta^{7}}{a_r^{7/2}(e_r^2-1)^{5/2}}\Big\{S\Big[104\,e_r-24\,e_r^{3}+\left(-64\,e_r+\frac{903}{32}\,e_r^{3}+\frac{209}{64}\,e_r^{5}\right)\nu+\left(\frac{13}{4}\,e_r-\frac{13}{8}\,e_r^{3}-\frac{65}{32}\,e_r^{5}\right)\nu^2\Big]$\\
&$\qquad+S_*\Big[\frac{427}{8}\,e_r-\frac{79}{4}\,e_r^{3}-\frac{1}{8}\,e_r^{5}+\left(-\frac{177}{8}\,e_r+\frac{827}{32}\,e_r^{3}+\frac{29}{32}\,e_r^{5}\right)\nu+\left(\frac{15}{8}\,e_r-\frac{49}{16}\,e_r^{3}-\frac{27}{64}\,e_r^{5}\right)\nu^2\Big]\Big\}$\\
& $+\frac{\eta^7\epsilon^3e_r}{a_r^{7/2}(e_r^2-1)^{5/2}}\Big[S_*^3\Big(\frac{47}{4}-\frac{e_r^2}{8}\Big)+S_*^2S\Big(\frac{79}{2}-\frac{e_r^2}{4}\Big)+S^2S_*\Big(\frac{175}{4}-\frac{e_r^2}{8}\Big)+16S^3\Big]$\\
\hline
\end{tabular}
\end{ruledtabular}
\end{table*}

\begin{table*}[h]
\addtocounter{table}{-1}
\caption{ (Continued.)}
\begin{ruledtabular}
\begin{tabular}{ll}
$e_t$&$e_r-\eta^2\,\frac{e_r}{a_r}\left(-4+\frac{3\,\nu}{2}\right) -\epsilon\,\eta^3\,\frac{e_r\left(S_*+2S\right)}{a_r^{3/2}\sqrt{e_r^2-1}} +\eta^4\Bigg\{\frac{1}{a_r^{2}\,(e_r^2-1)}\Big[e_r\left(-12+\frac{11\,\nu}{8}-\frac{15\,\nu^2}{8}\right)+e_r^3\left(16-\frac{67\,\nu}{8}+\frac{15\,\nu^2}{8}\right)\Big]$\\
& $+\frac{\epsilon^2 e_r}{a_r^2(e_r^2-1)}\Big[\frac{S_*^2}{2}+SS_*+\frac{S^2}{2}\Big]\Bigg\}+\frac{\epsilon\,\eta^{5}}{a_r^{5/2}(e_r^2-1)^{3/2}}\Big\{S\Big[5\,e_r-15\,e_r^{3}+\left(-2\,e_r+6\,e_r^{3}\right)\nu\Big]+S_*\Big[\frac{5}{2}\,e_r-\frac{15}{2}\,e_r^{3}+\left(\frac{1}{2}\,e_r+3\,e_r^{3}\right)\nu\Big]\Big\}$\\
&$+\eta^6\Bigg\{\frac{\,e_r}{a_r^{3}\,(e_r^2-1)^{2}}\Big[44+\Big(-\frac{7929}{560}+\frac{123\,\pi^2}{64}\Big)\nu-\frac{85\,\nu^2}{16}-\frac{35\,\nu^3}{16} +e_r^4\Big(64-\frac{599\,\nu}{16}+\frac{219\,\nu^2}{16}-\frac{35\,\nu^3}{16}\Big)$\\
&$\qquad+e_r^2\Big(-100+\Big(-\frac{6031}{840}+\frac{41\,\pi^2}{64}\Big)\nu-\frac{51\,\nu^2}{8}+\frac{35\,\nu^3}{8}\Big)\Big]+\frac{e_r\epsilon^2}{a_r^3(e_r^2-1)^2(1-4\nu)}\Big[S^2(4-17\nu-2\nu^2+e_r^2(6-26\nu+6\nu^2))$\\
&$+S_*^2(-1+3\nu-2\nu^2+e_r^2(4-18\nu+6\nu^2))+SS_*(4-12\nu-4\nu^2+e_r^2(10-42\nu+12\nu^2))\Big]\Bigg\}$\\
&$+\frac{\epsilon\,\eta^{7}}{a_r^{7/2}(e_r^2-1)^{5/2}}\Big\{S\Big[-\frac{155}{4}\,e_r+\frac{199}{2}\,e_r^{3}-\frac{351}{4}\,e_r^{5}+\left(18\,e_r+\frac{23}{4}\,e_r^{3}+\frac{189}{4}\,e_r^{5}\right)\nu+\left(-\frac{1}{2}\,e_r+\frac{21}{2}\,e_r^{3}-\frac{45}{4}\,e_r^{5}\right)\nu^2\Big]$\\
&$\qquad+S_*\Big[-\frac{155}{8}\,e_r+\frac{199}{4}\,e_r^{3}-\frac{351}{8}\,e_r^{5}+\left(\frac{61}{4}\,e_r+\frac{237}{8}\,e_r^{3}+\frac{189}{8}\,e_r^{5}\right)\nu+\left(\frac{7}{2}\,e_r+\frac{3}{4}\,e_r^{3}-\frac{45}{8}\,e_r^{5}\right)\nu^2\Big]\Big\}$\\
& $+\frac{\epsilon^3\eta^7e_r}{a_r^{7/2}(e_r^2-1)^{5/2}}\Big[S_*^3\Big(-\frac{9}{4}-\frac{3e_r^2}{4}\Big)+S_*^2S(-9-3e_r^2)+S_*S^2\Big(-\frac{45}{4}-\frac{15e_r^2}{4}\Big)+S^3\Big(-\frac{9}{2}-\frac{3e_r^2}{2}\Big)\Big]$\\
\hline
$f_t$&$-\eta^4\,\frac{1}{a_r^{2}\sqrt{e_r^2-1}}\left(-\frac{15}{2}+3\,\nu\right)$\\
&$+\frac{\epsilon\,\eta^{5}}{a_r^{5/2}(e_r^2-1)}\Big\{S\Big[-12+4\,\nu\Big]+S_*\Big[-6+3\,\nu\Big]\Big\}+\eta^6\Bigg\{\frac{1}{a_r^{3}\,(e_r^2-1)^{3/2}}\Big[30\,e_r^2+\Big(-\frac{137}{3}-\frac{57\,e_r^2}{4}+\frac{41\,\pi^2}{64}\Big)\nu +\Big(3+3\,e_r^2\Big)\nu^2\Big]$\\
& $+\frac{\epsilon^2}{a_r^3(e_r^2-1)^{3/2}(1-4\nu)}\Big[S^2(11-46\nu+6\nu^2)+S_*^2\Big(\frac{9}{2}-20\nu+6\nu^2\Big)+SS_*(15-62\nu+12\nu^2)\Big]\Bigg\}$\\
&$+\frac{\epsilon\,\eta^{7}}{a_r^{7/2}(e_r^2-1)^{2}}\Big\{S\Big[-48-60\,e_r^{2}+\left(71+\frac{59}{2}\,e_r^{2}\right)\nu+\left(-\frac{5}{2}-4\,e_r^{2}\right)\nu^2\Big]+S_*\Big[-24-30\,e_r^{2}+\left(54+18\,e_r^{2}\right)\nu+\left(-3-3\,e_r^{2}\right)\nu^2\Big]\Big\}$\\
& $+\frac{\epsilon^3\eta^7}{a_r^{7/2}(e_r^2-1)^2}\Big[-3S_*^3-12S_*^2S-15S_*S^2-6S^3\Big]$\\

\hline
$g_t$&$-\eta^4\,\frac{e_r}{a_r^{2}\sqrt{e_r^2-1}}\left(-\frac{15\,\nu}{8}+\frac{\nu^2}{8}\right)+\frac{\epsilon\,\eta^{5}}{a_r^{5/2}(e_r^2-1)}\Big\{S\Big[-2\,e_r-\frac{1}{2}\,e_r\,\nu\Big]+S_*\Big[-e_r\Big]\Big\}$\\
&$-\frac{\eta^6\,e_r}{a_r^{3}\,(e_r^2-1)^{3/2}}\Big(-10-\frac{1489\,\nu}{560}-\frac{717\,e_r^2\nu}{64}+\frac{41\,\pi^2\nu}{64}+\frac{63\,\nu^2}{16}+\frac{263\,e_r^2\nu^2}{64} +\frac{5\,\nu^3}{16}-\frac{27\,e_r^2\nu^3}{64}\Big)$\\
& $+\frac{e_r\epsilon^2\eta^6}{a_r^3(e_r^2-1)^{3/2}(1-4\nu)}\Big[S^2\Big(2-\frac{31\nu}{4}+\nu^2\Big)+S_*^2\Big(\frac{1}{2}-\frac{7\nu}{4}+\nu^2\Big)+SS_*\Big(2-\frac{19\nu}{2}+2\nu^2\Big)\Big]$\\
&$+\frac{\epsilon\,\eta^{7}}{a_r^{7/2}(e_r^2-1)^{2}}\Big\{S\Big[-26\,e_r-9\,e_r^{3}+\left(17\,e_r-\frac{313}{32}\,e_r^{3}\right)\nu+\left(-2\,e_r+2\,e_r^{3}\right)\nu^2\Big]$\\
&$\qquad+S_*\Big[-\frac{11}{2}\,e_r-\frac{9}{2}\,e_r^{3}+\left(-\frac{3}{8}\,e_r-\frac{77}{16}\,e_r^{3}\right)\nu+\left(-\frac{7}{8}\,e_r+\frac{25}{32}\,e_r^{3}\right)\nu^2\Big]\Big\}$\\
& $+\frac{e_r\epsilon^3\eta^7}{a_r^{7/2}(e_r^2-1)^2}\Big[-\frac{S_*^3}{2}-2S_*^2S-\frac{5S_*S^2}{2}-S^3\Big]$\\
\hline
$h_t$&$\eta^6\,\frac{e_r^2}{a_r^{3}\,(e_r^2-1)^{3/2}}\left(\frac{29\,\nu}{4}-\frac{49\,\nu^2}{16}+\frac{3\,\nu^3}{16}\right)+\frac{\epsilon\,\eta^{7}}{a_r^{7/2}(e_r^2-1)^{2}}\Big\{S\Big[-\frac{1}{2}\,e_r^{2}-\frac{11}{8}\,e_r^{2}\,\nu+\frac{11}{8}\,e_r^{2}\,\nu^2\Big]+S_*\Big[-\frac{1}{4}\,e_r^{2}-\frac{21}{8}\,e_r^{2}\,\nu+\frac{7}{8}\,e_r^{2}\,\nu^2\Big]\Big\}$\\
\hline
$h_\phi$&$\eta^6\,\frac{e_r^4}{a_r^{3}\,(e_r^2-1)^{3}}\left(\frac{41\,\nu}{96}-\frac{19\,\nu^2}{64}+\frac{5\,\nu^3}{64}\right)+\frac{\epsilon\,\eta^{7}}{a_r^{7/2}(e_r^2-1)^{7/2}}\Big\{S\Big[-\frac{19}{32}\,e_r^{4}\,\nu+\frac{3}{8}\,e_r^{4}\,\nu^2\Big]\qquad+S_*\Big[-\frac{23}{32}\,e_r^{4}\,\nu+\frac{3}{16}\,e_r^{4}\,\nu^2\Big]\Big\}$\\
\hline
$i_t$&$\eta^6\,\frac{e_r^3}{a_r^{3}\,(e_r^2-1)^{3/2}}\left(\frac{23\,\nu}{192}-\frac{73\,\nu^2}{192}+\frac{13\,\nu^3}{192}\right)+\frac{\epsilon\,\eta^{7}}{a_r^{7/2}(e_r^2-1)^{2}}\Big\{S\Big[-\frac{5}{32}\,e_r^{3}\,\nu+\frac{1}{4}\,e_r^{3}\,\nu^2\Big]+S_*\Big[-\frac{5}{16}\,e_r^{3}\,\nu+\frac{5}{32}\,e_r^{3}\,\nu^2\Big]\Big\}$\\
\hline
$i_\phi$&$\eta^6\,\frac{e_r^5}{a_r^{3}\,(e_r^2-1)^{3}}\left(\frac{\nu}{256}-\frac{5\,\nu^2}{256}+\frac{5\,\nu^3}{256}\right)+\frac{\epsilon\,\eta^{7}}{a_r^{7/2}(e_r^2-1)^{7/2}}\Big\{S\Big[-\frac{3}{128}\,e_r^{5}\,\nu+\frac{3}{64}\,e_r^{5}\,\nu^2\Big]+S_*\Big[\frac{3}{128}\,e_r^{5}\,\nu^2\Big]\Big\}$\\
\end{tabular}
\end{ruledtabular}
\end{table*}

\section{Leading-order post-Minkowskian radiated energy up to quadratic order in spin}
\label{app:amp}

This Appendix collects the leading-order, $O(G^3)$, radiated energy of Ref.~\cite{Riva:2022fru} for aligned spins, used in Sec.~\ref{results} to check our leading- and next-to-leading-PN results at order $1/b^4$ (spin-orbit) and $1/b^5$ (spin-spin). We display the PN expansion~\eqref{Erad_PN} following from the exact expressions to ease comparisons. 
Conventions are as usual: $a_i=S_i/m_i>0$ if the spin is parallel to   $\mathbf{L}$;
$S=S_1+S_2=m_1a_1+m_2a_2$, $S_*=\frac{m_2}{m_1}S_1+\frac{m_1}{m_2}S_2=m_2a_1+m_1a_2$, so that
\bea
a_1&=& \frac{m_1 S-m_2S_*}{m_1^2-m_2^2}\,,\nonumber\\
a_2 &=& \frac{m_1 S_*-m_2S}{m_1^2-m_2^2} \,.
\eea
In addition,  $M=m_1+m_2$, $\nu=m_1m_2/M^2$, $h=E/M=\sqrt{1+2\nu(\gamma-1)}$, $\gamma=1/\sqrt{1-v^2}$;
$b$ is the covariant impact parameter; $C_{E,i}=1$ for Kerr black holes.  Here $v$ denotes the asymptotic relative velocity, $v=p_\infty/\gamma$ with $p_\infty=\sqrt{\gamma^2-1}$, so that the coefficients below differ from those of an expansion in $p_\infty$.

\begin{equation}
\label{Erad_PN}
\begin{split}
E^{\text{rad}}_{\text{CoM}}=\frac{\pi G^3M^4\nu^2\,v}{b^3}\bigg\{&\frac{37}{15}+v^{2}\left(\frac{2393}{840}-\frac{37}{30}\nu\right)+v^{4}\left(\frac{61703}{10080}-\frac{3947}{1680}\nu+\frac{37}{40}\nu^2\right)\\
&-\frac{v}{M\,b}\bigg[S\bigg(\frac{13}{2}+v^{2}\left(\frac{4863}{448}-\frac{13}{4}\nu\right)+v^{4}\left(\frac{50297}{2688}-\frac{7047}{896}\nu+\frac{39}{16}\nu^2\right)\bigg)\\
&\qquad+S_*\bigg(\frac{69}{10}+v^{2}\left(\frac{24373}{2240}-\frac{69}{20}\nu\right)+v^{4}\left(\frac{48709}{2688}-\frac{7193}{896}\nu+\frac{207}{80}\nu^2\right)\bigg)\bigg]\\
&+\frac{1}{b^2}\bigg[a_1a_2\bigg(\frac{227}{20}+v^{2}\left(\frac{16643}{560}-\frac{227}{40}\nu\right)+v^{4}\left(\frac{42821}{896}-\frac{2141}{112}\nu+\frac{681}{160}\nu^2\right)\bigg)\\
&+a_1^2\bigg[\frac{9}{40}+\frac{59}{10}C_{E,1}+v^{2}\bigg(\frac{339}{64}\frac{m_1}{M}+\frac{2311}{320}\frac{m_2}{M}+C_{E,1}\left(\frac{5987}{560}\frac{m_1}{M}+\frac{2273}{224}\frac{m_2}{M}\right)\\
&\qquad+\nu\left(-\frac{9}{80}-\frac{59}{20}C_{E,1}\right)\bigg)\\
&\qquad+v^{4}\bigg(\frac{10923}{1120}\frac{m_1}{M}+\frac{11047}{896}\frac{m_2}{M}+C_{E,1}\left(\frac{7759}{448}\frac{m_1}{M}+\frac{34919}{2240}\frac{m_2}{M}\right)\\
&\qquad+\nu\left(-\frac{1749}{640}\frac{m_1}{M}-\frac{473}{128}\frac{m_2}{M}\right.\\
&\qquad\qquad\left.+C_{E,1}\left(-\frac{1693}{224}\frac{m_1}{M}-\frac{16321}{2240}\frac{m_2}{M}\right)\right)\\
&\qquad+\nu^2\left(\frac{27}{320}+\frac{177}{80}C_{E,1}\right)\bigg)\bigg]\\
&+a_2^2\bigg[\frac{9}{40}+\frac{59}{10}C_{E,2}+v^{2}\bigg(\frac{2311}{320}\frac{m_1}{M}+\frac{339}{64}\frac{m_2}{M}+C_{E,2}\left(\frac{2273}{224}\frac{m_1}{M}+\frac{5987}{560}\frac{m_2}{M}\right)\\
&\qquad+\nu\left(-\frac{9}{80}-\frac{59}{20}C_{E,2}\right)\bigg)\\
&\qquad+v^{4}\bigg(\frac{11047}{896}\frac{m_1}{M}+\frac{10923}{1120}\frac{m_2}{M}+C_{E,2}\left(\frac{34919}{2240}\frac{m_1}{M}+\frac{7759}{448}\frac{m_2}{M}\right)\\
&\qquad+\nu\left(-\frac{473}{128}\frac{m_1}{M}-\frac{1749}{640}\frac{m_2}{M}\right.\\
&\qquad\qquad\left.+C_{E,2}\left(-\frac{16321}{2240}\frac{m_1}{M}-\frac{1693}{224}\frac{m_2}{M}\right)\right)\\
&\qquad+\nu^2\left(\frac{27}{320}+\frac{177}{80}C_{E,2}\right)\bigg)\bigg]\bigg]+\mathcal{O}(v^6)\bigg\}\,.
\end{split}
\end{equation}
See  Ref.~\cite{Jakobsen:2023hig} for spin results at $O(G^4)$.

\end{widetext}

\bibliographystyle{apsrev}
\bibliography{references}

\end{document}